\documentclass[fleqn,usenatbib]{mnras}

\usepackage{newtxtext,newtxmath}

\usepackage[T1]{fontenc}
\usepackage{multirow}
\usepackage{multicol}
\usepackage{booktabs,rotating}
\usepackage{lscape}
\usepackage{xcolor}

\DeclareRobustCommand{\VAN}[3]{#2}
\let\VANthebibliography\thebibliography
\def\thebibliography{\DeclareRobustCommand{\VAN}[3]{##3}\VANthebibliography}

\usepackage{graphicx}	
\graphicspath{{./}{Figure/}}   
\usepackage{amsmath}	

\usepackage{amssymb}	
\makeatletter\@ifpackageloaded{hyperref}{}{\usepackage{hyperref}}\makeatother 
\usepackage{cleveref}   
\usepackage[normalem]{ulem}
\usepackage{multirow}
\usepackage{longtable}
\usepackage{comment}

\newcommand{\dPdt}{\ensuremath{\mathrm{d}P/\mathrm{d}t}}
\newcommand{\OC}{\ensuremath{O\!-\!C}}
\newcommand{\dyr}{\ensuremath{\mathrm{d\,yr^{-1}}}}
\newcommand{\tess}{\textit{TESS}}
\newcommand{\kepler}{\textit{Kepler}}
\newcommand{\ktwo}{\textit{K2}}

\title[Period changes of W UMa binaries]
{A statistical study of the period changes of W~UMa contact binaries from a century of eclipse timings and space photometry}

\author[S. Awiphan et al.]{Supachai Awiphan\href{https://orcid.org/0000-0003-3251-3583}{\includegraphics[scale=0.1]{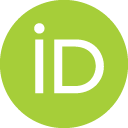}}$^{1}$,
Nawapon Nakharutai\href{https://orcid.org/0000-0002-3145-713X}{\includegraphics[scale=0.1]{orcid_icon}}$^{2}$\thanks{E-mail: nawapon.nakharutai@cmu.ac.th}, 
Parichart Pattarapanitchai\href{https://orcid.org/0000-0002-6480-330X}{\includegraphics[scale=0.1]{orcid_icon}}$^{2}$, 
Nantana Tonkham$^{2}$ and \newauthor
Suwanni Khitdi$^{2}$
\\
$^{1}$National Astronomical Research Institute of Thailand, 260 Moo 4, Donkaew, Mae Rim, Chiang Mai 50180, Thailand \\
$^{2}$Department of Statistics, Faculty of Science, Chiang Mai University, Chiang Mai 50200, Thailand
}

\date{Accepted XXX. Received YYY; in original form ZZZ}
\pubyear{2026}

\begin{document}
\label{firstpage}
\pagerange{\pageref{firstpage}--\pageref{lastpage}}
\maketitle

\begin{abstract}
We present a homogeneous study of the orbital period changes of contact binaries. Published times of minimum were converted to barycentric dynamical time and combined with 170\,647 new times of minimum measured from \tess\ and \ktwo\ photometry with an automated template fit. After correcting cycle-count errors and minimum types in the archival data, the sample contains 227\,231 timings of 306 systems over baselines of 8 to 133~yr. A significant secular period change is found in 224 systems, 125 increasing and 99 decreasing, with a median rate of $1.8\times10^{-7}$~\dyr. Cyclic signals with periods of 3.9 to 97~yr are detected in 138 systems. Their detection and periods depend on the length of the record, and injection tests show that some of the secular changes in these systems are unresolved cycles. The size of the period change increases with decreasing mass ratio and increasing fill-out factor, with a Spearman coefficient of 0.30 for the fill-out factor, independently of the data coverage. Systems with increasing periods are in deeper contact, with a median fill-out factor of 0.31 against 0.17, while the mass ratio is unrelated to the direction, which cannot be predicted for individual systems. Low-mass third bodies and the Applegate mechanism can both explain most cyclic signals. At a fixed coverage, cycles are more frequent in spotted, cooler and smaller systems, which suggests a contribution of magnetic activity, and many signals may be quasi-cyclic changes intrinsic to the binaries rather than strictly periodic.
\end{abstract}

\begin{keywords}
binaries: eclipsing -- binaries: close -- stars: evolution -- starspots --
methods: data analysis -- methods: statistical
\end{keywords}

\section{Introduction}
\label{sec:intro}

W~UMa-type contact binaries consist of two late-type stars that overfill their Roche lobes and share a common convective envelope. They are the most common eclipsing binaries among solar-type stars \citep{Rucinski2006}, and their importance reaches well beyond binary-star physics. They follow a period--luminosity--colour relation and are used as distance indicators \citep{Rucinski1997,Chen2018}. Contact binaries are thought to form from detached close binaries through angular momentum loss (AML) by magnetic braking, often helped by a tertiary companion through Kozai cycles with tidal friction \citep{Eggleton2006,Stepien2006,Fabrycky2007}. The time needed for AML to bring a detached binary into contact can explain the short-period cut-off of contact binaries near 0.22~d \citep{Rucinski1992,Stepien2006}, so the properties of contact binaries also constrain the efficiency of magnetic braking in low-mass stars.

The role of the tertiary companion is supported by observations. Most contact binaries are members of multiple systems \citep{Pribulla2006,Tokovinin2006}, and \citet{Tokovinin2006} found that 96\% of solar-type spectroscopic binaries with periods shorter than 3~d have a tertiary companion. They suggested that the periods of these binaries were shortened by angular momentum exchange with the companions. At the end of their evolution, contact binaries are expected to merge into a single star. This was observed for the red nova V1309~Sco, which was a contact binary before its outburst in 2008 \citep{Tylenda2011}. Therefore, contact binaries are targets for mass and angular momentum transfer, magnetic activity and the late evolution of close binaries.

The orbital period is the parameter that can be measured most precisely over the longest baseline, so period variations give the most direct observational test of these processes. The short orbital periods ($P\la1$~d) and deep, continuously varying light curves of contact binaries make the times of minimum light measurable to a few seconds. The resulting eclipse timing diagrams, which show the observed minus the calculated times of minimum (\OC), are among the most sensitive probes of the evolution of these systems. A secular change of the period, \dPdt, is usually attributed to mass transfer between the components, to AML through a magnetised wind, or to a combination of the two within the thermal relaxation oscillation picture \citep[e.g.][]{Lucy1976,Flannery1976,Qian2001,Liu2018}. Cyclic \OC\ variations are commonly interpreted as the light-travel-time effect (LTTE) caused by a third body \citep{Irwin1952} or as the result of magnetic activity cycles \citep{Applegate1992}. Since tertiary companions are common, the LTTE must be separated from the intrinsic period change of the binary. \citet{Nanouris2015} quantified the baselines needed to detect the different mechanisms. Period changes can also reveal systems that are close to merging. Before its outburst, V1309~Sco showed a rapidly decreasing period \citep{Tylenda2011}. However, the predicted merger of KIC~9832227 \citep{Molnar2017} was later ruled out after errors were found in the archival timings \citep{Socia2018}, which shows the need for reliable and homogeneous timing data.

Times of minimum of eclipsing binaries have been collected in several compilations, such as the atlas of \OC\ diagrams of \citet{Kreiner2001}, the up-to-date linear elements of \citet{Kreiner2004}, the \OC\ Gateway \citep{Paschke2006} and Bob Nelson's database of eclipsing-binary \OC\ files\footnote{Bob Nelson's Database of Eclipsing Binary O--C Files, American Association of Variable Star Observers (AAVSO), \url{https://www.aavso.org/bob-nelsons-o-c-files}, retrieved in 2026.\label{fn:nelson}}. These compilations provide the timings, but not the physical parameters of the systems. The most recent compilation of individually studied W~UMa-type contact binaries is the WUMaCat catalogue \citep{Latkovic2021}. It contains light-curve solutions for 688 systems taken from more than 450 publications. The catalogue lists a period change for 255 of them. Of these, 120 show a monotonic increase, 98 a monotonic decrease and 135 a cyclic variation, and 98 systems show both a monotonic and a cyclic change. However, WUMaCat lists only the type and rate of the period change reported in each source paper, and the times of minimum behind these measurements are not included.

Statistical studies of period changes have produced conflicting conclusions. From 30 W-subtype systems, \citet{Qian2001} found that systems with a mass ratio $q>0.4$ tend to show increasing periods, and those with $q<0.4$ tend to show decreasing periods. \citet{Dryomova2006} could not confirm this dichotomy for 73 systems, of which 35 showed increasing and 33 decreasing periods. Studies based on survey photometry gave mixed results. In the Optical Gravitational Lensing Experiment (OGLE) database \citep{Udalski1993}, \citet{Kubiak2006} measured the period changes of 569 contact binaries over 14 observing seasons. The significant rates were distributed nearly symmetrically around zero, with a half-width of about $3.5\times10^{-7}$~\dyr. In the All Sky Automated Survey (ASAS) \citep{Pojmanski2002}, \citet{Pilecki2007} selected 1711 eclipsing binaries and found 31 systems with high period-change rates over a 5-yr interval. Among the contact binaries in this subsample, decreasing periods were more common than increasing ones, 17 against 5. WUMaCat showed no correlation between the type of period variation and the mass ratio or subtype \citep{Latkovic2021}. The only exception was a tendency for larger fill-out factors in systems with increasing periods. Empirical period--mass relations \citep{Poro2022,Poro2026} now allow absolute parameters to be estimated for large samples. The question can therefore be revisited with a larger and more homogeneous set of period-change measurements.

Most period-change values in the literature come from heterogeneous analyses. Authors use different minima compilations, weighting schemes, time standards and model choices. At the same time, the \kepler\ \citep{Borucki2010}, \ktwo\ \citep{Howell2014} and Transiting Exoplanet Survey Satellite (\tess) \citep{Ricker2015} missions have delivered near-continuous light curves of thousands of eclipsing binaries \citep{Prsa2011,Kirk2016,Prsa2022}, and eclipse timings from these data reach a precision of a few seconds \citep{Conroy2014,Borkovits2016}. These timings are still rarely included in long-baseline \OC\ studies. In this work we build a uniform data set. We combine the published ground-based timings, converted to a common time standard, with 170\,647 minima that we measure from space-based photometry, and we process all systems with the same automated pipeline. We then apply statistical and machine-learning methods to check whether the secular and cyclic period changes depend on the physical parameters of the systems, and whether the cyclic changes can be explained by third bodies or by magnetic activity.

The paper is organised as follows. \Cref{sec:data} presents the data and \Cref{sec:minima} the measurement of the space-based minima. The construction of the \OC\ diagrams and of the resulting \OC\ catalogue is described in \Cref{sec:oc}. The secular and cyclic period changes are measured in \Cref{sec:secular,sec:cyclic}, while their relation to the physical parameters is tested in \Cref{sec:stats}. \Cref{sec:discussion} discusses the results and summarises our study.

\section{Data}
\label{sec:data}

The analysis needs three kinds of data for the same systems, namely a catalogue of physical parameters, a long record of ground-based times of minimum, and recent space photometry from which precise minima can be measured. This section describes each of them and the steps that make them homogeneous.

\subsection{Sample and physical parameters}
\label{sec:wumacat}

The input sample is WUMaCat \citep{Latkovic2021}, which lists 688 W~UMa-type contact binaries with published light-curve solutions. For each system, the catalogue gives the orbital period, mass ratio, inclination, surface potential, fill-out factor, relative radii and component temperatures, together with the absolute parameters and the period-change rate where available. WUMaCat also provides the cross-identifications of the systems with the second data release of \textit{Gaia}, DR2 \citep{GaiaDR2}, the Large Sky Area Multi-Object Fibre Spectroscopic Telescope (LAMOST) survey \citep{Cui2012} and broad-band photometric catalogues, where we use these given values.

The equatorial coordinates, which are needed for the time conversion below, were taken from the \textit{Gaia} cross-match. For systems without a \textit{Gaia} position, we used the target coordinates in the headers of their \tess\ light curves. The 13 systems without either position were converted without the light-travel-time terms, which changes their times by less than 4~s. The physical parameters used in this work are summarised in \Cref{sec:stats}.

\subsection{Ground-based times of minimum}
\label{sec:litminima}

The ground-based timings were taken from Bob Nelson's database of eclipsing-binary \OC\ files hosted by the AAVSO (see footnote~\ref{fn:nelson}), which collects the published times of minimum of each system in one spreadsheet. Matching the designations with WUMaCat, by constellation and variable-star name or by the survey designation, gave 388 systems with 64\,914 timings. For each timing we read the time of minimum, whether it is a primary or a secondary minimum, the published uncertainty, the observing technique and the epoch number assigned in the database. The technique is given by the column in which the database lists the \OC\ value, which is one of visual, photographic, photoelectric, CCD or unspecified. The 520 timings that the database attributes to \tess\ were removed, because we measure these minima ourselves (\Cref{sec:minima}). Each file also gives a linear ephemeris fitted to all its timings, which we adopted as the initial ephemeris of the system. For 3 systems this ephemeris has half the WUMaCat period, so that every minimum is counted as a cycle; their periods were doubled.

The timings are heliocentric Julian dates (HJD) in the Coordinated Universal Time (UTC) scale, or in UT before 1960, while the space-based minima are barycentric dates in the Barycentric Dynamical Time (TDB) scale. The difference between the two standards is dominated by the difference between Terrestrial Time (TT) and UTC, which grew from about 0~s in 1900 to 69~s today, so it varies slowly over the century covered by the data and could mimic a period change. We therefore converted every ground-based timing to barycentric Julian dates in TDB, denoted by BJD$_\mathrm{TDB}$ \citep{Eastman2010}. The heliocentric light-travel time was first removed to recover the geocentric time, which was then transformed to TDB, and the barycentric light-travel time was added, using the coordinates of the system. Since UTC is not defined before 1960, the conversion to TT used $\Delta T=\mathrm{TT}-\mathrm{UT}$ from the polynomial approximations of \citet{Espenak2006} for those dates. The corrections range from $-7$ to 74~s. Their effect on the measured period changes is quantified in \Cref{sec:tdb}.

\begin{figure}
\centering
\includegraphics[width=\columnwidth]{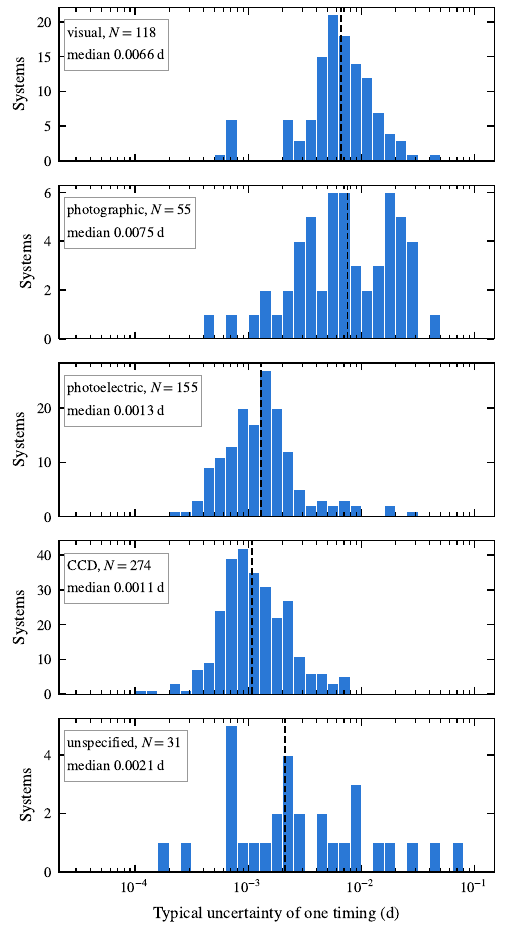}
\caption{Distributions of the typical uncertainty of one ground-based timing for each observing technique, estimated per system from pairs of timings less than 30~d apart. The dashed lines mark the medians, which are adopted for timings without a published uncertainty.}
\label{fig:techerr}
\end{figure}

About 53\% of the ground-based timings have no published timing uncertainty. Instead of a single default value, we estimated a typical uncertainty for each observing technique from the data themselves. For every system and technique, we took all pairs of consecutive timings obtained less than 30~d apart, over which any long-term variation is negligible, and computed the robust standard deviation of the differences of their \OC\ values divided by $\sqrt2$. \Cref{fig:techerr} shows the distributions of these values over the systems. Their medians, $6.6\times10^{-3}$~d for visual, $7.5\times10^{-3}$~d for photographic, $1.3\times10^{-3}$~d for photoelectric, $1.1\times10^{-3}$~d for CCD and $2.1\times10^{-3}$~d for unspecified timings, were adopted where no uncertainty was published. The visual and photographic timings are thus five to seven times less precise than the photoelectric and CCD timings, as expected for visual and photographic methods. The weights are refined further in \Cref{sec:errors}.

\subsection{Space-based photometry}
\label{sec:space}

We retrieved the light curves from the Mikulski Archive for Space Telescopes (MAST) with \texttt{lightkurve} \citep{Lightkurve2018}, searching each WUMaCat name for \kepler, \ktwo\ and \tess\ products. The missions observe in segments, which are the quarters of \kepler, the campaigns of \ktwo\ and the sectors of \tess. For the same segment, several products may exist, because the data were processed by different pipelines or at different cadences. We kept exactly one light curve per segment, chosen in the following order of preference:
\begin{itemize}
\item the light curve of the \tess\ eclipsing-binary catalogue \citep{Prsa2022}, which is always used when it exists for the segment;
\item the \kepler\ or \ktwo\ project pipeline;
\item the Science Processing Operations Center pipeline, SPOC \citep{Jenkins2016};
\item the TESS-SPOC full-frame-image pipeline \citep{Caldwell2020};
\item the Quick-Look Pipeline, QLP \citep{Huang2020};
\item community products, EVEREST \citep{Luger2016} and K2SFF \citep{Vanderburg2014}, only for segments without any official product.
\end{itemize}
Within the chosen pipeline we took the shortest available cadence. The mission time stamps, the \tess\ and \kepler\ barycentric Julian dates BTJD and BKJD, were converted to BJD$_\mathrm{TDB}$ by adding 2457000 and 2454833~d, respectively. Cadences with missing time or flux values were discarded. For the 354 systems with usable ground-based data (\Cref{sec:groundclean}), 1807 segments with a light curve were found, 1789 from \tess\ and 18 from \ktwo. Of the \tess\ files, 3 contain no data. Each light curve was normalised to its median. Outliers beyond five robust standard deviations were removed.

A light curve may not show the catalogued binary, because the target is blended with a brighter variable or the aperture is centred on another star. We therefore vetted every light curve. A contact binary has its strongest Lomb--Scargle peak at $P/2$, or at $P$ when the two minima differ strongly. We computed the periodogram at frequencies above 0.5~d$^{-1}$, so that slow instrumental trends are ignored, and rejected a segment if its strongest peak agreed within 0.5\% with neither $P/2$ nor $P$, for both the WUMaCat period and the period of the initial ephemeris, or if its peak-to-peak variation was below 0.1\%. This rejected 13 segments of 3 systems. For example, the \tess\ light curves of BW~Dra are dominated by its visual companion BV~Dra, which has $P=0.350$~d.

\section{Times of minimum from space photometry}
\label{sec:minima}

The space-based minima carry the most recent part of every \OC\ diagram, and they must be measured in the same way for all systems, cadences and pipelines. We therefore measured every eclipse with one method, a fit of an empirical template of the light curve itself. This section explains how the template is built and how each eclipse is fitted.

\subsection{Local period and template}
\label{sec:template}

The template of a light curve is its own average shape. To obtain it, we fold the segment with a local ephemeris, take the median flux in phase bins and interpolate the medians with a cubic spline. The local period was found by a grid search around the catalogue period that minimises the phase-dispersion statistic of \citet{Stellingwerf1978},
\begin{equation}
D=\frac{1}{N_\mathrm{b}\,s^{2}}\sum_{j=1}^{N_\mathrm{b}}s_j^{2},
\label{eq:pdm}
\end{equation}
where $s_j^{2}$ is the flux variance in phase bin $j$, the sum runs over the $N_\mathrm{b}\le50$ bins that contain more than five points, and $s^{2}$ is the total variance. A wrong period, or a segment in which the cycle count is broken, smears the folded light curve, so that the flux within one phase bin scatters as much as the whole light curve and $D$ approaches unity. The grid spans $\pm0.5\%$ of the catalogue period with a step that keeps the phase drift over the segment below 0.002, and the best grid point was refined by a bounded one-dimensional minimisation. Segments with $D>0.3$ at the best period were rejected (82 segments). The median $D$ of the accepted segments is 0.01. Furthermore, 23 segments were cut because their phase coverage was too poor to build a template and 11 segments were cut because no eclipse could be fit.

The zero point of the local ephemeris was placed at the deepest phase bin, and the template was built from 50--300 phase bins, about 15 cadences per bin. Its two minima, near phases 0 and 0.5, were located at the centre of symmetry of the template, that is, the phase about which the template is most symmetric within $\pm0.08$ in phase. This is the same definition of the time of minimum as in the method of \citet{Kwee1956}, and it is applied in the same way to primary and secondary minima and to all segments. Because the template is built from the segment itself, it includes the eclipse shape, the cadence smearing and the average spot configuration of that segment. The two minima are located independently, so the secondary minimum need not lie exactly half a period after the primary one. The two centres of the templates differ from half a period by a median of 41~s (90th percentile 170~s), the size of the primary--secondary offsets measured from the timings in \Cref{sec:errors}.

\subsection{Template fit of individual eclipses}
\label{sec:tfit}

With the local ephemeris, the time of every primary and secondary minimum inside the segment can be predicted. Every predicted eclipse was fitted with the model 
\begin{equation}
F(t)=A+B\,\mathcal{T}\!\left(\frac{t-T_\mathrm{ref}-\delta}{P}\right),
\label{eq:template}
\end{equation}
where $\mathcal{T}(\phi)$ is the template of \Cref{sec:template} as a function of orbital phase $\phi$, continued periodically, $P$ is the local period and $T_\mathrm{ref}$ its zero point. $\delta$ is the time shift, and $A$ and $B$ are a free offset and scale, which absorb changes of the light level within a segment. For a given $\delta$ the coefficients $A$ and $B$ follow from linear least squares, and $\delta$ was found by minimising $\chi^2$, first on a grid and then with a bounded search. The half-width of the fitted window is $\min[\max(0.08P,\,6\,\Delta t),\,P/4]$, that is, at least the core of the eclipse, $\pm0.08P$, and at least six cadences on each side of the minimum, but never more than a quarter of the period. Here the cadence $\Delta t$ is the median time between consecutive flux measurements of the light curve, from 20~s to 30~min. The time of minimum is the shifted centre of symmetry of the template. Its uncertainty is $\sigma_T=(2/\chi^{2\prime\prime})^{1/2}$, where $\chi^{2\prime\prime}=\partial^2\chi^2/\partial\delta^2$ is evaluated at the best-fitting $\delta$. If the reduced chi-squared $\chi^2_\nu=\chi^2/\nu$ exceeds unity, with $\nu=N-3$ degrees of freedom for $N$ fitted points and the three free parameters $A$, $B$ and $\delta$, $\sigma_T$ is multiplied by $\sqrt{\chi^2_\nu}$.

An eclipse was discarded if the fit failed, if fewer than three cadences fell on either side of the minimum, if the core of the eclipse contained a gap, or if the fitted minimum fell more than $0.05P$ from the predicted time. A final cut removes partially covered eclipses, flares and momentum dumps. Because the precision differs by more than an order of magnitude between cadences, this cut is relative, that is, a minimum was rejected when its uncertainty or $\chi_\nu^2$ exceeded five times the median of its segment. This removed 3363 of the 194\,615 fitted eclipses (1.7\%) and left 191\,252 minima in 1675 segments of 330 systems. The median uncertainties of the accepted minima are 3~s for cadences up to 150~s, 6~s for 200--600~s and 69~s for 30-min data.

\section{Construction of the O--C diagrams}
\label{sec:oc}

The main difficulty of century-long \OC\ diagrams is a homogeneous cycle count. Historical timings are sparse, separated by gaps of thousands of cycles, and listed with a minimum type that is sometimes wrong. A period error of only $10^{-6}$~d accumulates to $0.1P$ over $3\times10^{4}$ cycles, so an ephemeris that is good enough for one decade can assign the wrong epoch to timings of another. The ground-based data were therefore cleaned and aligned first on their own, then merged with the space-based minima and aligned again, before the primary eclipse and the period were checked against the light curves.

Throughout, the epoch of a timing $T$ relative to an ephemeris $(T_0,P)$ is
\begin{equation}
E=\frac{1}{2}\,\mathrm{round}\!\left[\frac{2\,(T-T_0)}{P}\right],
\label{eq:epoch}
\end{equation}
so that primary minima have integer and secondary minima half-integer epochs. The residual is
\begin{equation}
(O\!-\!C)=T-(T_0+P\,E).
\label{eq:oc}
\end{equation}
\Cref{eq:epoch} gives the correct epoch only while the accumulated error of the ephemeris stays below $P/4$. Beyond that, a timing is assigned to the neighbouring half cycle and appears in the diagram displaced by $P/2$ or $P$; the alignment below repairs such jumps.

\subsection{Ground-based data cleaning}
\label{sec:groundclean}

If the sorted epochs of a system contained a gap longer than $10^{4}$ cycles, only the data after the last such gap were kept, because the cycle count cannot be carried reliably across it. This removed 2203 timings of 170 systems; a further 1663 duplicate entries were dropped. A linear ephemeris $T=T_0+PE$ was then fitted by Markov chain Monte Carlo sampling with \texttt{emcee} \citep{Foreman-Mackey2013}, with the Gaussian likelihood
\begin{equation}
\ln\mathcal{L}=-\frac{1}{2}\sum_i\left(\frac{T_i-T_0-PE_i}{\sigma_i}\right)^{2},
\label{eq:like}
\end{equation}
a uniform prior on $P>0$ and a prior restricting $T_0$ to within $0.25P$ of the initial value. We used 32 walkers started from the maximum-likelihood solution and 2500 steps, of which the first 500 were discarded, and adopted the posterior medians.

Cycle-count errors were then corrected with a backward alignment. The reference epoch was moved to the most recent timing, which is the best constrained part of the diagram. Going backwards in time from the second-to-last timing $i$, we predicted its residual $(O\!-\!C)_\mathrm{exp}$ from a straight line fitted to the accepted timings within the following $10^{4}$ cycles if there were at least ten of them, and otherwise from the residual of the nearest accepted later timing. For each trial shift $s\in\{0,\pm\tfrac12,\pm1,\pm\tfrac32,\pm2\}$ we computed $|(O\!-\!C)_i-sP-(O\!-\!C)_\mathrm{exp}|$, adopted the shift that minimises it, and replaced the epoch $E_i$ by $E_i+s$. The timing was accepted if the remaining difference was below
\begin{equation}
\delta_\mathrm{max}=\max\!\left(0.1P,\;0.5P\,\frac{|E_j-E_i|}{10^{4}}\right),
\label{eq:tol}
\end{equation}
where $E_j$ is the epoch of the nearest accepted later timing, so that the tolerance grows with the extrapolation. Beyond $5\times10^{3}$ cycles, the tolerance exceeds $P/4$, so the test then rejects only timings that would need a shift of more than two cycles. Timings that failed the test were excluded (1114 in total), and systems with five or fewer accepted timings were dropped. A linear fit to the accepted residuals updated the ephemeris. Finally, isolated discrepant timings such as misprints were removed with a running filter. A timing was rejected if it deviated from the mean of the other accepted timings within $\pm2000$ cycles, of which there had to be at least three, by more than five standard deviations and by more than 0.05~d. The absolute floor prevents the filter from removing points where a dense cluster of precise timings makes the local standard deviation very small. It removed 8 timings of 7 systems, and 354 systems kept a cleaned ground-based diagram. Systems were lost in this step when too few usable timings remained. For example, 78 of the 80 timings of V1044~Her lie before a gap of more than $10^{4}$ cycles and were removed by the gap truncation, and only 7 timings are listed for V1071~Per, of which 4 failed the alignment test.

The alignment applied a half-cycle shift to 4689 accepted timings and a shift of one or more cycles to 910 timings, in 79 systems (20\% of the 388 matched systems). Most of these shifts repair the epoch assignment of \Cref{eq:epoch} for old timings with a large \OC\ rather than errors in the database. To count the errors of the database itself, we compared our final epochs with the epochs listed in it. For correctly numbered timings the two differ by a constant. Among the 56\,552 ground-based timings of the \OC\ catalogue that have an epoch in the database, 1144 timings in 79 systems deviate from the constant offset of their system by a half cycle, i.e.\ they were listed with the wrong minimum type, and 36 timings in 7 systems deviate by an integer number of cycles. Altogether 80 of the 306 systems (26\%) contain at least one such timing, and these timings make up 2.1\% of the 56\,552.

\subsection{Merging with space-based minima and primary-eclipse verification}
\label{sec:merge}

The space-based minima were assigned epochs with the cleaned ground-based ephemeris and merged with the ground-based timings of the same system. The merged diagram passed once more through the gap truncation, the backward alignment and the running filter, now anchored by the space-based minima at its recent end. Systems were kept if they had more than five ground-based and at least one space-based timing and a total baseline of more than $10^{4}$ cycles, which corresponds to 6--30~yr for the periods in the sample. Shorter baselines are too short to detect secular changes of the typical size against the timing noise \citep{Nanouris2015}, and they cover only a fraction of the typical cyclic variations, so that the two cannot be separated (\Cref{sec:reliability}). Of the 191\,252 accepted space-based minima, 18\,323 belong to the 24 systems that fail these criteria, 16 with a baseline below $10^{4}$ cycles and 8 with five or fewer ground-based timings, and 2282 were rejected by the alignment and the running filter, so that 170\,647 enter the \OC\ catalogue.

The primary (deeper) minimum must be identified consistently, because a half-cycle error changes the sign convention of the epochs, although not \dPdt. The template of every segment shows which of its two minima is deeper. Where the depths differ by more than 0.005 in normalised flux, the deeper minima must have integer epochs; if most of them had half-integer epochs, the reference epoch was moved by $P/2$ and all epochs by $-\tfrac12$. For 54 systems the primary identified in this way is the minimum that the database lists as secondary. Finally, the reference epoch was moved to the most recent primary minimum, so that $E=0$ or $E=0.5$ for the last timing, which leaves every residual unchanged and, because the precise space-based minima dominate the weights, nearly decorrelates $T_0$ and $P$ in the subsequent fits.

\subsection{Period checks and the \OC\ catalogue}
\label{sec:sample}

\begin{figure*}
\centering
\includegraphics[width=\textwidth]{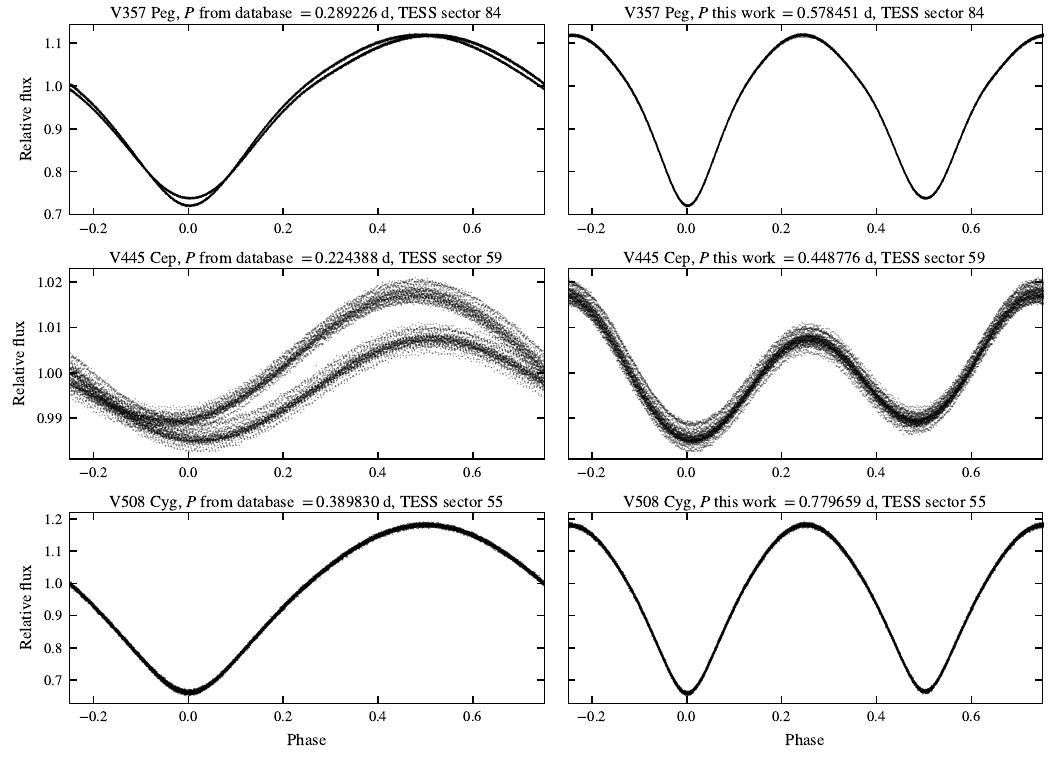}
\caption{One \tess\ segment of each of the three systems whose ephemeris in the database has half the orbital period, folded with the period from the database (left) and with the period of this work, twice that value (right). The panel titles give the periods and the \tess\ sectors. Phase zero is the deepest point of the segment.}
\label{fig:doubled}
\end{figure*}

The period of each final ephemeris was compared with two independent values, the photometric period of the space light curves (\Cref{sec:template}) and the WUMaCat period. No final ephemeris has half the photometric period, because the three ephemerides of the database with half the orbital period had already been doubled when the data were read (\Cref{sec:litminima}). These three systems are V357~Peg, V445~Cep and V508~Cyg. \Cref{fig:doubled} shows one \tess\ segment of each, folded with the database period and with twice that period. With the database period, the two halves of the orbit are folded onto each other. Where the two minima or the two maxima differ, as the minima of V357~Peg and the maxima of V445~Cep, the folded light curve splits into two branches, which cannot happen if the period is correct. With the doubled period, each light curve shows the two minima and two maxima of a contact binary, with depths that differ by 0.015, 0.004 and 0.005 in normalised flux. For V508~Cyg the two minima and the two maxima are almost equal, but the doubled period is the one that agrees with WUMaCat and with the photometric period from the phase-dispersion search of \Cref{sec:template}. All three systems pass the period checks. Systems whose timing period disagrees with the photometric period, or whose period differs from WUMaCat by more than 0.2\%, carry a flag. There are 8 flagged systems, BU~Vel, DN~Aur, HV~UMa, TW~Cru, V1067~Her, V376~And, V407~Peg and Y~Sex. They are kept in all analyses, and the main statistics are repeated without them in \Cref{sec:robust}.

\begin{figure}
\centering
\includegraphics[width=\columnwidth]{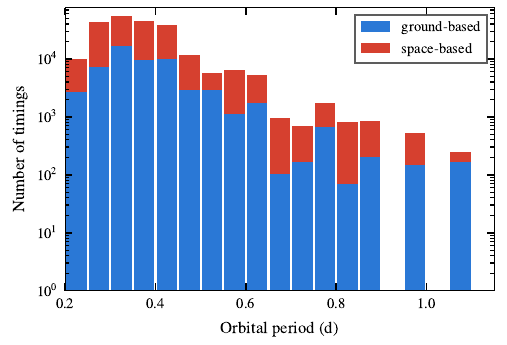}
\caption{The \OC\ catalogue: number of ground-based (blue) and space-based (red, stacked) timings per orbital-period bin, on a logarithmic scale.}
\label{fig:sample}
\end{figure}

\begin{figure}
\centering
\includegraphics[width=\columnwidth]{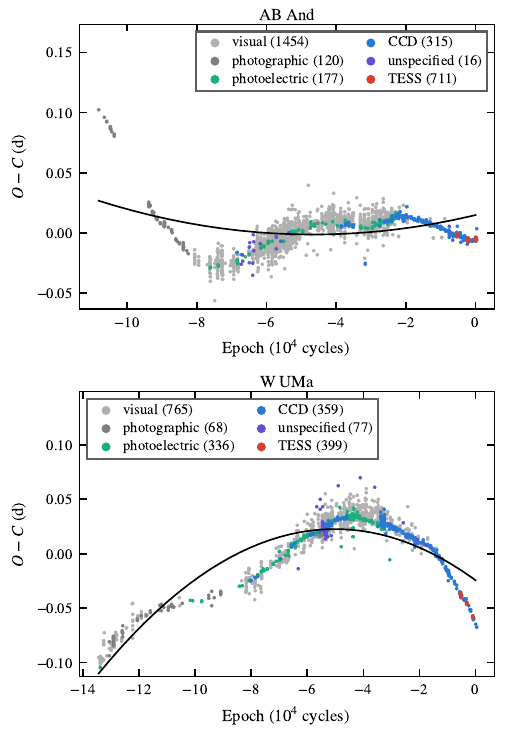}
\caption{Final \OC\ diagrams of AB~And and W~UMa, coloured by observing technique, with the numbers of timings in the legends. Epoch zero is the most recent primary minimum. The solid line is the adopted quadratic ephemeris, fitted to the 30-d normal points (\Cref{sec:quadfit}).}
\label{fig:oc}
\end{figure}

The number of systems decreases through the processing from 688 in WUMaCat to 388 with timings in the \OC\ files, 354 with a cleaned ground-based \OC\ diagram, 330 with template-fit space-based minima and 306 in the final sample after merging and selection. The \OC\ catalogue comprises 306 systems with 227\,231 timings, of which 56\,584 are ground-based (18\,381 visual, 1434 photographic, 8721 photoelectric, 26\,770 CCD and 1278 unspecified), 166\,017 are from \tess\ and 4630 from \ktwo. The 170\,647 space-based minima, 75\% of all timings, are new measurements of this work. None of the \kepler\ field systems has ground-based timings in the database, so no \kepler\ minima enter the \OC\ catalogue. The median system has 566 timings, from 77 to 7070, with a median of 70 ground-based timings. The baselines range from 8 to 133~yr with a median of 30~yr, or $1.0\times10^{4}$--$1.5\times10^{5}$ cycles, and the orbital periods from 0.22 to 1.09~d with a median of 0.38~d. \Cref{fig:sample} shows how the timings are distributed over the orbital period, and \Cref{fig:oc} shows two representative \OC\ diagrams.

\section{Secular period changes}
\label{sec:secular}

A constant rate of period change, \dPdt, appears in an \OC\ diagram as a quadratic curve. In a contact binary, it is expected from mass transfer between the components and from angular momentum loss through a magnetised wind, which always shortens the period. Its sign and size therefore connect the timings with the evolution of the binary. However, a curvature can also be produced by noise or by part of a slow cycle. This section describes the weighting and the fit, tests the reliability of the classification, and then presents the results.

\subsection{Timing uncertainties and normal points}
\label{sec:errors}

The formal uncertainties of the timings are not reliable weights. Many ground-based uncertainties are the technique defaults of \Cref{sec:litminima}, and the uncertainties of the space-based minima do not include the timing variations caused by spots and by the difference between primary and secondary minima. We therefore rescaled the uncertainties of each system separately for three groups of timings, namely visual and photographic, photoelectric and CCD (including the unspecified ones), and space-based. The data were divided into time bins of 30~d. Within one bin, any secular or cyclic variation is constant, so the scatter of the residuals about their weighted mean measures only the timing noise. For each group we computed
\begin{equation}
\chi^2_\nu=\frac{1}{\sum_k(n_k-1)}\sum_k\sum_{i\in k}\left(\frac{(O\!-\!C)_i-\overline{(O\!-\!C)}_k}{\sigma_i}\right)^2,
\label{eq:chi2bin}
\end{equation}
where $k$ runs over the bins with $n_k\ge2$ timings of the group, $\overline{(O\!-\!C)}_k$ is their weighted mean and $\nu=\sum_k(n_k-1)$ is the number of degrees of freedom, and multiplied the uncertainties by the scale factor $s=\sqrt{\max(1,\chi^2_\nu)}$. Groups with $\nu<5$ were left unchanged. The median scale factors are 1.0 for the visual and photographic, 2.9 for the photoelectric and CCD, and $s_\mathrm{space}=15.2$ for the space-based timings. The first value confirms the technique defaults. The last shows that, at the precision of the template fits, the space-based minima of a contact binary scatter far more than their photometric uncertainty, mainly because spots shift the minima \citep{Kalimeris2002,Tran2013}.

The timings were then averaged into normal points with inverse-variance weights. A normal point is the weighted mean of all timings of a system that fall into the same 30-d bin, so the number of normal points of a system is the number of 30-d bins that contain at least one timing. It ranges from 5 to 575 with a median of 43. The uncertainty of a normal point is the larger of the formal error of the weighted mean and the standard error of the points in the bin. Normal points make each observing season or \tess\ sector count once. Without them, the thousands of \tess\ minima, which cover only the last few years, would dominate both the quadratic fit and the periodogram of the residuals.

Spots shift the primary and secondary minima in opposite directions. In the space photometry, the median \OC\ of the primary and of the secondary minima of the same segment differ by a median of 42~s in absolute value. In a \tess\ sector both types are observed equally often, with a median fraction of primaries of 0.50 per space-based bin, so the shifts largely cancel in the normal point and only increase the scatter within the bin, which contributes to the large $s_\mathrm{space}$. A ground-based bin, in contrast, often contains a single timing or only one type of minimum. Of the 21\,149 ground-based bins, 68\% contain only primary or only secondary minima, and 35\% of those with at least two timings, while 57\% of all ground-based timings are primary minima. Such a bin is displaced by about half the primary--secondary offset, a median of 18~s. This is small compared with the ground-based timing uncertainties of 1--10~min (\Cref{fig:techerr}) and with the jitter of the fit (below), but it would not average out if an observer preferred one type of minimum over a whole season. We therefore repeated the secular fits of \Cref{sec:quadfit} with the primary minima only, and with every timing corrected by half the median primary--secondary offset measured from the space photometry of the same system. With the primary minima only, 31 of the 306 systems change class, all between a significant change and none, which is expected when half of the data are removed; no sign changes, and the rates correlate with the adopted ones with $\rho_\mathrm{s}=0.97$. The correction changes the class of 6 systems, again without a change of sign, and the rates by a median of $0.03\sigma$. An unequal mix of primary and secondary minima therefore does not drive the secular results.

\subsection{Quadratic ephemeris and classification}
\label{sec:quadfit}

The normal points of each system were fitted with either a linear ephemeris,
\begin{equation}
(O\!-\!C)=c_0+c_1E,
\label{eq:lin}
\end{equation}
or a quadratic ephemeris
\begin{equation}
(O\!-\!C)=c_0+c_1E+c_2E^{2},
\label{eq:quad}
\end{equation}
by weighted least squares. A long-term variation that the quadratic model does not describe, such as a cyclic change, leaves residuals larger than the normal-point uncertainties. We therefore added a jitter term $\sigma_\mathrm{jit}$ in quadrature to the normal-point uncertainties and chose its value such that the quadratic fit has $\chi^2_\nu=1$. The median jitter is $3.4\times10^{-3}$~d, with an interquartile range of $1.6\times10^{-3}$--$7.0\times10^{-3}$~d. The jitter prevents the most precise recent points from dominating the fit and gives realistic uncertainties of the coefficients in the presence of correlated noise. The uncertainty of $c_2$ adopted below is the larger of this value and the formal uncertainty from a fit to all individual timings. The secular period change is
\begin{equation}
\frac{\mathrm{d}P}{\mathrm{d}t}=\frac{2c_2}{P}\times365.25~\dyr,
\label{eq:dpdt}
\end{equation}
where $c_2$ and $P$ are measured in days \citep[e.g.][]{Dryomova2006}.

Two conditions decide whether a system has a secular change. The first compares the linear and quadratic models with the corrected Akaike information criterion, AICc \citep{Akaike1974,Hurvich1989}. The Akaike weight $w_\mathrm{quad}$ of the quadratic model \citep{Burnham2002} is the relative probability that the quadratic model is a better description of the data, and we required $w_\mathrm{quad}\ge0.9$. The second requires that the curvature is not merely preferred but measured, $|c_2|/\sigma_{c_2}\ge3$. For Gaussian uncertainties a curvature of three standard deviations arises by chance in only 0.3\% of the cases, whereas a limit of two standard deviations would let through about 5\%, or some 15 false detections among 300 systems, and a higher limit would reject changes that are genuine but small. The injection tests below confirm a false-positive rate below 1\% for the full procedure. A system that passes both tests has an increasing period if $c_2>0$ and a decreasing period if $c_2<0$. All other systems are classified as showing no significant secular change.

\subsection{Reliability of the classification}
\label{sec:reliability}

The classification depends on three choices, the width of the normal-point bins, the threshold on the Akaike weight and the significance limit. We tested them by repeating the classification for all 27 combinations of bins of 10, 30 and 60~d, $w_\mathrm{quad}\ge0.5$, 0.9 or 0.95, and $|c_2|/\sigma_{c_2}\ge2$, 3 or 4 (\Cref{tab:sens}). The threshold on the Akaike weight has no effect at the adopted significance limit. With 30-d bins, $w_\mathrm{quad}\ge0.5$, 0.9 and 0.95 all give the same 224 systems with a secular change, because the weights of the systems near the limit are close to 0 or 1. The significance limit matters more. With 30-d bins and $w_\mathrm{quad}\ge0.9$, limits of $2\sigma$ and $4\sigma$ give 237 and 197 systems and change the class of 4\% and 9\% of the systems. Bins of 10 and 60~d give 241 and 212 systems and each changes 7\%. Over the nine threshold combinations with 30-d bins, the number ranges from 197 to 259, so the adopted values lie in a stable range.

\label{sec:injection}
To find out how often the analysis detects a secular change that is not there, and how often it misses one that is, we injected synthetic signals into 100 randomly chosen systems. Each synthetic diagram keeps the real epochs, uncertainties, technique mix and jitter of the system. The noise of each timing was drawn independently from its rescaled uncertainty, and a jitter term was drawn once per 30-d bin and added to all timings of that bin. We simulated three cases, with 200 realisations each per system:
\begin{itemize}
\item a linear ephemeris without curvature;
\item a quadratic ephemeris with $|\dPdt|$ drawn log-uniformly between $10^{-8}$ and $10^{-5}$~\dyr\ and a random sign;
\item a sinusoid without a quadratic term, with a period drawn log-uniformly between 3~yr and twice the baseline and a semi-amplitude drawn log-uniformly between $10^{-3}$ and $5\times10^{-2}$~d.
\end{itemize}
Every synthetic diagram passed through the full chain of rescaling, normal points, quadratic fit, classification and periodogram search (\Cref{sec:cyclic}).

\begin{figure}
\centering
\includegraphics[width=\columnwidth]{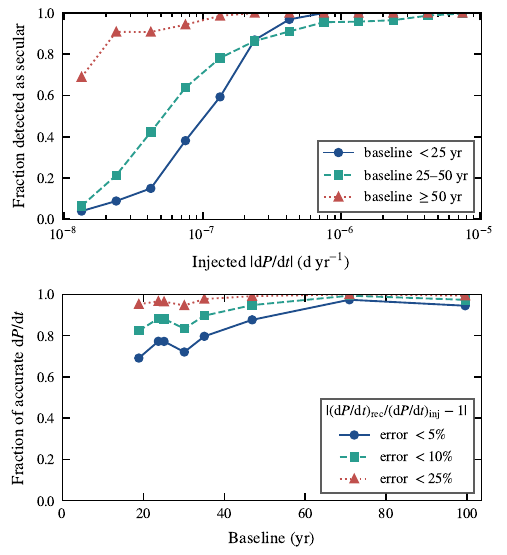}
\caption{Injection tests with quadratic terms. Top: fraction of injected quadratic terms detected as a secular change, against the injected rate, for three ranges of the baseline. Bottom: fraction of the detected rates with $|\dPdt|>10^{-7}$~\dyr\ whose relative error $|(\dPdt)_\mathrm{rec}/(\dPdt)_\mathrm{inj}-1|$ is below 5\%, 10\% and 25\%, against the baseline, in 8 bins with equal numbers of simulations.}
\label{fig:injsec}
\end{figure}

\Cref{fig:injsec} shows the results for the injected quadratic terms. A secular change is detected in 0.8\% of the diagrams without curvature. This is above the 0.3\% expected for Gaussian noise at $3\sigma$, because $\sigma_{c_2}$ is itself estimated from the same normal points, so that $|c_2|/\sigma_{c_2}$ has heavier tails than a normal distribution. The excess is therefore largest for few normal points: the false-positive rate is 1.1\% for the quarter of the simulated systems with the fewest normal points (at most 27) and 0.5\% for the quarter with the most (more than 97). Half of the injected quadratic terms are detected at $|\dPdt|\approx7\times10^{-8}$~\dyr\ and 90\% at $4\times10^{-7}$~\dyr, and the detection limit is lower for longer baselines (\Cref{fig:injsec}, top). For the detected terms with $|\dPdt|>10^{-7}$~\dyr, the relative error of the recovered rate has a median consistent with zero and a scatter of 1.2\%, and the sign is always correct. The fraction of accurate rates grows with the baseline (\Cref{fig:injsec}, bottom). More than 90\% of the rates are accurate to 10\% for baselines longer than about 40~yr, and to 5\% for baselines longer than about 70~yr.

\begin{figure}
\centering
\includegraphics[width=\columnwidth]{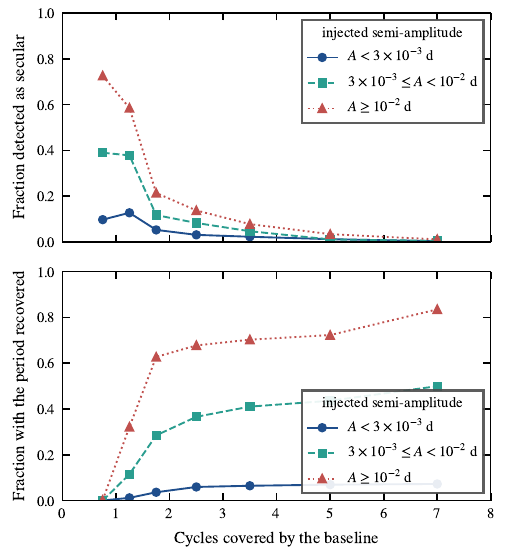}
\caption{Injection tests with pure sinusoids, for three ranges of the injected semi-amplitude $A$, against the number of cycles covered by the baseline. Top: fraction of the sinusoids that are wrongly detected as a secular change. Bottom: fraction of the sinusoids whose period is recovered by the periodogram search within 20\% of the injected period.}
\label{fig:injsin}
\end{figure}

The injected sinusoids answer two questions (\Cref{fig:injsin}). First, a pure sinusoid can be mistaken for a secular change, because a partial cycle is locally indistinguishable from a parabola. This happens in 44\% of the cases with less than one cycle within the baseline, in 29\% with one to two cycles and in 4\% with more than two cycles. Larger amplitudes are mistaken more often (\Cref{fig:injsin}, top). Applying these probabilities to the dominant cyclic signals of the 117 real systems that have both a secular change and a cyclic signal predicts that about 25 of the secular detections may be produced by unresolved cycles. The second question is how often the periodogram search of \Cref{sec:cyclic} recovers the injected sinusoid with a period within 20\% of the true one (\Cref{fig:injsin}, bottom). The recovery grows with the number of cycles covered and with the amplitude, but stays below 10\% for semi-amplitudes below $3\times10^{-3}$~d at any number of cycles.

\subsection{Effect of the time conversion}
\label{sec:tdb}

The conversion of the ground-based timings to BJD$_\mathrm{TDB}$ (\Cref{sec:litminima}) changes the times by up to 74~s, and the change grows over the century in the same way as TT$-$UTC. The correction is itself a time series. Applying the same normal points and the same fit to the correction alone therefore gives the bias that it would introduce into \dPdt\ if it were ignored. The median bias is $3.3\times10^{-9}$~\dyr, or 0.16 times the uncertainty of \dPdt, and it exceeds the uncertainty in 6 systems.

\begin{figure}
\centering
\includegraphics[width=\columnwidth]{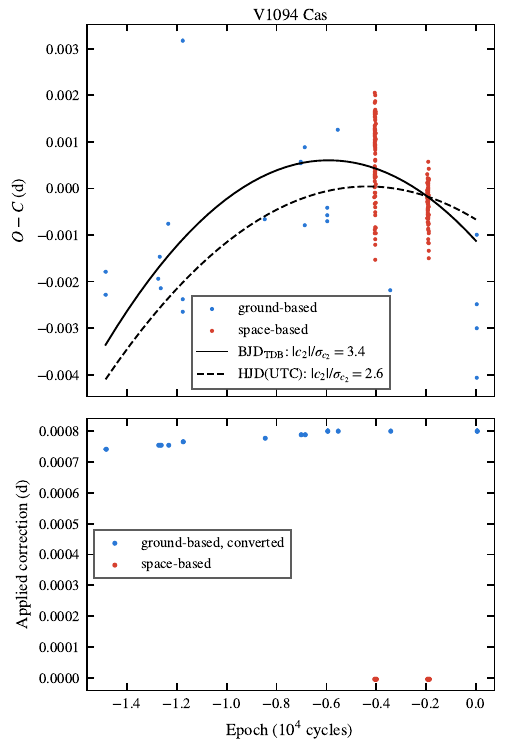}
\caption{Effect of the time conversion for V1094~Cas. Top: \OC\ diagram with the ground-based timings converted to BJD$_\mathrm{TDB}$, with the quadratic fits to the converted timings (solid) and to the unconverted heliocentric UTC timings (dashed). Bottom: correction applied to each timing in days, which is zero for the space-based minima, already given in BJD$_\mathrm{TDB}$.}
\label{fig:tdb}
\end{figure}

Repeating the full analysis without the conversion changes the classification of 12 systems, but in none of them does a significant change reverse its sign. \Cref{tab:tdb} lists these systems. In each of them, $|c_2|/\sigma_{c_2}$ or $w_\mathrm{quad}$ lies close to its threshold of 3 or 0.9 in at least one of the two analyses, and the conversion changes $|c_2|/\sigma_{c_2}$ by at most 0.8. These systems are marginal, so a small change of the fitted curvature is enough to move them across a threshold. \Cref{fig:tdb} shows V1094~Cas, the system with the largest change. Its ground-based timings start only in 2004, so the conversion is nearly a constant offset of about 68~s relative to the space-based timings, which for a baseline of only 21~yr changes the fitted curvature enough to cross the threshold. In long diagrams the conversion grows slowly over the century and has a much smaller effect.

\begin{table*}
\centering
\caption{Secular fits with and without the conversion of the ground-based timings to BJD$_\mathrm{TDB}$ for the systems whose class changes. \dPdt\ and $\sigma$ are in \dyr, $w$ is the Akaike weight of the quadratic model, and the class is increasing, decreasing or none.}
\label{tab:tdb}
\begin{tabular}{@{}lcccclcccccl@{}}
\toprule
& \multicolumn{5}{c}{BJD$_\mathrm{TDB}$ (adopted)} & \multicolumn{5}{c}{HJD (UTC)}\\
System & \dPdt & $\sigma$ & $|c_2|/\sigma_{c_2}$ & $w$ & class & \dPdt & $\sigma$ & $|c_2|/\sigma_{c_2}$ & $w$ & class \\
\midrule
V1094~Cas & $-7.0\times10^{-8}$ & $2.1\times10^{-8}$ & 3.37 & 0.984 & decreasing & $-5.3\times10^{-8}$ & $2.1\times10^{-8}$ & 2.56 & 0.849 & none \\
V574~Lyr & $2.5\times10^{-8}$ & $1.0\times10^{-8}$ & 2.43 & 0.862 & none & $3.0\times10^{-8}$ & $1.0\times10^{-8}$ & 3.02 & 0.969 & increasing \\
HH~Boo & $-6.1\times10^{-8}$ & $1.9\times10^{-8}$ & 3.16 & 0.979 & decreasing & $-5.3\times10^{-8}$ & $2.0\times10^{-8}$ & 2.67 & 0.918 & none \\
V384~Ser & $-3.6\times10^{-8}$ & $1.1\times10^{-8}$ & 3.22 & 0.983 & decreasing & $-3.1\times10^{-8}$ & $1.1\times10^{-8}$ & 2.76 & 0.937 & none \\
GZ~Pup & $1.1\times10^{-7}$ & $3.6\times10^{-8}$ & 3.11 & 0.971 & increasing & $9.8\times10^{-8}$ & $3.7\times10^{-8}$ & 2.65 & 0.899 & none \\
V1355~Tau & $1.3\times10^{-7}$ & $4.4\times10^{-8}$ & 2.85 & 0.781 & none & $1.3\times10^{-7}$ & $4.1\times10^{-8}$ & 3.28 & 0.929 & increasing \\
V1007~Cas & $-9.2\times10^{-8}$ & $2.9\times10^{-8}$ & 3.16 & 0.975 & decreasing & $-8.2\times10^{-8}$ & $3.0\times10^{-8}$ & 2.76 & 0.922 & none \\
LR~Cam & $-6.5\times10^{-8}$ & $2.0\times10^{-8}$ & 3.21 & 0.982 & decreasing & $-5.7\times10^{-8}$ & $2.0\times10^{-8}$ & 2.84 & 0.947 & none \\
V857~Her & $2.8\times10^{-8}$ & $1.0\times10^{-8}$ & 2.74 & 0.933 & none & $3.0\times10^{-8}$ & $9.7\times10^{-9}$ & 3.08 & 0.974 & increasing \\
TX~Cnc & $1.2\times10^{-8}$ & $4.1\times10^{-9}$ & 2.91 & 0.960 & none & $1.3\times10^{-8}$ & $4.1\times10^{-9}$ & 3.10 & 0.977 & increasing \\
TU~Boo & $1.6\times10^{-8}$ & $5.2\times10^{-9}$ & 2.98 & 0.968 & none & $1.6\times10^{-8}$ & $5.2\times10^{-9}$ & 3.07 & 0.976 & increasing \\
HO~Psc & $1.9\times10^{-7}$ & $6.6\times10^{-8}$ & 2.95 & 0.950 & none & $2.0\times10^{-7}$ & $6.7\times10^{-8}$ & 3.01 & 0.958 & increasing \\
\bottomrule
\end{tabular}
\end{table*}

\subsection{Secular changes in the sample}
\label{sec:res_secular}

\begin{figure*}
\centering
\includegraphics[width=\textwidth]{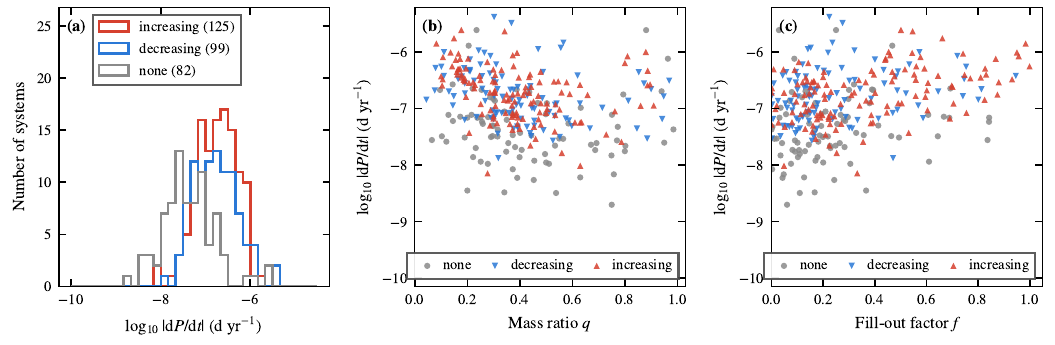}
\caption{Secular period changes of the sample. (a) Distribution of $|\dPdt|$ for systems with increasing (red), decreasing (blue) and no significant (grey) secular period change. (b) and (c) $|\dPdt|$ against the mass ratio and the fill-out factor, with upward and downward triangles for increasing and decreasing periods.}
\label{fig:dpdt}
\end{figure*}

A significant secular period change was found in 224 of the 306 systems (73\%). The period increases in 125 systems and decreases in 99, and the remaining 82 systems show no significant quadratic term. Increasing periods are slightly more common than decreasing ones, but the difference is not significant, with a binomial $p$-value of 0.095. The rates range from $-4.2\times10^{-6}$ to $+2.4\times10^{-6}$~\dyr, with medians of $+1.9\times10^{-7}$ and $-1.6\times10^{-7}$~\dyr\ for the increasing and decreasing systems (\Cref{fig:dpdt}). For the systems with a significant change, the median $|\dPdt|$ is $1.8\times10^{-7}$~\dyr, with 10th and 90th percentiles of $4.6\times10^{-8}$ and $7.3\times10^{-7}$~\dyr. This corresponds to a time-scale $P/|\dot P|$ of 2.3~Myr, between 0.6 and 8.2~Myr for the same percentiles. These values agree with the typical rates of a few $10^{-7}$~\dyr\ found for the OGLE contact binaries \citep{Kubiak2006} and with the range compiled by \citet{Qian2001}, whereas the ASAS sample of \citet{Pilecki2007} contains mainly faster changes, above about $10^{-6}$~\dyr, because only these could be detected over 5~yr.

Some systems without a significant change have a larger $|\dPdt|$ than many of the significant ones (\Cref{fig:dpdt}). These are the 12 systems whose fitted $|\dPdt|$ exceeds the median of the significant ones. Their fitted rates have a median significance of only 2.5 standard deviations, because their uncertainties are large. Their median baseline is 21~yr, against 33~yr for the systems with a significant change, and their median number of normal points is 21 against 53. A short or sparse record leaves the curvature poorly constrained, so a large fitted rate is not necessarily a significant one.

\begin{figure}
\centering
\includegraphics[width=\columnwidth]{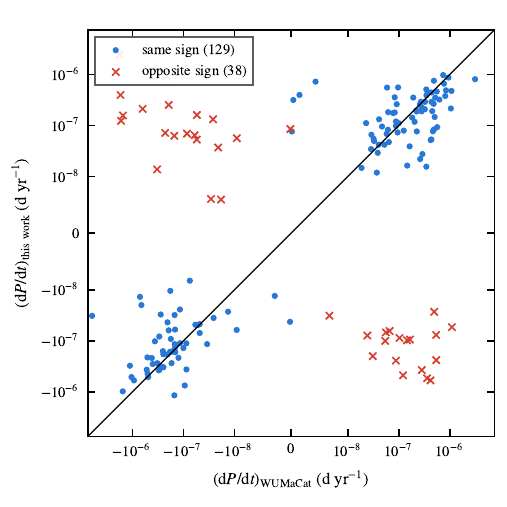}
\caption{Comparison of our \dPdt\ with the values listed in WUMaCat, on symmetric logarithmic axes that are linear within $\pm10^{-8}$~\dyr. Blue points have the same sign in both, red crosses opposite signs, and the line marks equality.}
\label{fig:lit}
\end{figure}

WUMaCat lists a published rate for 167 of our systems (\Cref{fig:lit}). Our values are correlated with the literature values, with a Spearman coefficient of 0.52. The sign agrees for 77\% of all 167 systems, which are the counts given in \Cref{fig:lit}, and for 82\% of the 130 of these systems in which we detect a significant change. The differences are large compared with our uncertainties, with a median absolute difference of 8 times our uncertainty; for 24 systems, the difference exceeds 30 times our uncertainty. This is expected, because the literature values are based on shorter and different data sets, and a quadratic term fitted to part of a cyclic variation depends on the time span covered.

\section{Cyclic variations}
\label{sec:cyclic}

Cyclic \OC\ variations carry information on tertiary companions and on magnetic cycles. A third body moves the binary around the barycentre of the triple system, so that the eclipses arrive alternately early and late by the light-travel time across the orbit. A magnetic cycle in one of the stars changes its internal structure and thereby the orbital period itself. Both effects produce variations of years to decades, and both can mimic or hide a secular change when the cycle is not covered completely. This section asks which systems show long-period cycles, how far the cycles affect the secular rates of \Cref{sec:secular}, and which of the two mechanisms could produce them.

\subsection{Periodogram search}
\label{sec:cyc_method}

The residuals of the normal points from the adopted quadratic ephemeris were searched for periodic signals with the generalised Lomb--Scargle (GLS) periodogram \citep{Zechmeister2009} as implemented in \texttt{astropy} \citep{Astropy2013}, using the jitter-inflated normal-point uncertainties as weights. Signals were extracted iteratively. The best-fitting sinusoid at the highest peak was subtracted and the search repeated, for at most three signals. A peak was accepted only if all of the following conditions held:
\begin{itemize}
\item its false-alarm probability (FAP) \citep{Baluev2008} was below $10^{-3}$;
\item the sinusoid improved the Bayesian information criterion \citep{Schwarz1978} by $\Delta\mathrm{BIC}\ge10$, which corresponds to a Bayes factor of about 150 in favour of the sinusoid and is the conventional limit for very strong evidence \citep{Kass1995};
\item its semi-amplitude exceeded four times its uncertainty, computed from the covariance matrix of the sinusoid fit \citep{Montgomery1999} and scaled by $\sqrt{\chi^2_\nu}$ of the fit;
\item it was not at the edge of the frequency grid.
\end{itemize}
Most accepted signals lie far below the FAP limit. Only 17 of the 163 accepted signals have a FAP between $10^{-5}$ and $10^{-3}$, because the $\Delta$BIC and amplitude conditions are usually the stricter ones.
The search stopped at the first peak that failed. The second and third conditions are needed because the analytic FAP assumes white noise and is therefore optimistic for \OC\ residuals, which contain correlated noise. Signals that complete at least two cycles within the baseline are called well sampled; longer periods are only weakly constrained and are partly degenerate with the quadratic term, as the injection tests of \Cref{sec:injection} show.

The frequency grid extends from the inverse baseline to an upper limit that corresponds to a shortest period of 3~yr. Shorter periods are dominated by the window function of the 30-d normal points and of the seasonal gaps of the ground-based data. The limit has little influence: lower limits of 2, 3 and 5~yr and of the larger of 3~yr and one tenth of the baseline give 140, 138, 137 and 138 systems with accepted signals, and only 4 signals shorter than 3~yr appear with the 2-yr limit.

\subsection{Detected cyclic signals}
\label{sec:res_cyclic}

\begin{figure}
\centering
\includegraphics[width=\columnwidth]{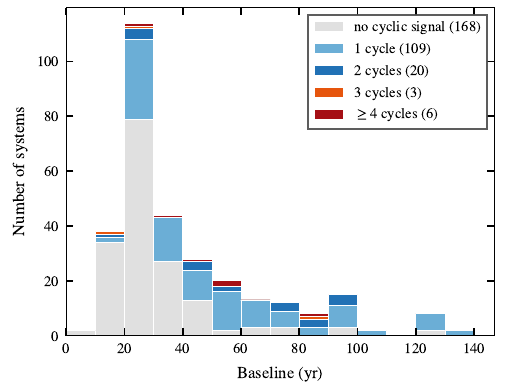}
\caption{Distribution of the baselines of the systems without a cyclic signal (light grey) and of the systems with a cyclic signal, stacked by the number of complete cycles of their dominant signal within the baseline.}
\label{fig:cycbase}
\end{figure}

\begin{figure}
\centering
\includegraphics[width=\columnwidth]{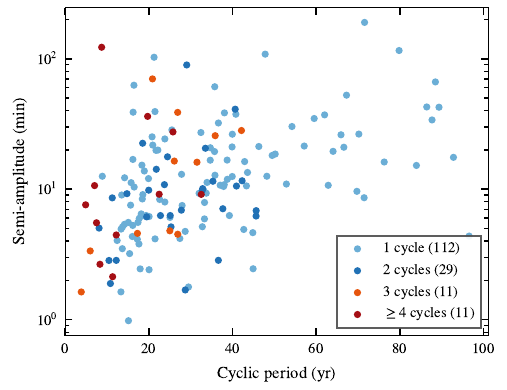}
\caption{Semi-amplitude against period of the accepted cyclic signals, coloured by the number of complete cycles within the baseline.}
\label{fig:cyclic}
\end{figure}

\begin{figure*}
\centering
\includegraphics[width=\textwidth]{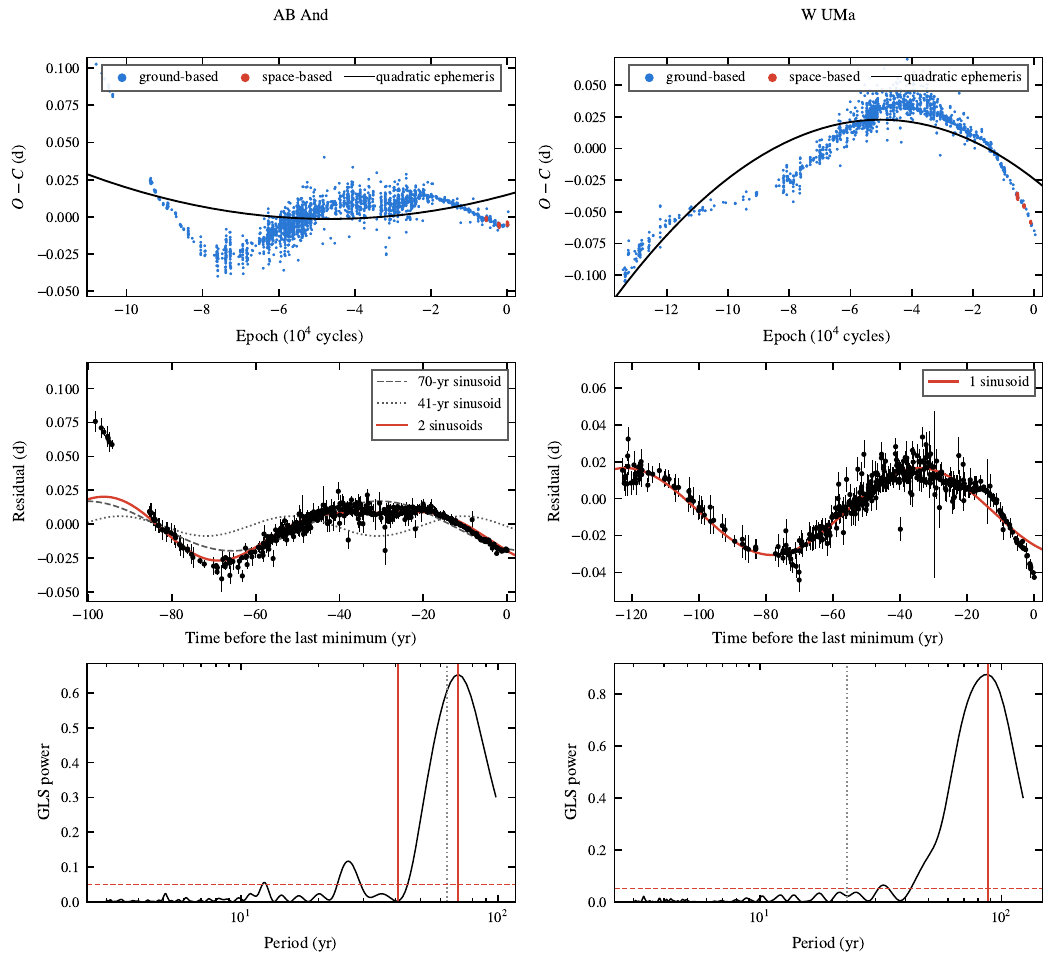}
\caption{Period-change analysis of AB~And (left) and W~UMa (right). Top: \OC\ diagram with the adopted quadratic ephemeris. Middle: residuals averaged into 30-d normal points, with formal uncertainties, the sum of the accepted sinusoids (red) and, for AB~And, its two components. Bottom: GLS periodogram of the residuals between 3~yr and the baseline. The dashed horizontal line marks FAP $=10^{-3}$, and the solid and dotted vertical lines mark the accepted and rejected periods.}
\label{fig:example}
\end{figure*}

The residuals of 138 systems contain at least one accepted cyclic signal. Of these, 118 systems have one, 15 have two and 5 have three, giving 163 signals in total. Their periods range from 3.9 to 97~yr with a median of 27~yr, and their semi-amplitudes from $7\times10^{-4}$ to 0.13~d with a median of $7.4\times10^{-3}$~d, or 11~min. Most of the signals are long compared with the data (\Cref{fig:cycbase}), and their amplitudes and periods are shown in \Cref{fig:cyclic}. Only 51 signals in 44 systems complete at least two cycles within the baseline, with periods of 3.9--46~yr. Moreover, in 29 of these systems, the dominant signal itself covers at least two cycles (\Cref{fig:cycbase}). The remaining signals should be regarded as candidates. They may equally be parts of a longer cycle or of a higher-order secular change. In 160 of the other 168 systems the highest peak was rejected, and in 131 of them it failed all three statistical criteria. The remaining 8 systems have fewer than 10 normal points, the minimum required for the periodogram search, and were not searched. \Cref{fig:example} and \Cref{tab:peaks} show the search for AB~And and W~UMa. In both systems it stops at a peak with a small FAP that fails the $\Delta$BIC and amplitude criteria, because after the strongest sinusoids are removed the residual power is spread over several neighbouring periods. In the injection tests of \Cref{sec:injection}, the search recovers 73\% of the injected sinusoids that cover at least two cycles and have a semi-amplitude larger than three times the jitter. Signals with less than one cycle are never recovered, because the frequency grid starts at the inverse baseline. False detections are rare, 0.04\% for pure noise and 0.2\% for pure quadratic terms.

\begin{table*}
\centering
\caption{Peaks tested in the periodogram search of AB~And and W~UMa, in the order in which they were extracted. For rejected peaks, the failed criteria are given.}
\label{tab:peaks}
\begin{tabular}{@{}lrrrrrl@{}}
\toprule
System & Rank & $P_\mathrm{cyc}$ (yr) & FAP & $\Delta$BIC & $A/\sigma_A$ & Status \\
\midrule
AB~And & 1 & 70.2 & $5.5\times10^{-101}$ & $280.4$ & 17.1 & accepted \\
AB~And & 2 & 41.0 & $1.3\times10^{-37}$ & $39.5$ & 7.2 & accepted \\
AB~And & 3 & 63.4 & $4.2\times10^{-13}$ & $2.2$ & 3.8 & rejected ($\Delta$BIC, $A/\sigma_A$) \\
W~UMa & 1 & 87.7 & $6.8\times10^{-199}$ & $377.4$ & 19.7 & accepted \\
W~UMa & 2 & 23.0 & $5.0\times10^{-9}$ & $-6.5$ & 2.4 & rejected ($\Delta$BIC, $A/\sigma_A$) \\
\bottomrule
\end{tabular}
\end{table*}

\subsection{Secular and cyclic terms together}
\label{sec:joint}

Cyclic signals are found in 58\% of the systems with an increasing and 45\% of those with a decreasing period, but only in 26\% of the systems without a secular change. To test whether the secular terms of these systems survive when the cycles are modelled, we fitted the quadratic ephemeris and the accepted sinusoids jointly to the normal points of each of the 138 systems with a cyclic signal. The model has the three polynomial coefficients, a semi-amplitude, frequency and phase for each sinusoid, and a free jitter. It was sampled with \texttt{emcee} using 40 walkers and 5000 steps, of which the first 1000 were discarded, and the quadratic term was classified with the same two criteria as before, with the Akaike weight from the maximum-likelihood fits with and without $c_2$.

The joint fit removes the secular term of 42 of the 117 systems that had one, keeps it with the same sign in 71, and reverses its sign in 4. Conversely, 9 systems acquire a significant secular term once their cycles are modelled. For the systems that keep their classification, the joint rate is close to the quadratic-only rate, with a median ratio of 1.02. Modelling the cycles therefore removes the secular change in 36\% of the systems that show both. This is of the same order as the prediction of the injection tests, about 25 spurious secular detections among the same systems, and it explains why cyclic signals appear more often in systems with a secular change. An unresolved cycle produces an apparent curvature, and a resolved cycle is easier to detect when a quadratic term has already absorbed part of the long-term variation. A third body on a long orbit could in principle produce both a long-period LTTE and an apparent quadratic term, but with the present baselines the two cannot be separated, and we do not claim it for any system.

\subsection{Third bodies or magnetic cycles?}
\label{sec:ltte}

\begin{figure}
\centering
\includegraphics[width=\columnwidth]{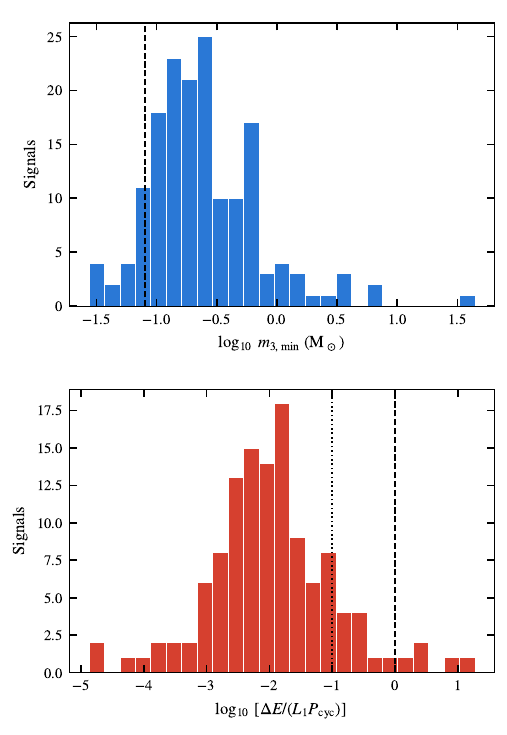}
\caption{Top: minimum mass of a third body if the cyclic signals are due to the LTTE; the dashed line marks 0.08~M$_\odot$. Bottom: ratio of the energy required by the Applegate mechanism to the energy radiated by the primary during one cycle; the dashed and dotted lines mark ratios of 1 and 0.1.}
\label{fig:physics}
\end{figure}

If a cyclic signal is the LTTE of a third body, its semi-amplitude $A$ gives the projected semi-major axis of the orbit of the binary around the barycentre of the triple system,
\begin{equation}
a_{12}\sin i_3=A\,c,
\end{equation}
where $a_{12}$ is the semi-major axis of the orbit of the centre of mass of the binary around the barycentre, $i_3$ is the inclination of this outer orbit and $c$ is the speed of light. With the cyclic period, the mass function is
\begin{equation}
f(m_3)=\frac{(a_{12}\sin i_3)^3}{P_\mathrm{cyc}^2}=\frac{m_3^3\sin^3 i_3}{(M_1+M_2+m_3)^2},
\label{eq:fm}
\end{equation}
in solar masses, au and years \citep{Irwin1952}. Solving \Cref{eq:fm} for $i_3=90\degr$ gives the minimum mass of the third body, $m_{3,\mathrm{min}}$. We used $M_1+M_2$ from WUMaCat for 132 of the 163 signals and otherwise the period--total-mass relation of \citet{Poro2022},
\begin{equation}
\frac{M_1+M_2}{\mathrm{M}_\odot}=4.421\,\frac{P}{\mathrm{d}}+0.138.
\label{eq:poro}
\end{equation}
This relation is used only for the third-body masses of this section. The statistical tests of \Cref{sec:stats} use only the catalogue masses ($N=216$ for $M_1+M_2$), so the orbital period does not enter those tests through the masses. The median $m_{3,\mathrm{min}}$ is 0.21~M$_\odot$, with 10th and 90th percentiles of 0.08 and 0.8~M$_\odot$ (\Cref{fig:physics}), typical of low-mass main-sequence companions. For 16 signals $m_{3,\mathrm{min}}$ is below 0.08~M$_\odot$, in the brown-dwarf or planetary regime. For 8 it exceeds the mass of the binary, so that the tertiary would be brighter than the binary and should dominate the light curve, and these LTTE solutions are implausible. The semi-major axis of the relative orbit of the third body around the binary follows as
\begin{equation}
a_\mathrm{out}=a_{12}\sin i_3\left(1+\frac{M_1+M_2}{m_{3,\mathrm{min}}}\right).
\label{eq:aout}
\end{equation}
None of the outer orbits is dynamically implausible in the sense of being smaller than three times the separation of the binary. The median $a_\mathrm{out}$, 12~au, corresponds to an angular separation of 57~mas at the \textit{Gaia} distances.

Alternatively, a magnetic activity cycle in one component changes its quadrupole moment and thereby the orbital period \citep{Applegate1992}. The fractional period modulation follows from the \OC\ amplitude as
\begin{equation}
\frac{\Delta P}{P}=\frac{2\pi A}{P_\mathrm{cyc}},
\label{eq:dpp}
\end{equation}
with a median of $4.4\times10^{-6}$, where $\Delta P$ is the amplitude of the period modulation. We assumed that the primary, of mass $M_1$ and radius $R_1$, is the active star. The angular momentum that must be exchanged between its core and a shell of mass $M_\mathrm{s}=0.1M_1$ is
\begin{equation}
\Delta J=\frac{GM_1^2}{R_1}\left(\frac{a}{R_1}\right)^{2}\frac{\Delta P}{6\pi},
\label{eq:dj}
\end{equation}
where $a$ is the binary separation. With the moment of inertia of the shell, $I_\mathrm{s}=\frac{2}{3}M_\mathrm{s}R_1^2$, and the effective moment of inertia $I_\mathrm{eff}=I_\mathrm{s}/2$, the exchange changes the angular velocity of the shell by $\Delta\omega=\Delta J/I_\mathrm{eff}$. Assuming that the initial differential rotation between shell and core is of the same size, $\Omega_\mathrm{dr}=\Delta\omega$, the exchange requires the energy
\begin{equation}
\Delta E=\Omega_\mathrm{dr}\,\Delta J+\frac{\Delta J^2}{2I_\mathrm{eff}}.
\label{eq:de}
\end{equation}
We compared this energy with the energy that the primary radiates during one cycle, through the ratio
\begin{equation}
\eta=\frac{\Delta E}{L_1\,P_\mathrm{cyc}}.
\label{eq:eta}
\end{equation}
For the 122 signals of systems with luminosities, $\eta$ has a median of $1.0\times10^{-2}$, and the mechanism is energetically possible, $\eta<1$, for 117 of them. This thin-shell model is an order-of-magnitude test. More realistic models with a finite shell and a self-consistent density profile \citep{Lanza2006,Volschow2016} require considerably more energy, so $\eta<1$ is a necessary but not a sufficient condition. For 105 signals $\eta<0.1$, which leaves room for such corrections. Energetically, both mechanisms remain possible for most systems.

Both tests treat each signal as strictly periodic, which is an assumption of the method rather than a result. We used sinusoids because they are the simplest model that can be applied in the same way to all systems. A sinusoid is the LTTE of a circular orbit, whereas the outer orbits of triple systems are generally eccentric, and their LTTE is then not sinusoidal \citep[e.g.][]{Borkovits2016}. An accepted signal therefore shows that the residuals vary on a time-scale of years to decades, not that the variation is periodic. Several properties of the signals suggest that many of them are not periodic. Their periods follow the baseline (\Cref{fig:cycpar}), only 44 systems cover two cycles of a signal, the search often stops at peaks whose power is spread over several neighbouring periods (\Cref{sec:res_cyclic}), and modelling the cycles changes the secular terms of many systems (\Cref{sec:joint}). This behaviour is expected if the \OC\ diagrams of contact binaries are dominated by irregular changes within the binary, such as changes of the mass-transfer rate or of the magnetic activity, rather than by the LTTE of a third body. Fitting eccentric LTTE orbits is justified only for systems with at least two well-covered cycles, and we leave it to a study of individual systems.

\section{Relation to the physical parameters}
\label{sec:stats}

If the period changes are driven by mass transfer, thermal relaxation or magnetic activity, their size, sign and cyclic behaviour should depend on the structure of the binaries. This section tests such dependences with the physical parameters of WUMaCat and with the period of our own ephemeris. Several catalogue parameters carry almost the same information, which makes a long list of correlations hard to read and increases the number of tests. We therefore grouped the parameters by the property they describe (\Cref{tab:params}):
\begin{itemize}
\item orbit, the orbital period $P$ of our final ephemeris and the inclination $i$;
\item contact configuration, the mass ratio $q=M_2/M_1$ and the fill-out factor $f$;
\item temperatures, $T_1$ and $T_2$ of the components, their difference $|T_1-T_2|$ and their ratio $T_2/T_1$;
\item masses $M_1$, $M_2$ and $M_1+M_2$, radii $R_1$ and $R_2$, and luminosities $L_1$ and $L_2$;
\item the \textit{Gaia} distance and the LAMOST metallicity [Fe/H];
\item classification, the A/W subtype and the eclipse type, total or partial;
\item spots, the spot flag of the light-curve solution.
\end{itemize}
The orbit, the contact configuration, the temperatures, the classification and the spot flag are available for all 306 systems, the absolute parameters, distances and metallicities for part of the sample only.

Parameters that are computed from other catalogue parameters, or that repeat a quantity from another source, were not tested separately. The relative radii $r_1$ and $r_2$ and the surface potential $\Omega$ follow from $q$ and $f$, and in our sample $\Omega$, $r_1$ and $r_2$ correlate with $q$ with Spearman coefficients of 0.99, $-0.98$ and 0.97. We also left out the mean temperature ($\rho_\mathrm{s}=0.95$ with $T_1$), the \textit{Gaia} effective temperature ($0.80$ with $T_1$) and the separation $a$ ($0.91$ with $P$). The type of the mass ratio describes how $q$ was measured rather than a property of the binary, and it is itself correlated with $q$ ($\rho_\mathrm{s}=-0.28$). The measured absolute parameters were kept, although $R_1$ and $L_1$ also correlate strongly with $P$ and $T_1$ ($\rho_\mathrm{s}=0.90$ and 0.91).

\subsection{Statistical methods}
\label{sec:methods}

All tests use the secular rates and classes of the quadratic fits of \Cref{sec:quadfit}, which are defined in the same way for every system, and \Cref{sec:robust} repeats the main tests with the joint fits of \Cref{sec:joint}. The quantities related to the parameters are the signed \dPdt, $\log|\dPdt|$, the relative rate $\log(|\dPdt|/P)$, the direction of the change, the presence of a cyclic signal, and the period and the logarithm of the semi-amplitude of the dominant cyclic signal. Since most variables are not normally distributed according to the Shapiro--Wilk test, we used rank-based statistics, namely the Spearman correlation coefficients $\rho_\mathrm{s}$, the Mann--Whitney $U$ test with the rank-biserial correlation $r_\mathrm{rb}$ as effect size, the Kruskal--Wallis test across the three trend classes, and the $\chi^2$ or Fisher's exact test for the categorical parameters. The Mann--Whitney test compares two groups, systems with increasing against decreasing periods and systems with against without a cyclic signal, and the Kruskal--Wallis test compares the three trend classes. The $p$-values were corrected for multiple testing with the false discovery rate (FDR) procedure of \citet{Benjamini1995}, and we write $p_\mathrm{FDR}$ for the adjusted $p$-values. We call a result significant if $p_\mathrm{FDR}\le0.05$.

The amount of archival data differs strongly between systems and is itself related to some physical parameters, because bright, nearby and well-studied systems have longer records. A correlation between, for example, the cyclic period and the total mass can then arise only because both depend on the length of the record. We therefore repeated every correlation as a baseline-adjusted correlation, the partial Spearman's rank correlation of the two variables at a fixed baseline. In plain terms, it asks whether the two quantities are still related among systems whose records have the same length. All variables were replaced by their ranks, and the ranks $x$ of a parameter and $y$ of a period-change quantity were each regressed linearly on the ranks $b$ of the baseline. The partial Spearman's rank correlation is the correlation of the residuals of these two regressions,
\begin{equation}
\rho_\mathrm{part}=\mathrm{corr}\!\left(x-\hat{x}(b),\;y-\hat{y}(b)\right)=\frac{\rho_{xy}-\rho_{xb}\,\rho_{yb}}{\sqrt{\left(1-\rho_{xb}^2\right)\left(1-\rho_{yb}^2\right)}},
\label{eq:partial}
\end{equation}
where $\hat{x}(b)$ and $\hat{y}(b)$ are the regression lines and the $\rho$ on the right are Spearman coefficients computed on the same systems. For the two dichotomous variables, the direction of the period change and the presence of a cyclic signal, we also fitted logistic regressions with one physical parameter and the logarithms of the baseline and of the number of ground-based timings as predictors, which compare systems at a fixed data coverage.

\subsection{Size of the secular period change}
\label{sec:res_size}

The mass ratio and the fill-out factor describe the contact configuration. The mass ratio sets the relative sizes of the Roche lobes of the two stars, and the fill-out factor measures how far the common envelope extends above the inner critical surface, from $f=0$ for marginal contact to $f=1$ at the outer critical surface. A larger $f$ means a thicker envelope and a wider neck between the stars, through which energy and mass are exchanged.

\begin{figure*}
\centering
\includegraphics[width=\textwidth]{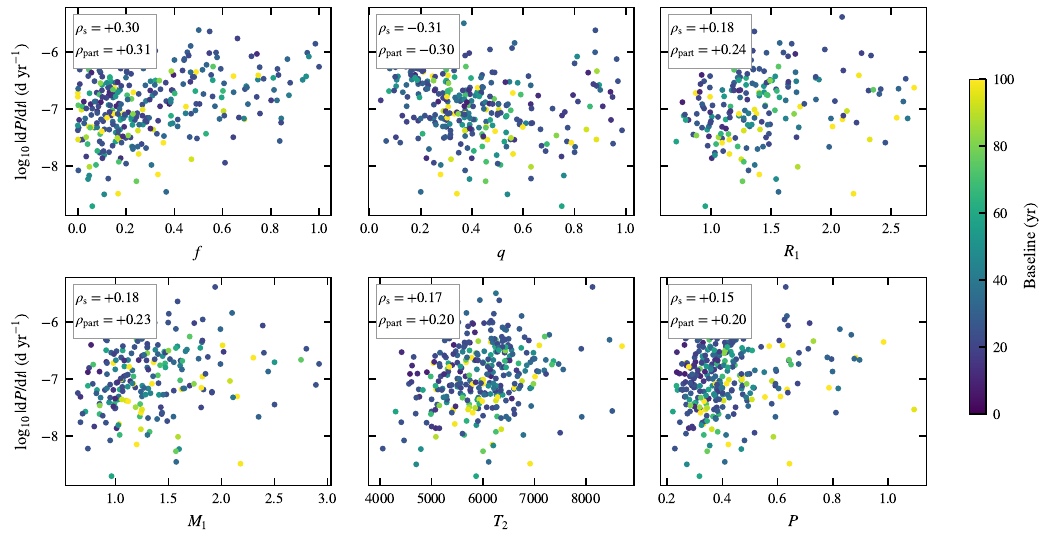}
\caption{The six strongest correlations of $\log|\dPdt|$ with the physical parameters that remain significant after adjusting for the baseline. Each panel gives the Spearman correlations and the baseline-adjusted coefficient, and the colour shows the baseline of the data.}
\label{fig:corrscatter}
\end{figure*}

\Cref{tab:spearman} lists the correlations of all parameters, grouped like \Cref{tab:params} and with the significant ones in bold, and \Cref{fig:corrscatter} shows the strongest ones. The size of the period change depends most strongly on the contact configuration. $\log|\dPdt|$ decreases with the mass ratio ($\rho_\mathrm{s}=-0.31$) and increases with the fill-out factor ($0.30$). The partial correlations are nearly the same, $-0.30$ for $q$ and $0.31$ for $f$, although $\log|\dPdt|$ itself decreases with the baseline ($\rho_\mathrm{s}=-0.18$), as expected because a longer record resolves smaller rates. The trends persist among the systems with a significant change alone ($\rho_\mathrm{s}=-0.39$ for $q$ and $0.33$ for $f$) and for the relative rate (\Cref{tab:spearman}), so they are not a consequence of a period dependence. The correlations with the inclination, the period, the temperatures and the absolute parameters are weaker. The negative correlation with $M_2$ ($-0.23$) mainly repeats the dependence on $q$, since $M_2$ follows $q$ with $\rho_\mathrm{s}=0.81$.

Physically, systems with lower mass ratios and deeper contact change their periods faster. In the thermal relaxation oscillation picture \citep{Lucy1976,Flannery1976}, the components of a contact binary cannot be in thermal equilibrium at the same time. The binary alternates between a contact phase, in which mass flows from the secondary to the primary and the period increases, and a phase of shallower or broken contact with a flow in the opposite direction. A given transferred mass changes the period more when the mass ratio is small, and the transfer rate through the neck may grow with the depth of contact. Low-$q$, deep-contact systems are also expected to approach the Darwin instability and merge \citep{Rasio1995}. The correlations agree with these expectations, but they are moderate, so the contact configuration explains only part of the variation between systems.

\begin{table*}
\centering
\caption{Spearman correlations of all parameters with the period-change quantities, grouped by parameter type: the size $\log|\dPdt|$, the signed rate \dPdt\ and the relative rate $\log(|\dPdt|/P)$ of the secular change for all systems, and the period $P_\mathrm{cyc}$ and the logarithm of the semi-amplitude $A_\mathrm{cyc}$ of the dominant cyclic signal for the systems with a cyclic signal. $\rho_\mathrm{part}$ is the partial Spearman's rank correlation of \Cref{eq:partial}. $\rho_\mathrm{s}$ and $p_\mathrm{FDR}$ are in bold when $p_\mathrm{FDR}\le0.05$. $\rho_\mathrm{part}$ has its own $p_\mathrm{FDR}$ and is in bold when that is $\le0.05$, so it can be significant when $\rho_\mathrm{s}$ is not (for example $L_1$ with $\log|\dPdt|$).}
\label{tab:spearman}
\footnotesize
\setlength{\tabcolsep}{2.6pt}
\begin{tabular}{@{}lrrrr@{\hspace{4pt}}rrr@{\hspace{4pt}}rrr@{\hspace{8pt}}rrrr@{\hspace{4pt}}rrr@{}}
\toprule
 & \multicolumn{10}{c}{Secular change, all systems} & \multicolumn{7}{c@{}}{Dominant cyclic signal}\\
\cmidrule(lr){2-11}\cmidrule(l){12-18}
 & & \multicolumn{3}{c}{$\log|\dPdt|$} & \multicolumn{3}{c}{signed \dPdt} & \multicolumn{3}{c}{$\log(|\dPdt|/P)$} & & \multicolumn{3}{c}{$P_\mathrm{cyc}$} & \multicolumn{3}{c@{}}{$\log A_\mathrm{cyc}$}\\
Parameter & $N$ & $\rho_\mathrm{s}$ & $p_\mathrm{FDR}$ & $\rho_\mathrm{part}$ & $\rho_\mathrm{s}$ & $p_\mathrm{FDR}$ & $\rho_\mathrm{part}$ & $\rho_\mathrm{s}$ & $p_\mathrm{FDR}$ & $\rho_\mathrm{part}$ & $N$ & $\rho_\mathrm{s}$ & $p_\mathrm{FDR}$ & $\rho_\mathrm{part}$ & $\rho_\mathrm{s}$ & $p_\mathrm{FDR}$ & $\rho_\mathrm{part}$ \\
\midrule
\multicolumn{18}{@{}l}{\textit{Orbit}}\\
\quad $P$ & 306 & $\mathbf{+0.15}$ & \textbf{0.028} & $\mathbf{+0.20}$ & $+0.08$ & 0.286 & $+0.06$ & $-0.06$ & 0.584 & $-0.01$ & 138 & $\mathbf{+0.33}$ & \textbf{0.001} & $+0.20$ & $+0.16$ & 0.211 & $+0.03$ \\
\quad $i$ & 306 & $\mathbf{-0.19}$ & \textbf{0.004} & $\mathbf{-0.18}$ & $-0.01$ & 0.831 & $-0.02$ & $\mathbf{-0.17}$ & \textbf{0.011} & $\mathbf{-0.15}$ & 138 & $\mathbf{+0.20}$ & \textbf{0.038} & $+0.06$ & $-0.09$ & 0.512 & $-0.21$ \\
\multicolumn{18}{@{}l}{\textit{Contact configuration}}\\
\quad $q$ & 306 & $\mathbf{-0.31}$ & $\mathbf{6\times10^{-7}}$ & $\mathbf{-0.30}$ & $-0.09$ & 0.286 & $-0.09$ & $\mathbf{-0.25}$ & $\mathbf{1\times10^{-4}}$ & $\mathbf{-0.25}$ & 138 & $-0.05$ & 0.639 & $-0.20$ & $-0.14$ & 0.257 & $-0.19$ \\
\quad $f$ & 306 & $\mathbf{+0.30}$ & $\mathbf{6\times10^{-7}}$ & $\mathbf{+0.31}$ & $\mathbf{+0.24}$ & $\mathbf{5\times10^{-4}}$ & $\mathbf{+0.24}$ & $\mathbf{+0.23}$ & $\mathbf{5\times10^{-4}}$ & $\mathbf{+0.24}$ & 138 & $-0.01$ & 0.921 & $+0.11$ & $+0.11$ & 0.437 & $+0.16$ \\
\multicolumn{18}{@{}l}{\textit{Temperatures}}\\
\quad $T_1$ & 306 & $\mathbf{+0.14}$ & \textbf{0.040} & $\mathbf{+0.18}$ & $+0.10$ & 0.229 & $+0.09$ & $-0.02$ & 0.825 & $+0.02$ & 138 & $\mathbf{+0.19}$ & \textbf{0.043} & $+0.17$ & $+0.04$ & 0.849 & $-0.03$ \\
\quad $T_2$ & 306 & $\mathbf{+0.17}$ & \textbf{0.010} & $\mathbf{+0.20}$ & $+0.11$ & 0.182 & $+0.10$ & $+0.05$ & 0.687 & $+0.09$ & 138 & $+0.14$ & 0.146 & $+0.13$ & $+0.00$ & 0.991 & $-0.05$ \\
\quad $|T_1-T_2|$ & 306 & $-0.09$ & 0.215 & $-0.09$ & $-0.08$ & 0.286 & $-0.08$ & $-0.09$ & 0.334 & $-0.09$ & 138 & $+0.08$ & 0.495 & $-0.02$ & $+0.17$ & 0.211 & $+0.14$ \\
\quad $T_2/T_1$ & 306 & $-0.02$ & 0.831 & $-0.03$ & $-0.07$ & 0.343 & $-0.07$ & $+0.07$ & 0.584 & $+0.05$ & 138 & $-0.04$ & 0.737 & $-0.05$ & $-0.01$ & 0.991 & $+0.00$ \\
\multicolumn{18}{@{}l}{\textit{Masses}}\\
\quad $M_1$ & 217 & $\mathbf{+0.18}$ & \textbf{0.024} & $\mathbf{+0.23}$ & $+0.16$ & 0.079 & $+0.15$ & $+0.06$ & 0.687 & $+0.11$ & 109 & $\mathbf{+0.29}$ & \textbf{0.008} & $+0.12$ & $+0.20$ & 0.211 & $+0.09$ \\
\quad $M_2$ & 216 & $\mathbf{-0.23}$ & \textbf{0.004} & $\mathbf{-0.18}$ & $-0.07$ & 0.458 & $-0.09$ & $\mathbf{-0.24}$ & \textbf{0.003} & $\mathbf{-0.19}$ & 109 & $\mathbf{+0.21}$ & \textbf{0.043} & $-0.12$ & $+0.00$ & 0.991 & $-0.17$ \\
\quad $M_1+M_2$ & 216 & $+0.05$ & 0.572 & $+0.11$ & $+0.10$ & 0.286 & $+0.08$ & $-0.05$ & 0.692 & $+0.01$ & 109 & $\mathbf{+0.34}$ & \textbf{0.002} & $+0.05$ & $+0.19$ & 0.211 & $+0.02$ \\
\multicolumn{18}{@{}l}{\textit{Radii}}\\
\quad $R_1$ & 196 & $\mathbf{+0.18}$ & \textbf{0.031} & $\mathbf{+0.24}$ & $+0.18$ & 0.079 & $+0.16$ & $-0.01$ & 0.884 & $+0.05$ & 100 & $\mathbf{+0.30}$ & \textbf{0.008} & $+0.16$ & $+0.23$ & 0.211 & $+0.13$ \\
\quad $R_2$ & 196 & $-0.07$ & 0.474 & $-0.01$ & $+0.08$ & 0.455 & $+0.05$ & $\mathbf{-0.23}$ & \textbf{0.007} & $-0.16$ & 100 & $\mathbf{+0.37}$ & \textbf{0.002} & $-0.03$ & $+0.11$ & 0.504 & $-0.12$ \\
\multicolumn{18}{@{}l}{\textit{Luminosities}}\\
\quad $L_1$ & 197 & $+0.14$ & 0.084 & $\mathbf{+0.20}$ & $+0.17$ & 0.079 & $+0.16$ & $-0.04$ & 0.814 & $+0.01$ & 101 & $\mathbf{+0.25}$ & \textbf{0.030} & $+0.11$ & $+0.14$ & 0.359 & $+0.04$ \\
\quad $L_2$ & 197 & $+0.01$ & 0.936 & $+0.08$ & $+0.15$ & 0.168 & $+0.13$ & $-0.15$ & 0.117 & $-0.08$ & 101 & $\mathbf{+0.35}$ & \textbf{0.002} & $+0.04$ & $+0.05$ & 0.836 & $-0.15$ \\
\multicolumn{18}{@{}l}{\textit{Distance and metallicity}}\\
\quad distance & 271 & $+0.06$ & 0.474 & $+0.03$ & $-0.02$ & 0.831 & $-0.01$ & $+0.02$ & 0.825 & $-0.02$ & 125 & $\mathbf{-0.20}$ & \textbf{0.043} & $+0.02$ & $-0.17$ & 0.211 & $-0.07$ \\
\quad {[Fe/H]} & 63 & $+0.04$ & 0.831 & $+0.09$ & $-0.04$ & 0.831 & $-0.08$ & $-0.03$ & 0.872 & $+0.03$ & 31 & $\mathbf{+0.45}$ & \textbf{0.030} & $+0.15$ & $+0.26$ & 0.359 & $+0.18$ \\
\multicolumn{18}{@{}l}{\textit{Classification}}\\
\quad W subtype & 306 & $-0.05$ & 0.568 & $-0.05$ & $-0.02$ & 0.831 & $-0.02$ & $+0.01$ & 0.872 & $+0.01$ & 138 & $+0.03$ & 0.763 & $-0.06$ & $-0.03$ & 0.918 & $-0.07$ \\
\quad total eclipse & 306 & $+0.02$ & 0.831 & $+0.02$ & $+0.01$ & 0.831 & $+0.01$ & $+0.03$ & 0.814 & $+0.03$ & 138 & $+0.09$ & 0.429 & $+0.10$ & $+0.05$ & 0.836 & $+0.03$ \\
\multicolumn{18}{@{}l}{\textit{Spots}}\\
\quad spots & 306 & $+0.00$ & 0.947 & $+0.01$ & $-0.04$ & 0.718 & $-0.04$ & $+0.06$ & 0.672 & $+0.06$ & 138 & $+0.05$ & 0.639 & $+0.11$ & $+0.00$ & 0.991 & $+0.00$ \\
\bottomrule
\end{tabular}
\end{table*}

\subsection{Direction of the period change and the A/W subtype}
\label{sec:res_direction}

Whether the period of a contact binary increases or decreases indicates its evolutionary phase, so we compared the parameters of the two groups (\Cref{tab:groups}). Only the fill-out factor differs. Systems with increasing periods have a median $f$ of 0.31 against 0.17 for systems with decreasing periods, with a Mann--Whitney $p$-value of $7\times10^{-4}$ ($p_\mathrm{FDR}=0.012$) and $r_\mathrm{rb}=-0.26$. Consistently, the signed \dPdt\ correlates with $f$ ($\rho_\mathrm{s}=0.24$, $p_\mathrm{FDR}=5\times10^{-4}$), and according to the Kruskal--Wallis test, $f$ differs between the three trend classes ($p_\mathrm{FDR}=0.005$), with a median of 0.19 for the systems without a significant change. The relation is not caused by the data coverage. In a logistic regression at a fixed coverage, the odds of an increasing period grow by a factor of 1.7 per standard deviation of $f$ ($p_\mathrm{FDR}=0.012$). According to the Kruskal--Wallis test, the mass ratio, in particular, does not differ between the three trend classes ($p=0.70$), and a $\chi^2$ test shows that the spot flag and the eclipse type are unrelated to the direction ($p=0.47$ and $p=1.00$, respectively).

\begin{figure}
\centering
\includegraphics[width=\columnwidth]{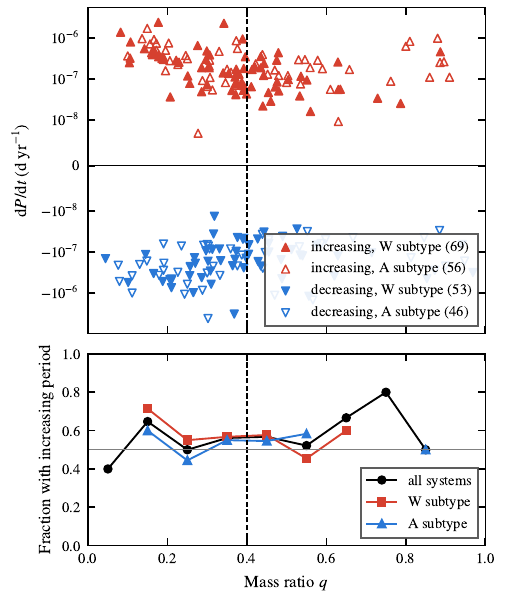}
\caption{Comparison with the mass-ratio rule of \citet{Qian2001}. Top: signed \dPdt\ against the mass ratio for systems with a significant change, with red upward triangles for increasing and blue downward triangles for decreasing periods, filled for W-subtype and open for A-subtype systems. The dashed line marks $q=0.4$, above which \citet{Qian2001} expected increasing and below which decreasing periods. Bottom: fraction of systems with an increasing period in bins of $q$ with at least five systems, for all systems and separately for the two subtypes.}
\label{fig:qian}
\end{figure}

\citet{Qian2001} proposed, from 30 W-subtype systems, that the period increases when $q>0.4$ and decreases when $q<0.4$. \Cref{fig:qian} tests this with our much larger sample. Among the W-subtype systems with a significant change, the period increases in 53\% of the 49 systems with $q>0.4$ and in 59\% of the 73 systems with $q<0.4$ (Fisher's exact test, $p=0.578$), so the proposed rule holds for only 46\% of them, no better than chance, in agreement with \citet{Dryomova2006}. The same is true for all systems together, with 56\% and 56\% (Fisher's exact test, $p=1.000$). The fraction of increasing periods stays close to one half at all mass ratios (\Cref{fig:qian}, bottom).

The two Binnendijk subtypes, A and W, differ in which component is hotter, the more massive one in A-type and the less massive one in W-type systems. They have been interpreted as different evolutionary stages or as a consequence of spots on the primary. We compared the period changes of the 144 A-type and 162 W-type systems directly. A $\chi^2$ test shows that the fraction of increasing periods is 39\% and 43\% for the A- and W-type systems, respectively, and the distribution over the three trend classes does not differ ($p=0.657$). The size of the change does not differ either (Mann--Whitney $p=0.397$ for $\log|\dPdt|$ and $p=0.687$ for the signed rate). Cyclic signals are found in 42\% and 48\% of the A- and W-type systems (Fisher's exact test, $p=0.421$), with indistinguishable periods and amplitudes (Mann--Whitney $p=0.725$ and $p=0.735$, respectively). The period changes therefore show no trace of the subtype, in agreement with \citet{Latkovic2021}.

 In the thermal relaxation oscillation picture the depth of contact changes during the cycle together with the direction of the mass flow \citep{Lucy1976,Flannery1976,Qian2001}. Mass transfer from the secondary to the more massive primary increases the period and widens the orbit, which makes the contact shallower, whereas transfer in the opposite direction decreases the period and deepens the contact again. Both groups therefore span a range of $f$, and which of them has the larger mean $f$ depends on how long a system spends at each depth during the two phases, which the models do not predict robustly. The observed sample shows that increasing periods are found preferentially in deep contact, which would correspond to systems early in the phase of mass transfer to the primary. The two distributions overlap strongly, however, so the sign of the period change of an individual system cannot be inferred from its fill-out factor.

\begin{table*}
\centering
\caption{Parameters with the smallest Mann--Whitney $p$-values between systems with increasing and decreasing periods (left) and between systems with and without a cyclic signal (right). $r_\mathrm{rb}$ is the rank-biserial correlation, which is negative when the first group has larger values.}
\label{tab:groups}
\begin{tabular}{@{}lrrrrr@{\hspace{8mm}}lrrrrr@{}}
\toprule
\multicolumn{6}{@{}c}{Increasing ($N_1$) vs decreasing ($N_0$)} & \multicolumn{6}{c@{}}{Cyclic signal ($N_1$) vs none ($N_0$)}\\
Parameter & $N_1/N_0$ & median$_1$ & median$_0$ & $p_\mathrm{FDR}$ & $r_\mathrm{rb}$ & Parameter & $N_1/N_0$ & median$_1$ & median$_0$ & $p_\mathrm{FDR}$ & $r_\mathrm{rb}$\\
\midrule
$f$ & 125/99 & $0.309$ & $0.173$ & 0.012 & $-0.26$ & distance & 125/146 & $0.201$ & $0.274$ & 0.011 & $+0.24$ \\
$L_2$ & 81/63 & $0.914$ & $0.700$ & 0.314 & $-0.20$ & $L_1$ & 101/96 & $1.95$ & $2.62$ & 0.021 & $+0.24$ \\
$T_2$ & 125/99 & $6150$ & $5847$ & 0.474 & $-0.13$ & $R_1$ & 100/96 & $1.28$ & $1.44$ & 0.021 & $+0.24$ \\
$L_1$ & 81/63 & $2.41$ & $1.97$ & 0.474 & $-0.15$ & $R_2$ & 100/96 & $0.791$ & $0.850$ & 0.061 & $+0.20$ \\
$|T_1-T_2|$ & 125/99 & $191$ & $226$ & 0.474 & $+0.12$ & $P$ & 138/168 & $0.368$ & $0.388$ & 0.079 & $+0.15$ \\
$R_1$ & 81/62 & $1.36$ & $1.26$ & 0.475 & $-0.12$ & $L_2$ & 101/96 & $0.700$ & $0.816$ & 0.089 & $+0.18$ \\
$T_1$ & 125/99 & $6083$ & $5877$ & 0.475 & $-0.09$ & $M_1$ & 109/108 & $1.21$ & $1.31$ & 0.131 & $+0.15$ \\
$M_1$ & 87/70 & $1.30$ & $1.19$ & 0.475 & $-0.11$ & $q$ & 138/168 & $0.381$ & $0.352$ & 0.136 & $-0.12$ \\
$R_2$ & 81/62 & $0.830$ & $0.776$ & 0.475 & $-0.11$ & $T_1$ & 138/168 & $5930$ & $6064$ & 0.195 & $+0.11$ \\
$M_1+M_2$ & 87/70 & $1.82$ & $1.68$ & 0.641 & $-0.08$ & $M_1+M_2$ & 109/107 & $1.67$ & $1.75$ & 0.223 & $+0.12$ \\
\bottomrule
\end{tabular}
\end{table*}

\subsection{Cyclic signals and the binary parameters}
\label{sec:res_cycpar}

\begin{figure*}
\centering
\includegraphics[width=\textwidth]{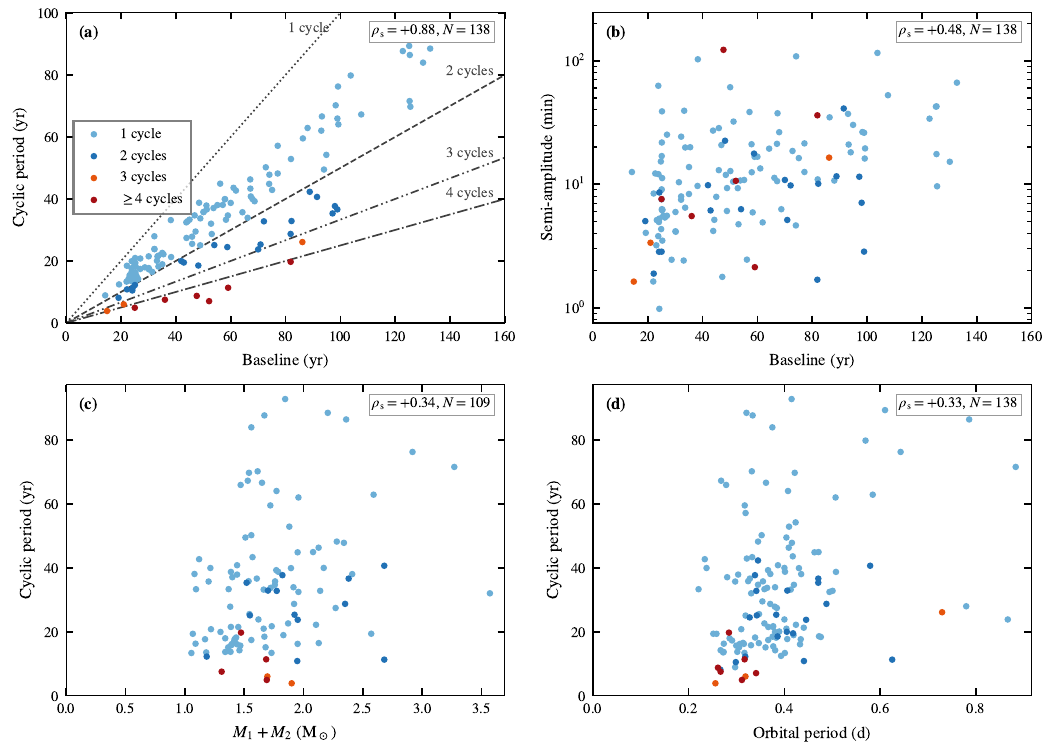}
\caption{Properties of the dominant cyclic signal, coloured by the number of complete cycles within the baseline. (a) Cyclic period against the baseline; the lines mark one (dotted), two (dashed), three (long dash-dotted) and four (dash-dotted) cycles within the baseline. (b) Semi-amplitude against the baseline. (c) Cyclic period against the total mass. (d) Cyclic period against the orbital period. Each panel gives the Spearman coefficient and the number of systems.}
\label{fig:cycpar}
\end{figure*}

If the cyclic signals are caused by third bodies, their properties should be unrelated to the inner binary, whereas a magnetic origin predicts more cycles in cooler and more active systems. The raw correlations suggest that the cyclic period increases with the total mass ($\rho_\mathrm{s}=0.34$) and with other measures of size (\Cref{tab:spearman}). All of these are much reduced after adjusting for the baseline, to $|\rho_\mathrm{part}|\le0.20$. The cyclic period is limited by, and follows, the baseline (\Cref{fig:cycpar}), and the massive, long-period systems are the bright ones with the longest records. The semi-amplitude correlates with no physical parameter but increases with the baseline ($\rho_\mathrm{s}=0.48$), because longer cycles accumulate larger \OC\ excursions.

Whether a cycle is detected at all depends mainly on the coverage. According to the Mann--Whitney test, systems with a cyclic signal have a median baseline of 49~yr against 25~yr for the others ($p=2\times10^{-18}$, \Cref{fig:cycbase}) and a median of 176 against 34 ground-based timings. In the raw comparison, a $\chi^2$ test shows that a cycle is found in 54\% of the spotted and 35\% of the unspotted systems ($p_\mathrm{FDR}=0.003$). At a fixed coverage, a logistic regression model shows that the odds of a cyclic signal are 2.4 times higher in spotted systems ($p_\mathrm{FDR}=0.011$). The parameters with significant odds ratios at a fixed coverage are $P$, $T_1$, spots, $M_1$, $M_1+M_2$, $R_1$, $R_2$, $L_1$ and $L_2$. A cycle is more likely in spotted systems, and less likely at longer periods, larger masses, radii and luminosities, and a higher primary temperature. Cooler, smaller and less massive contact binaries have deeper convective envelopes and are expected to be magnetically more active, which is the population in which an Applegate mechanism would operate most easily.

\subsection{Robustness and predictive power}
\label{sec:robust}

We repeated the main tests in three variants of the analysis (\Cref{tab:robust}). The first leaves out the 8 systems with a period flag (\Cref{sec:sample}). The correlations and the difference in $f$ between increasing and decreasing systems are then practically unchanged, and the Mann--Whitney test of this difference gives $p_\mathrm{FDR}=0.027$. The other two variants test whether unresolved cycles bias the secular results. The joint fits of \Cref{sec:joint} change the class of 55 of the 138 systems with a cyclic signal. In the second variant, we used the joint-fit rates and classes for these systems, which gives 104 increasing and 87 decreasing periods. The correlations of $\log|\dPdt|$ with $f$ and $q$ remain significant, with $\rho_\mathrm{s}=0.29$ and $-0.25$, and so does the difference in $f$ between increasing and decreasing systems, with medians of 0.30 and 0.17 (Mann--Whitney $p_\mathrm{FDR}=0.039$). In the third variant we kept only the 251 systems whose class is not changed by the joint fit. The results are the same, with $\rho_\mathrm{s}=0.28$ and $-0.26$ and medians of 0.34 and 0.17 ($p_\mathrm{FDR}=0.014$). Only the weak correlation with $M_2$ is no longer significant in this subset ($p_\mathrm{FDR}=0.058$), as expected if it only reflects the dependence on $q$. The dependence of the secular change on the contact configuration is therefore not produced by unresolved cycles.

Finally, a significant correlation in a sample of a few hundred systems does not mean that the parameters predict the behaviour of a single system. We tested this with decision trees and random forests trained on the parameters (\Cref{sec:appml}). Even the best model predicts the direction of the period change with a balanced accuracy of only 0.55, where 0.5 corresponds to guessing, so the direction cannot be predicted for an individual system although $f$ differs between the two groups. The size of the change is predicted with a cross-validated coefficient of determination of only $R^2=0.14$, so the correlations of \Cref{sec:res_size} explain only a small part of the variance of the individual rates. The detection of a cyclic signal and its period are predicted better by the data coverage alone than by the physical parameters. The coverage gives a balanced accuracy of 0.77 and $R^2=0.74$, whereas the physical parameters give at most 0.58 and 0.08.

\begin{table*}
\centering
\caption{Main correlations and group comparison for the adopted analysis and three variants: all systems with the quadratic fits of \Cref{sec:quadfit}, without the 8 systems with a period flag (\Cref{sec:sample}), with the rates and classes of the joint fits of \Cref{sec:joint} for the systems with a cyclic signal, and only the systems whose class is not changed by the joint fit. For the Mann--Whitney test of $f$ between increasing and decreasing periods, $N$ gives the numbers of the two groups and the next column their medians instead of $\rho_\mathrm{s}$.}
\label{tab:robust}
\setlength{\tabcolsep}{4pt}
\begin{tabular}{@{}llrrrrrrrrrrrr@{}}
\toprule
 & & \multicolumn{3}{c}{All systems} & \multicolumn{3}{c}{Without flagged} & \multicolumn{3}{c}{Joint fits} & \multicolumn{3}{c@{}}{Class unchanged}\\
\cmidrule(lr){3-5}\cmidrule(lr){6-8}\cmidrule(lr){9-11}\cmidrule(l){12-14}
Quantity & Parameter & $N$ & $\rho_\mathrm{s}$ & $p_\mathrm{FDR}$ & $N$ & $\rho_\mathrm{s}$ & $p_\mathrm{FDR}$ & $N$ & $\rho_\mathrm{s}$ & $p_\mathrm{FDR}$ & $N$ & $\rho_\mathrm{s}$ & $p_\mathrm{FDR}$ \\
\midrule
$\log|\dPdt|$ & $f$ & 306 & $+0.30$ & $6\times10^{-7}$ & 298 & $+0.31$ & $9\times10^{-7}$ & 306 & $+0.29$ & $3\times10^{-6}$ & 251 & $+0.28$ & $1\times10^{-4}$ \\
$\log|\dPdt|$ & $q$ & 306 & $-0.31$ & $6\times10^{-7}$ & 298 & $-0.30$ & $1\times10^{-6}$ & 306 & $-0.25$ & $1\times10^{-4}$ & 251 & $-0.26$ & $2\times10^{-4}$ \\
$\log|\dPdt|$ & $M_2$ & 216 & $-0.23$ & 0.004 & 211 & $-0.22$ & 0.007 & 216 & $-0.20$ & 0.019 & 172 & $-0.18$ & 0.058 \\
\dPdt & $f$ & 306 & $+0.24$ & $5\times10^{-4}$ & 298 & $+0.25$ & $4\times10^{-4}$ & 306 & $+0.21$ & 0.005 & 251 & $+0.24$ & 0.002 \\
inc.\ vs dec. & $f$ & 125/99 & 0.31/0.17 & 0.012 & 123/97 & 0.28/0.17 & 0.027 & 104/87 & 0.30/0.17 & 0.039 & 97/81 & 0.34/0.17 & 0.014 \\
\bottomrule
\end{tabular}
\end{table*}

\section{Discussion and conclusions}
\label{sec:discussion}

This section discusses the results in the order of the paper and states our conclusions. The \OC\ catalogue contains 306 contact binaries with 227\,231 timings over baselines of 8--133~yr. The 170\,647 space-based minima measured here make up 75\% of all timings, and 26\% of the systems contain catalogue timings with a wrong minimum type or cycle count. A homogeneous reprocessing of the archival timings is therefore needed before period changes can be compared between systems.

A secular period change is found in 224 systems, 125 increasing and 99 decreasing, with a median $|\dPdt|$ of $1.8\times10^{-7}$~\dyr. The classification is robust against the choice of bins and thresholds, and the injection tests give a false-positive rate of 0.8\%. The excess of increasing periods is not significant (\Cref{sec:res_secular}) and agrees with the near balance found in previous samples \citep{Dryomova2006,Kubiak2006,Latkovic2021}. It does not support the preference for decreasing periods among the fast-changing ASAS contact binaries of \citet{Pilecki2007}, although that sample selected only the fastest changes over 5~yr. A balance between the two signs is what the thermal relaxation oscillation picture predicts for a population observed at random phases of the cycle, if the phases of increasing and decreasing period last similarly long \citep{Lucy1976,Flannery1976}. A dominance of decreasing periods would instead be expected if angular momentum loss by a magnetised wind were the main driver, since it always shortens the period. On the time-scales covered by the timings, the exchange of mass between the components therefore appears to dominate over the loss of angular momentum.

The size of the period change increases with decreasing mass ratio and increasing fill-out factor (\Cref{sec:res_size}). A deeper contact means a wider neck between the stars through which mass and energy are exchanged, and a lower mass ratio makes the orbit more sensitive to a given transfer of mass. The relation is not caused by the data coverage, because it remains when the baseline is held fixed. Nor is it caused by unresolved cycles, because it remains when the cycles are fitted together with the quadratic term (\Cref{sec:robust}). It is what is expected if the exchange of mass through the common envelope drives the change. The configuration explains only a small part of the variance of the rates, however, with a cross-validated $R^2$ of 0.14, and the evolutionary state, unresolved cycles and tertiary companions must account for the rest.

The direction of the change depends on the fill-out factor as well. Systems with increasing periods have a median $f$ of 0.31 against 0.17 for those with decreasing periods, whereas the mass ratio and the A/W subtype are unrelated to the direction. The proposed dependence on the mass ratio \citep{Qian2001} is therefore not confirmed, in agreement with \citet{Dryomova2006} and \citet{Latkovic2021}. \citet{Latkovic2021} reported the tendency for increasing periods in deeper contact from literature values, and our homogeneous analysis of a larger sample makes it significant after the correction for multiple testing and at a fixed data coverage. In the thermal relaxation oscillation picture the depth of contact changes during the cycle, so the larger $f$ of the systems with increasing periods suggests that the phase of mass transfer to the primary begins in deep contact. The two groups overlap strongly, however, and the best model predicts the direction of an individual system with a balanced accuracy of only 0.55. The phase in the cycle, not the present configuration, decides the sign for an individual binary. Size and direction together point to the contact configuration as the parameter that controls the period evolution of the population.

Cyclic signals with periods of 3.9--97~yr are found in 138 systems (45\%), but only 44 systems (14\%) have at least one signal that covers two cycles. The detection rate and the periods of the cycles are governed by the baseline, and the apparent dependence of the periods on the masses and sizes of the binaries is a selection effect. The cycles also affect the secular rates. The injection tests show that some of the secular detections in systems with a cycle are unresolved sinusoids, and the joint fits remove the secular term in 42 of 117 such systems. Two mechanisms are usually invoked for the cycles. If the signals are due to third bodies, the minimum masses, with a median of 0.21~M$_\odot$, are typical of low-mass stellar companions and compatible with the high fraction of tertiaries among contact binaries \citep{Pribulla2006,Tokovinin2006}, although a few solutions require implausibly massive companions. The thin-shell Applegate mechanism is energetically possible for most signals, but the more realistic models of \citet{Lanza2006} and \citet{Volschow2016} make it more demanding. However, the dependence of the cyclic periods on the baseline, the small number of systems that cover two cycles and the effect of the cycles on the secular terms suggest that many signals are not strictly periodic (\Cref{sec:ltte}). The \OC\ diagrams of contact binaries appear to be dominated by the changes within the binary rather than by the dynamical effect of third bodies, which are detected mainly in detached eclipsing binaries \citep[e.g.][]{Borkovits2016}. A sinusoid then describes the time-scale and the size of a variation, not a physical orbit.

At a fixed coverage, cycles are more frequent in spotted systems and in cooler, smaller and less massive systems with deeper convective envelopes. The relation of the light-curve asymmetry of the space photometry to the timings and to the cycles is analysed in a separate paper, which is in preparation. These results favour a contribution of magnetic activity, but third bodies and magnetic activity are both energetically possible, and the cyclic signals are plausibly a mixture of the two. The present data cannot attribute an individual signal to one of them. Spectroscopic searches for tertiaries and long-term monitoring of the spot activity of the systems with cycles can decide between them for individual binaries.

The main limitations are the heterogeneous ground-based timings, whose uncertainties have to be inferred from their scatter, the uncertain time standard of some historical timings, the short coverage of the space photometry compared with the cycles, and the incomplete and heterogeneous physical parameters of WUMaCat. Longer space-based coverage will allow the candidate cycles to be confirmed and the secular and cyclic components to be separated more reliably. The space photometry will also allow a search for changes of the eclipse depths, which a non-coplanar third body would produce through the precession of the orbit. This search and the full characterisation of the O'Connell effect will be presented in that paper.

\section*{Acknowledgements}

This paper includes data collected by the \kepler, \ktwo\ and \tess\ missions, obtained from the MAST data archive at the Space Telescope Science Institute (STScI). Funding for the \kepler\ and \tess\ missions is provided by the NASA Science Mission Directorate. STScI is operated by the Association of Universities for Research in Astronomy, Inc., under NASA contract NAS 5-26555. This work has made use of data from the European Space Agency (ESA) mission \textit{Gaia} (\url{https://www.cosmos.esa.int/gaia}), processed by the \textit{Gaia} Data Processing and Analysis Consortium (DPAC). This research has made use of the SIMBAD database \citep{Wenger2000}, operated at CDS, Strasbourg, France, of LAMOST data, and of Bob Nelson's database of eclipsing-binary \OC\ files maintained by the AAVSO (footnote~\ref{fn:nelson}).

This work is supported by the Fundamental Fund of Thailand Science Research and Innovation (TSRI) through the National Astronomical Research Institute of Thailand (Public Organization) (FFB700062/0269). This research was also supported by Chiang Mai University. We thank the anonymous referee for the careful reading of the manuscript and the helpful comments, which have improved this paper.

\section*{Data Availability}
\label{sec:availability}

The full tables of the ground-based timings converted to BJD$_\mathrm{TDB}$ and of the space-based minima measured in this work, with the \OC\ values of all 306 systems, of the secular and cyclic period changes of the systems, and of all accepted cyclic signals are available as online supplementary material and are described in \Cref{sec:supp}. The code and the other data analysed in this article are available from the corresponding author upon reasonable request.

\bibliographystyle{mnras}
\bibliography{references}

@ARTICLE{Qian2001,
       author = {{Qian}, Shengbang},
        title = "{A possible relation between the period change and the mass ratio for W-type contact binaries}",
      journal = {\mnras},
         year = 2001,
        month = dec,
       volume = {328},
       number = {2},
        pages = {635-644},
          doi = {10.1046/j.1365-8711.2001.04931.x},
       adsurl = {https://ui.adsabs.harvard.edu/abs/2001MNRAS.328..635Q}
}

@ARTICLE{Dryomova2006,
       author = {{Dryomova}, G.~N. and {Svechnikov}, M.~A.},
        title = "{Variation in the orbital period of W UMa-type contact systems}",
      journal = {Astrophysics},
         year = 2006,
        month = jul,
       volume = {49},
       number = {3},
        pages = {358-369},
          doi = {10.1007/s10511-006-0036-9},
       adsurl = {https://ui.adsabs.harvard.edu/abs/2006Ap.....49..358D}
}

@ARTICLE{Kubiak2006,
       author = {{Kubiak}, M. and {Udalski}, A. and {Szymanski}, M.~K.},
        title = "{Period Changes of Contact Binaries in OGLE Database}",
      journal = {\actaa},
         year = 2006,
        month = sep,
       volume = {56},
        pages = {253-265},
       adsurl = {https://ui.adsabs.harvard.edu/abs/2006AcA....56..253K}
}

@ARTICLE{Pilecki2007,
       author = {{Pilecki}, B. and {Fabrycky}, D. and {Poleski}, R.},
        title = "{All-Sky Automated Survey eclipsing binaries with observed high period change rates}",
      journal = {\mnras},
         year = 2007,
        month = jun,
       volume = {378},
       number = {2},
        pages = {757-767},
          doi = {10.1111/j.1365-2966.2007.11828.x},
archivePrefix = {arXiv},
       eprint = {astro-ph/0703705},
 primaryClass = {astro-ph},
       adsurl = {https://ui.adsabs.harvard.edu/abs/2007MNRAS.378..757P}
}

@ARTICLE{Nanouris2015,
       author = {{Nanouris}, N. and {Kalimeris}, A. and {Antonopoulou}, E. and {Rovithis-Livaniou}, H.},
        title = "{Efficiency of ETV diagrams as diagnostic tools for long-term period variations. II. Non-conservative mass transfer, and gravitational radiation}",
      journal = {\aap},
         year = 2015,
        month = mar,
       volume = {575},
          eid = {A64},
        pages = {A64},
          doi = {10.1051/0004-6361/201323136},
archivePrefix = {arXiv},
       eprint = {1505.02466},
 primaryClass = {astro-ph.SR},
       adsurl = {https://ui.adsabs.harvard.edu/abs/2015A&A...575A..64N}
}

@ARTICLE{Latkovic2021,
       author = {{Latkovi{\'c}}, Olivera and {{\v{C}}eki}, Atila and {Lazarevi{\'c}}, Sanja},
        title = "{Statistics of 700 Individually Studied W UMa Stars}",
      journal = {\apjs},
         year = 2021,
        month = may,
       volume = {254},
       number = {1},
          eid = {10},
        pages = {10},
          doi = {10.3847/1538-4365/abeb23},
archivePrefix = {arXiv},
       eprint = {2103.06693},
 primaryClass = {astro-ph.SR},
       adsurl = {https://ui.adsabs.harvard.edu/abs/2021ApJS..254...10L}
}

@ARTICLE{Poro2022,
       author = {{Poro}, A. and {Sarabi}, S. and {Zamanpour}, S. and {Fotouhi}, S. and {Davoudi}, F. and {Khakpash}, S. and {Salehian}, S. Ranjbar and {Madayen}, T. and {Foroutanfar}, A. and {Bakhshi}, E. and {Mahdavi}, N.~S. and {Alicavus}, F. and {Farahani}, A. Mazidabadi and {Sabbaghian}, G. and {Hosseini}, R.~S. and {Aryaeefar}, A. and {Hemati}, M.},
        title = "{Investigation of the orbital period and mass relations for W UMa-type contact systems}",
      journal = {\mnras},
         year = 2022,
        month = mar,
       volume = {510},
       number = {4},
        pages = {5315-5329},
          doi = {10.1093/mnras/stab3775},
archivePrefix = {arXiv},
       eprint = {2112.13276},
 primaryClass = {astro-ph.SR},
       adsurl = {https://ui.adsabs.harvard.edu/abs/2022MNRAS.510.5315P}
}

@ARTICLE{Poro2026,
       author = {{Poro}, Atila and {Jafarzadeh}, S. Javad and {Li}, Kai and {Coliac}, Jean-Fran{\c{c}}ois and {Baudart}, Sabrina and {Guo}, Meng and {Wullaert}, Patrick and {Valls-Gabaud}, David and {Ben Lassoued}, Anis and {Verilhac}, Daniel and {Corp}, Laurent and {Foguenne}, Emmanuel and {Lerat}, Herv{\'e} and {Marquette}, Jean-Baptiste and {Vasseur}, Serge and {Lekic}, Anica and {Alicavus}, Fahri and {Alan}, Neslihan},
        title = "{BSN. VIII. Detailed Photometric Modeling of Ten W UMa Contact Binaries and a Revised Empirical Period-Mass Relationship}",
      journal = {\pasp},
         year = 2026,
        month = sep,
       volume = {138},
       number = {9},
          eid = {094205},
        pages = {094205},
          doi = {10.1088/1538-3873/aea18c},
archivePrefix = {arXiv},
       eprint = {2608.27601},
 primaryClass = {astro-ph.SR},
       adsurl = {https://ui.adsabs.harvard.edu/abs/2026PASP..138i4205P}
}

@ARTICLE{Irwin1952,
       author = {{Irwin}, John B.},
        title = "{The Determination of a Light-Time Orbit.}",
      journal = {\apj},
         year = 1952,
        month = jul,
       volume = {116},
        pages = {211},
          doi = {10.1086/145604},
       adsurl = {https://ui.adsabs.harvard.edu/abs/1952ApJ...116..211I}
}

@ARTICLE{Applegate1992,
       author = {{Applegate}, James H.},
        title = "{A Mechanism for Orbital Period Modulation in Close Binaries}",
      journal = {\apj},
         year = 1992,
        month = feb,
       volume = {385},
        pages = {621},
          doi = {10.1086/170967},
       adsurl = {https://ui.adsabs.harvard.edu/abs/1992ApJ...385..621A}
}

@ARTICLE{Kwee1956,
       author = {{Kwee}, K.~K. and {van Woerden}, H.},
        title = "{A method for computing accurately the epoch of minimum of an eclipsing variable}",
      journal = {\bain},
         year = 1956,
        month = may,
       volume = {12},
        pages = {327},
       adsurl = {https://ui.adsabs.harvard.edu/abs/1956BAN....12..327K}
}

@ARTICLE{Stellingwerf1978,
       author = {{Stellingwerf}, R.~F.},
        title = "{Period determination using phase dispersion minimization.}",
      journal = {\apj},
         year = 1978,
        month = sep,
       volume = {224},
        pages = {953-960},
          doi = {10.1086/156444},
       adsurl = {https://ui.adsabs.harvard.edu/abs/1978ApJ...224..953S}
}

@ARTICLE{Zechmeister2009,
       author = {{Zechmeister}, M. and {K{\"u}rster}, M.},
        title = "{The generalised Lomb-Scargle periodogram. A new formalism for the floating-mean and Keplerian periodograms}",
      journal = {\aap},
         year = 2009,
        month = mar,
       volume = {496},
       number = {2},
        pages = {577-584},
          doi = {10.1051/0004-6361:200811296},
archivePrefix = {arXiv},
       eprint = {0901.2573},
 primaryClass = {astro-ph.IM},
       adsurl = {https://ui.adsabs.harvard.edu/abs/2009A&A...496..577Z}
}

@article{Benjamini1995,
    author = {Benjamini, Yoav and Hochberg, Yosef},
    title = {Controlling the False Discovery Rate: A Practical and Powerful Approach to Multiple Testing},
    journal = {Journal of the Royal Statistical Society: Series B (Methodological)},
    volume = {57},
    number = {1},
    pages = {289-300},
    year = {1995},
    month = {01},
    issn = {0035-9246},
    doi = {10.1111/j.2517-6161.1995.tb02031.x},
    url = {https://doi.org/10.1111/j.2517-6161.1995.tb02031.x},
}

@ARTICLE{Kalimeris2002,
       author = {{Kalimeris}, A. and {Rovithis-Livaniou}, H. and {Rovithis}, P.},
        title = "{Starspots and photometric noise on observed minus calculated (O-C) diagrams}",
      journal = {\aap},
         year = 2002,
        month = jun,
       volume = {387},
        pages = {969-976},
          doi = {10.1051/0004-6361:20020456},
       adsurl = {https://ui.adsabs.harvard.edu/abs/2002A&A...387..969K}
}

@ARTICLE{Pedregosa2011,
       author = {{Pedregosa}, Fabian and {Varoquaux}, Ga{\"e}l and {Gramfort}, Alexandre and {Michel}, Vincent and {Thirion}, Bertrand and {Grisel}, Olivier and {Blondel}, Mathieu and {M{\"u}ller}, Andreas and {Nothman}, Joel and {Louppe}, Gilles and {Prettenhofer}, Peter and {Weiss}, Ron and {Dubourg}, Vincent and {Vanderplas}, Jake and {Passos}, Alexandre and {Cournapeau}, David and {Brucher}, Matthieu and {Perrot}, Matthieu and {Duchesnay}, {\'E}douard},
        title = "{Scikit-learn: Machine Learning in Python}",
      journal = {Journal of Machine Learning Research},
         year = 2011,
        month = oct,
       volume = {12},
        pages = {2825-2830},
          doi = {10.48550/arXiv.1201.0490},
archivePrefix = {arXiv},
       eprint = {1201.0490},
 primaryClass = {cs.LG},
       adsurl = {https://ui.adsabs.harvard.edu/abs/2011JMLR...12.2825P}
}

@ARTICLE{Baluev2008,
       author = {{Baluev}, R.~V.},
        title = "{Assessing the statistical significance of periodogram peaks}",
      journal = {\mnras},
         year = 2008,
        month = apr,
       volume = {385},
       number = {3},
        pages = {1279-1285},
          doi = {10.1111/j.1365-2966.2008.12689.x},
archivePrefix = {arXiv},
       eprint = {0711.0330},
 primaryClass = {astro-ph},
       adsurl = {https://ui.adsabs.harvard.edu/abs/2008MNRAS.385.1279B}
}

@ARTICLE{Eastman2010,
       author = {{Eastman}, Jason and {Siverd}, Robert and {Gaudi}, B. Scott},
        title = "{Achieving Better Than 1 Minute Accuracy in the Heliocentric and Barycentric Julian Dates}",
      journal = {\pasp},
         year = 2010,
        month = aug,
       volume = {122},
       number = {894},
        pages = {935},
          doi = {10.1086/655938},
archivePrefix = {arXiv},
       eprint = {1005.4415},
 primaryClass = {astro-ph.IM},
       adsurl = {https://ui.adsabs.harvard.edu/abs/2010PASP..122..935E}
}

@ARTICLE{Tran2013,
       author = {{Tran}, K. and {Levine}, A. and {Rappaport}, S. and {Borkovits}, T. and {Csizmadia}, Sz. and {Kalomeni}, B.},
        title = "{The Anticorrelated Nature of the Primary and Secondary Eclipse Timing Variations for the Kepler Contact Binaries}",
      journal = {\apj},
         year = 2013,
        month = sep,
       volume = {774},
       number = {1},
          eid = {81},
        pages = {81},
          doi = {10.1088/0004-637X/774/1/81},
archivePrefix = {arXiv},
       eprint = {1305.4639},
 primaryClass = {astro-ph.SR},
       adsurl = {https://ui.adsabs.harvard.edu/abs/2013ApJ...774...81T}
}

@book{Burnham2002,
  title     = {Model Selection and Multimodel Inference: A Practical Information-Theoretic Approach},
  author    = {Burnham, Kenneth P. and Anderson, David R.},
  year      = {2002},
  edition   = {2nd},
  publisher = {Springer-Verlag},
  address   = {New York},
  isbn      = {978-0-387-95364-9},
  doi       = {10.1007/b97636}
}

@ARTICLE{Borucki2010,
       author = {{Borucki}, William J. and {Koch}, David and {Basri}, Gibor and {Batalha}, Natalie and {Brown}, Timothy and {Caldwell}, Douglas and {Caldwell}, John and {Christensen-Dalsgaard}, J{\o}rgen and {Cochran}, William D. and {DeVore}, Edna and {Dunham}, Edward W. and {Dupree}, Andrea K. and {Gautier}, Thomas N. and {Geary}, John C. and {Gilliland}, Ronald and {Gould}, Alan and {Howell}, Steve B. and {Jenkins}, Jon M. and {Kondo}, Yoji and {Latham}, David W. and {Marcy}, Geoffrey W. and {Meibom}, S{\o}ren and {Kjeldsen}, Hans and {Lissauer}, Jack J. and {Monet}, David G. and {Morrison}, David and {Sasselov}, Dimitar and {Tarter}, Jill and {Boss}, Alan and {Brownlee}, Don and {Owen}, Toby and {Buzasi}, Derek and {Charbonneau}, David and {Doyle}, Laurance and {Fortney}, Jonathan and {Ford}, Eric B. and {Holman}, Matthew J. and {Seager}, Sara and {Steffen}, Jason H. and {Welsh}, William F. and {Rowe}, Jason and {Anderson}, Howard and {Buchhave}, Lars and {Ciardi}, David and {Walkowicz}, Lucianne and {Sherry}, William and {Horch}, Elliott and {Isaacson}, Howard and {Everett}, Mark E. and {Fischer}, Debra and {Torres}, Guillermo and {Johnson}, John Asher and {Endl}, Michael and {MacQueen}, Phillip and {Bryson}, Stephen T. and {Dotson}, Jessie and {Haas}, Michael and {Kolodziejczak}, Jeffrey and {Van Cleve}, Jeffrey and {Chandrasekaran}, Hema and {Twicken}, Joseph D. and {Quintana}, Elisa V. and {Clarke}, Bruce D. and {Allen}, Christopher and {Li}, Jie and {Wu}, Haley and {Tenenbaum}, Peter and {Verner}, Ekaterina and {Bruhweiler}, Frederick and {Barnes}, Jason and {Prsa}, Andrej},
        title = "{Kepler Planet-Detection Mission: Introduction and First Results}",
      journal = {Science},
         year = 2010,
        month = feb,
       volume = {327},
       number = {5968},
        pages = {977},
          doi = {10.1126/science.1185402},
       adsurl = {https://ui.adsabs.harvard.edu/abs/2010Sci...327..977B}
}

@ARTICLE{Howell2014,
       author = {{Howell}, Steve B. and {Sobeck}, Charlie and {Haas}, Michael and {Still}, Martin and {Barclay}, Thomas and {Mullally}, Fergal and {Troeltzsch}, John and {Aigrain}, Suzanne and {Bryson}, Stephen T. and {Caldwell}, Doug and {Chaplin}, William J. and {Cochran}, William D. and {Huber}, Daniel and {Marcy}, Geoffrey W. and {Miglio}, Andrea and {Najita}, Joan R. and {Smith}, Marcie and {Twicken}, J.~D. and {Fortney}, Jonathan J.},
        title = "{The K2 Mission: Characterization and Early Results}",
      journal = {\pasp},
         year = 2014,
        month = apr,
       volume = {126},
       number = {938},
        pages = {398},
          doi = {10.1086/676406},
archivePrefix = {arXiv},
       eprint = {1402.5163},
 primaryClass = {astro-ph.IM},
       adsurl = {https://ui.adsabs.harvard.edu/abs/2014PASP..126..398H}
}

@ARTICLE{Ricker2015,
       author = {{Ricker}, George R. and {Winn}, Joshua N. and {Vanderspek}, Roland and {Latham}, David W. and {Bakos}, G{\'a}sp{\'a}r {\'A}. and {Bean}, Jacob L. and {Berta-Thompson}, Zachory K. and {Brown}, Timothy M. and {Buchhave}, Lars and {Butler}, Nathaniel R. and {Butler}, R. Paul and {Chaplin}, William J. and {Charbonneau}, David and {Christensen-Dalsgaard}, J{\o}rgen and {Clampin}, Mark and {Deming}, Drake and {Doty}, John and {De Lee}, Nathan and {Dressing}, Courtney and {Dunham}, Edward W. and {Endl}, Michael and {Fressin}, Francois and {Ge}, Jian and {Henning}, Thomas and {Holman}, Matthew J. and {Howard}, Andrew W. and {Ida}, Shigeru and {Jenkins}, Jon M. and {Jernigan}, Garrett and {Johnson}, John Asher and {Kaltenegger}, Lisa and {Kawai}, Nobuyuki and {Kjeldsen}, Hans and {Laughlin}, Gregory and {Levine}, Alan M. and {Lin}, Douglas and {Lissauer}, Jack J. and {MacQueen}, Phillip and {Marcy}, Geoffrey and {McCullough}, Peter R. and {Morton}, Timothy D. and {Narita}, Norio and {Paegert}, Martin and {Palle}, Enric and {Pepe}, Francesco and {Pepper}, Joshua and {Quirrenbach}, Andreas and {Rinehart}, Stephen A. and {Sasselov}, Dimitar and {Sato}, Bun'ei and {Seager}, Sara and {Sozzetti}, Alessandro and {Stassun}, Keivan G. and {Sullivan}, Peter and {Szentgyorgyi}, Andrew and {Torres}, Guillermo and {Udry}, Stephane and {Villasenor}, Joel},
        title = "{Transiting Exoplanet Survey Satellite (TESS)}",
      journal = {Journal of Astronomical Telescopes, Instruments, and Systems},
         year = 2015,
        month = jan,
       volume = {1},
          eid = {014003},
        pages = {014003},
          doi = {10.1117/1.JATIS.1.1.014003},
archivePrefix = {arXiv},
       eprint = {1406.0151},
 primaryClass = {astro-ph.EP},
       adsurl = {https://ui.adsabs.harvard.edu/abs/2015JATIS...1a4003R}
}

@INPROCEEDINGS{Jenkins2016,
       author = {{Jenkins}, Jon M. and {Twicken}, Joseph D. and {McCauliff}, Sean and {Campbell}, Jennifer and {Sanderfer}, Dwight and {Lung}, David and {Mansouri-Samani}, Masoud and {Girouard}, Forrest and {Tenenbaum}, Peter and {Klaus}, Todd and {Smith}, Jeffrey C. and {Caldwell}, Douglas A. and {Chacon}, A.~D. and {Henze}, Christopher and {Heiges}, Cory and {Latham}, David W. and {Morgan}, Edward and {Swade}, Daryl and {Rinehart}, Stephen and {Vanderspek}, Roland},
        title = "{The TESS science processing operations center}",
    booktitle = {Software and Cyberinfrastructure for Astronomy IV},
         year = 2016,
       editor = {{Chiozzi}, Gianluca and {Guzman}, Juan C.},
       series = {Society of Photo-Optical Instrumentation Engineers (SPIE) Conference Series},
       volume = {9913},
        month = aug,
          eid = {99133E},
        pages = {99133E},
          doi = {10.1117/12.2233418},
       adsurl = {https://ui.adsabs.harvard.edu/abs/2016SPIE.9913E..3EJ}
}

@ARTICLE{Caldwell2020,
       author = {{Caldwell}, Douglas A. and {Tenenbaum}, Peter and {Twicken}, Joseph D. and {Jenkins}, Jon M. and {Ting}, Eric and {Smith}, Jeffrey C. and {Hedges}, Christina and {Fausnaugh}, Michael M. and {Rose}, Mark and {Burke}, Christopher},
        title = "{TESS Science Processing Operations Center FFI Target List Products}",
      journal = {Research Notes of the American Astronomical Society},
         year = 2020,
        month = nov,
       volume = {4},
       number = {11},
          eid = {201},
        pages = {201},
          doi = {10.3847/2515-5172/abc9b3},
archivePrefix = {arXiv},
       eprint = {2011.05495},
 primaryClass = {astro-ph.EP},
       adsurl = {https://ui.adsabs.harvard.edu/abs/2020RNAAS...4..201C}
}

@ARTICLE{Huang2020,
       author = {{Huang}, Chelsea X. and {Vanderburg}, Andrew and {P{\'a}l}, Andras and {Sha}, Lizhou and {Yu}, Liang and {Fong}, Willie and {Fausnaugh}, Michael and {Shporer}, Avi and {Guerrero}, Natalia and {Vanderspek}, Roland and {Ricker}, George},
        title = "{Photometry of 10 Million Stars from the First Two Years of TESS Full Frame Images: Part I}",
      journal = {Research Notes of the American Astronomical Society},
         year = 2020,
        month = nov,
       volume = {4},
       number = {11},
          eid = {204},
        pages = {204},
          doi = {10.3847/2515-5172/abca2e},
archivePrefix = {arXiv},
       eprint = {2011.06459},
 primaryClass = {astro-ph.EP},
       adsurl = {https://ui.adsabs.harvard.edu/abs/2020RNAAS...4..204H}
}

@ARTICLE{Prsa2022,
       author = {{Pr{\v{s}}a}, Andrej and {Kochoska}, Angela and {Conroy}, Kyle E. and {Eisner}, Nora and {Hey}, Daniel R. and {IJspeert}, Luc and {Kruse}, Ethan and {Fleming}, Scott W. and {Johnston}, Cole and {Kristiansen}, Martti H. and {LaCourse}, Daryll and {Mortensen}, Danielle and {Pepper}, Joshua and {Stassun}, Keivan G. and {Torres}, Guillermo and {Abdul-Masih}, Michael and {Chakraborty}, Joheen and {Gagliano}, Robert and {Guo}, Zhao and {Hambleton}, Kelly and {Hong}, Kyeongsoo and {Jacobs}, Thomas and {Jones}, David and {Kostov}, Veselin and {Lee}, Jae Woo and {Omohundro}, Mark and {Orosz}, Jerome A. and {Page}, Emma J. and {Powell}, Brian P. and {Rappaport}, Saul and {Reed}, Phill and {Schnittman}, Jeremy and {Schwengeler}, Hans Martin and {Shporer}, Avi and {Terentev}, Ivan A. and {Vanderburg}, Andrew and {Welsh}, William F. and {Caldwell}, Douglas A. and {Doty}, John P. and {Jenkins}, Jon M. and {Latham}, David W. and {Ricker}, George R. and {Seager}, Sara and {Schlieder}, Joshua E. and {Shiao}, Bernie and {Vanderspek}, Roland and {Winn}, Joshua N.},
        title = "{TESS Eclipsing Binary Stars. I. Short-cadence Observations of 4584 Eclipsing Binaries in Sectors 1-26}",
      journal = {\apjs},
         year = 2022,
        month = jan,
       volume = {258},
       number = {1},
          eid = {16},
        pages = {16},
          doi = {10.3847/1538-4365/ac324a},
archivePrefix = {arXiv},
       eprint = {2110.13382},
 primaryClass = {astro-ph.SR},
       adsurl = {https://ui.adsabs.harvard.edu/abs/2022ApJS..258...16P}
}

@ARTICLE{Luger2016,
       author = {{Luger}, Rodrigo and {Agol}, Eric and {Kruse}, Ethan and {Barnes}, Rory and {Becker}, Andrew and {Foreman-Mackey}, Daniel and {Deming}, Drake},
        title = "{EVEREST: Pixel Level Decorrelation of K2 Light Curves}",
      journal = {\aj},
         year = 2016,
        month = oct,
       volume = {152},
       number = {4},
          eid = {100},
        pages = {100},
          doi = {10.3847/0004-6256/152/4/100},
archivePrefix = {arXiv},
       eprint = {1607.00524},
 primaryClass = {astro-ph.EP},
       adsurl = {https://ui.adsabs.harvard.edu/abs/2016AJ....152..100L}
}

@ARTICLE{Vanderburg2014,
       author = {{Vanderburg}, Andrew and {Johnson}, John Asher},
        title = "{A Technique for Extracting Highly Precise Photometry for the Two-Wheeled Kepler Mission}",
      journal = {\pasp},
         year = 2014,
        month = oct,
       volume = {126},
       number = {944},
        pages = {948},
          doi = {10.1086/678764},
archivePrefix = {arXiv},
       eprint = {1408.3853},
 primaryClass = {astro-ph.IM},
       adsurl = {https://ui.adsabs.harvard.edu/abs/2014PASP..126..948V}
}

@ARTICLE{GaiaDR2,
       author = {{Gaia Collaboration} and {Brown}, A.~G.~A. and {Vallenari}, A. and {Prusti}, T. and {de Bruijne}, J.~H.~J. and {Babusiaux}, C. and {Bailer-Jones}, C.~A.~L. and {Biermann}, M. and {Evans}, D.~W. and {Eyer}, L. and {Jansen}, F. and {Jordi}, C. and {Klioner}, S.~A. and {Lammers}, U. and {Lindegren}, L. and {Luri}, X. and {Mignard}, F. and {Panem}, C. and {Pourbaix}, D. and {Randich}, S. and {Sartoretti}, P. and {Siddiqui}, H.~I. and {Soubiran}, C. and {van Leeuwen}, F. and {Walton}, N.~A. and {Arenou}, F. and {Bastian}, U. and {Cropper}, M. and {Drimmel}, R. and {Katz}, D. and {Lattanzi}, M.~G. and {Bakker}, J. and {Cacciari}, C. and {Casta{\~n}eda}, J. and {Chaoul}, L. and {Cheek}, N. and {De Angeli}, F. and {Fabricius}, C. and {Guerra}, R. and {Holl}, B. and {Masana}, E. and {Messineo}, R. and {Mowlavi}, N. and {Nienartowicz}, K. and {Panuzzo}, P. and {Portell}, J. and {Riello}, M. and {Seabroke}, G.~M. and {Tanga}, P. and {Th{\'e}venin}, F. and {Gracia-Abril}, G. and {Comoretto}, G. and {Garcia-Reinaldos}, M. and {Teyssier}, D. and {Altmann}, M. and {Andrae}, R. and {Audard}, M. and {Bellas-Velidis}, I. and {Benson}, K. and {Berthier}, J. and {Blomme}, R. and {Burgess}, P. and {Busso}, G. and {Carry}, B. and {Cellino}, A. and {Clementini}, G. and {Clotet}, M. and {Creevey}, O. and {Davidson}, M. and {De Ridder}, J. and {Delchambre}, L. and {Dell'Oro}, A. and {Ducourant}, C. and {Fern{\'a}ndez-Hern{\'a}ndez}, J. and {Fouesneau}, M. and {Fr{\'e}mat}, Y. and {Galluccio}, L. and {Garc{\'\i}a-Torres}, M. and {Gonz{\'a}lez-N{\'u}{\~n}ez}, J. and {Gonz{\'a}lez-Vidal}, J.~J. and {Gosset}, E. and {Guy}, L.~P. and {Halbwachs}, J.-L. and {Hambly}, N.~C. and {Harrison}, D.~L. and {Hern{\'a}ndez}, J. and {Hestroffer}, D. and {Hodgkin}, S.~T. and {Hutton}, A. and {Jasniewicz}, G. and {Jean-Antoine-Piccolo}, A. and {Jordan}, S. and {Korn}, A.~J. and {Krone-Martins}, A. and {Lanzafame}, A.~C. and {Lebzelter}, T. and {L{\"o}ffler}, W. and {Manteiga}, M. and {Marrese}, P.~M. and {Mart{\'\i}n-Fleitas}, J.~M. and {Moitinho}, A. and {Mora}, A. and {Muinonen}, K. and {Osinde}, J. and {Pancino}, E. and {Pauwels}, T. and {Petit}, J.-M. and {Recio-Blanco}, A. and {Richards}, P.~J. and {Rimoldini}, L. and {Robin}, A.~C. and {Sarro}, L.~M. and {Siopis}, C. and {Smith}, M. and {Sozzetti}, A. and {S{\"u}veges}, M. and {Torra}, J. and {van Reeven}, W. and {Abbas}, U. and {Abreu Aramburu}, A. and {Accart}, S. and {Aerts}, C. and {Altavilla}, G. and {{\'A}lvarez}, M.~A. and {Alvarez}, R. and {Alves}, J. and {Anderson}, R.~I. and {Andrei}, A.~H. and {Anglada Varela}, E. and {Antiche}, E. and {Antoja}, T. and {Arcay}, B. and {Astraatmadja}, T.~L. and {Bach}, N. and {Baker}, S.~G. and {Balaguer-N{\'u}{\~n}ez}, L. and {Balm}, P. and {Barache}, C. and {Barata}, C. and {Barbato}, D. and {Barblan}, F. and {Barklem}, P.~S. and {Barrado}, D. and {Barros}, M. and {Barstow}, M.~A. and {Bartholom{\'e} Mu{\~n}oz}, S. and {Bassilana}, J.-L. and {Becciani}, U. and {Bellazzini}, M. and {Berihuete}, A. and {Bertone}, S. and {Bianchi}, L. and {Bienaym{\'e}}, O. and {Blanco-Cuaresma}, S. and {Boch}, T. and {Boeche}, C. and {Bombrun}, A. and {Borrachero}, R. and {Bossini}, D. and {Bouquillon}, S. and {Bourda}, G. and {Bragaglia}, A. and {Bramante}, L. and {Breddels}, M.~A. and {Bressan}, A. and {Brouillet}, N. and {Br{\"u}semeister}, T. and {Brugaletta}, E. and {Bucciarelli}, B. and {Burlacu}, A. and {Busonero}, D. and {Butkevich}, A.~G. and {Buzzi}, R. and {Caffau}, E. and {Cancelliere}, R. and {Cannizzaro}, G. and {Cantat-Gaudin}, T. and {Carballo}, R. and {Carlucci}, T. and {Carrasco}, J.~M. and {Casamiquela}, L. and {Castellani}, M. and {Castro-Ginard}, A. and {Charlot}, P. and {Chemin}, L. and {Chiavassa}, A. and {Cocozza}, G. and {Costigan}, G. and {Cowell}, S. and {Crifo}, F. and {Crosta}, M. and {Crowley}, C. and {Cuypers}, J. and {Dafonte}, C. and {Damerdji}, Y. and {Dapergolas}, A. and {David}, P. and {David}, M. and {de Laverny}, P. and {De Luise}, F.},
        title = "{Gaia Data Release 2. Summary of the contents and survey properties}",
      journal = {\aap},
         year = 2018,
        month = aug,
       volume = {616},
          eid = {A1},
        pages = {A1},
          doi = {10.1051/0004-6361/201833051},
archivePrefix = {arXiv},
       eprint = {1804.09365},
 primaryClass = {astro-ph.GA},
       adsurl = {https://ui.adsabs.harvard.edu/abs/2018A&A...616A...1G}
}

@ARTICLE{Cui2012,
       author = {{Cui}, Xiang-Qun and {Zhao}, Yong-Heng and {Chu}, Yao-Quan and {Li}, Guo-Ping and {Li}, Qi and {Zhang}, Li-Ping and {Su}, Hong-Jun and {Yao}, Zheng-Qiu and {Wang}, Ya-Nan and {Xing}, Xiao-Zheng and {Li}, Xin-Nan and {Zhu}, Yong-Tian and {Wang}, Gang and {Gu}, Bo-Zhong and {Luo}, A.-Li and {Xu}, Xin-Qi and {Zhang}, Zhen-Chao and {Liu}, Gen-Rong and {Zhang}, Hao-Tong and {Yang}, De-Hua and {Cao}, Shu-Yun and {Chen}, Hai-Yuan and {Chen}, Jian-Jun and {Chen}, Kun-Xin and {Chen}, Ying and {Chu}, Jia-Ru and {Feng}, Lei and {Gong}, Xue-Fei and {Hou}, Yong-Hui and {Hu}, Hong-Zhuan and {Hu}, Ning-Sheng and {Hu}, Zhong-Wen and {Jia}, Lei and {Jiang}, Fang-Hua and {Jiang}, Xiang and {Jiang}, Zi-Bo and {Jin}, Ge and {Li}, Ai-Hua and {Li}, Yan and {Li}, Ye-Ping and {Liu}, Guan-Qun and {Liu}, Zhi-Gang and {Lu}, Wen-Zhi and {Mao}, Yin-Dun and {Men}, Li and {Qi}, Yong-Jun and {Qi}, Zhao-Xiang and {Shi}, Huo-Ming and {Tang}, Zheng-Hong and {Tao}, Qing-Sheng and {Wang}, Da-Qi and {Wang}, Dan and {Wang}, Guo-Min and {Wang}, Hai and {Wang}, Jia-Ning and {Wang}, Jian and {Wang}, Jian-Ling and {Wang}, Jian-Ping and {Wang}, Lei and {Wang}, Shu-Qing and {Wang}, You and {Wang}, Yue-Fei and {Xu}, Ling-Zhe and {Xu}, Yan and {Yang}, Shi-Hai and {Yu}, Yong and {Yuan}, Hui and {Yuan}, Xiang-Yan and {Zhai}, Chao and {Zhang}, Jing and {Zhang}, Yan-Xia and {Zhang}, Yong and {Zhao}, Ming and {Zhou}, Fang and {Zhou}, Guo-Hua and {Zhu}, Jie and {Zou}, Si-Cheng},
        title = "{The Large Sky Area Multi-Object Fiber Spectroscopic Telescope (LAMOST)}",
      journal = {Research in Astronomy and Astrophysics},
         year = 2012,
        month = sep,
       volume = {12},
       number = {9},
        pages = {1197-1242},
          doi = {10.1088/1674-4527/12/9/003},
       adsurl = {https://ui.adsabs.harvard.edu/abs/2012RAA....12.1197C}
}

@ARTICLE{Wenger2000,
       author = {{Wenger}, M. and {Ochsenbein}, F. and {Egret}, D. and {Dubois}, P. and {Bonnarel}, F. and {Borde}, S. and {Genova}, F. and {Jasniewicz}, G. and {Lalo{\"e}}, S. and {Lesteven}, S. and {Monier}, R.},
        title = "{The SIMBAD astronomical database. The CDS reference database for astronomical objects}",
      journal = {\aaps},
         year = 2000,
        month = apr,
       volume = {143},
        pages = {9-22},
          doi = {10.1051/aas:2000332},
archivePrefix = {arXiv},
       eprint = {astro-ph/0002110},
 primaryClass = {astro-ph},
       adsurl = {https://ui.adsabs.harvard.edu/abs/2000A&AS..143....9W}
}

@ARTICLE{Foreman-Mackey2013,
       author = {{Foreman-Mackey}, Daniel and {Hogg}, David W. and {Lang}, Dustin and {Goodman}, Jonathan},
        title = "{emcee: The MCMC Hammer}",
      journal = {\pasp},
         year = 2013,
        month = mar,
       volume = {125},
       number = {925},
        pages = {306},
          doi = {10.1086/670067},
archivePrefix = {arXiv},
       eprint = {1202.3665},
 primaryClass = {astro-ph.IM},
       adsurl = {https://ui.adsabs.harvard.edu/abs/2013PASP..125..306F}
}

@MISC{Lightkurve2018,
       author = {{Lightkurve Collaboration} and {Cardoso}, Jos{\'e} Vin{\'\i}cius de Miranda and {Hedges}, Christina and {Gully-Santiago}, Michael and {Saunders}, Nicholas and {Cody}, Ann Marie and {Barclay}, Thomas and {Hall}, Oliver and {Sagear}, Sheila and {Turtelboom}, Emma and {Zhang}, Johnny and {Tzanidakis}, Andy and {Mighell}, Ken and {Coughlin}, Jeff and {Bell}, Keaton and {Berta-Thompson}, Zach and {Williams}, Peter and {Dotson}, Jessie and {Barentsen}, Geert},
        title = "{Lightkurve: Kepler and TESS time series analysis in Python}",
 howpublished = {Astrophysics Source Code Library, record ascl:1812.013},
         year = 2018,
        month = dec,
          eid = {ascl:1812.013},
archivePrefix = {ascl},
       eprint = {1812.013},
       adsurl = {https://ui.adsabs.harvard.edu/abs/2018ascl.soft12013L}
}

@ARTICLE{Lanza2006,
       author = {{Lanza}, Antonino F.},
        title = "{Internal stellar rotation and orbital period modulation in close binary systems}",
      journal = {\mnras},
         year = 2006,
        month = jul,
       volume = {369},
       number = {4},
        pages = {1773-1779},
          doi = {10.1111/j.1365-2966.2006.10415.x},
       adsurl = {https://ui.adsabs.harvard.edu/abs/2006MNRAS.369.1773L}
}

@ARTICLE{Volschow2016,
       author = {{V{\"o}lschow}, M. and {Schleicher}, D.~R.~G. and {Perdelwitz}, V. and {Banerjee}, R.},
        title = "{Eclipsing time variations in close binary systems: Planetary hypothesis vs. Applegate mechanism}",
      journal = {\aap},
         year = 2016,
        month = mar,
       volume = {587},
          eid = {A34},
        pages = {A34},
          doi = {10.1051/0004-6361/201527333},
archivePrefix = {arXiv},
       eprint = {1512.01960},
 primaryClass = {astro-ph.SR},
       adsurl = {https://ui.adsabs.harvard.edu/abs/2016A&A...587A..34V}
}

@ARTICLE{Montgomery1999,
       author = {{Montgomery}, M.~H. and {O'Donoghue}, D.},
        title = "{A derivation of the errors for least squares fitting to time series data}",
      journal = {Delta Scuti Star Newsletter},
         year = 1999,
        month = jul,
       volume = {13},
        pages = {28},
       adsurl = {https://ui.adsabs.harvard.edu/abs/1999DSSN...13...28M}
}

@ARTICLE{Astropy2013,
       author = {{Astropy Collaboration} and {Robitaille}, Thomas P. and {Tollerud}, Erik J. and {Greenfield}, Perry and {Droettboom}, Michael and {Bray}, Erik and {Aldcroft}, Tom and {Davis}, Matt and {Ginsburg}, Adam and {Price-Whelan}, Adrian M. and {Kerzendorf}, Wolfgang E. and {Conley}, Alexander and {Crighton}, Neil and {Barbary}, Kyle and {Muna}, Demitri and {Ferguson}, Henry and {Grollier}, Fr{\'e}d{\'e}ric and {Parikh}, Madhura M. and {Nair}, Prasanth H. and {Unther}, Hans M. and {Deil}, Christoph and {Woillez}, Julien and {Conseil}, Simon and {Kramer}, Roban and {Turner}, James E.~H. and {Singer}, Leo and {Fox}, Ryan and {Weaver}, Benjamin A. and {Zabalza}, Victor and {Edwards}, Zachary I. and {Azalee Bostroem}, K. and {Burke}, D.~J. and {Casey}, Andrew R. and {Crawford}, Steven M. and {Dencheva}, Nadia and {Ely}, Justin and {Jenness}, Tim and {Labrie}, Kathleen and {Lim}, Pey Lian and {Pierfederici}, Francesco and {Pontzen}, Andrew and {Ptak}, Andy and {Refsdal}, Brian and {Servillat}, Mathieu and {Streicher}, Ole},
        title = "{Astropy: A community Python package for astronomy}",
      journal = {\aap},
         year = 2013,
        month = oct,
       volume = {558},
          eid = {A33},
        pages = {A33},
          doi = {10.1051/0004-6361/201322068},
archivePrefix = {arXiv},
       eprint = {1307.6212},
 primaryClass = {astro-ph.IM},
       adsurl = {https://ui.adsabs.harvard.edu/abs/2013A&A...558A..33A}
}

@ARTICLE{Rasio1995,
       author = {{Rasio}, Frederic A.},
        title = "{The Minimum Mass Ratio of W Ursae Majoris Binaries}",
      journal = {\apjl},
         year = 1995,
        month = may,
       volume = {444},
        pages = {L41},
          doi = {10.1086/187855},
archivePrefix = {arXiv},
       eprint = {astro-ph/9502028},
 primaryClass = {astro-ph},
       adsurl = {https://ui.adsabs.harvard.edu/abs/1995ApJ...444L..41R}
}

@article{Varma2006,
  author = {Varma, Sudhir and Simon, Richard},
  title = {Bias in error estimation when using cross-validation for model selection},
  journal = {BMC Bioinformatics},
  volume = {7},
  number = {1},
  pages = {91},
  year = {2006},
  issn = {1471-2105},
  doi = {10.1186/1471-2105-7-91},
  url = {https://doi.org/10.1186/1471-2105-7-91}
}

@article{Ojala2010,
author = {Ojala, Markus and Garriga, Gemma C.},
title = {Permutation Tests for Studying Classifier Performance},
year = {2010},
issue_date = {3/1/2010},
publisher = {JMLR.org},
volume = {11},
issn = {1532-4435},
journal = {J. Mach. Learn. Res.},
month = aug,
pages = {1833--1863},
numpages = {31},
url = {https://jmlr.org/papers/v11/ojala10a.html}
}

@ARTICLE{Tokovinin2006,
       author = {{Tokovinin}, A. and {Thomas}, S. and {Sterzik}, M. and {Udry}, S.},
        title = "{Tertiary companions to close spectroscopic binaries}",
      journal = {\aap},
         year = 2006,
        month = may,
       volume = {450},
       number = {2},
        pages = {681-693},
          doi = {10.1051/0004-6361:20054427},
archivePrefix = {arXiv},
       eprint = {astro-ph/0601518},
 primaryClass = {astro-ph},
       adsurl = {https://ui.adsabs.harvard.edu/abs/2006A&A...450..681T}
}

@ARTICLE{Rucinski1992,
       author = {{Rucinski}, S.~M.},
        title = "{Can Full Convection Explain the Observed Short-Period Limit of the W UMa-Type Binaries?}",
      journal = {\aj},
         year = 1992,
        month = mar,
       volume = {103},
        pages = {960},
          doi = {10.1086/116118},
       adsurl = {https://ui.adsabs.harvard.edu/abs/1992AJ....103..960R}
}

@ARTICLE{Molnar2017,
       author = {{Molnar}, Lawrence A. and {Van Noord}, Daniel M. and {Kinemuchi}, Karen and {Smolinski}, Jason P. and {Alexander}, Cara E. and {Cook}, Evan M. and {Jang}, Byoungchan and {Kobulnicky}, Henry A. and {Spedden}, Christopher J. and {Steenwyk}, Steven D.},
        title = "{Prediction of a Red Nova Outburst in KIC 9832227}",
      journal = {\apj},
         year = 2017,
        month = may,
       volume = {840},
       number = {1},
          eid = {1},
        pages = {1},
          doi = {10.3847/1538-4357/aa6ba7},
archivePrefix = {arXiv},
       eprint = {1704.05502},
 primaryClass = {astro-ph.SR},
       adsurl = {https://ui.adsabs.harvard.edu/abs/2017ApJ...840....1M}
}

@BOOK{Kreiner2001,
       author = {{Kreiner}, Jerzy M. and {Kim}, Chun-Hwey and {Nha}, Il-Seong},
        title = "{An Atlas of O-C Diagrams of Eclipsing Binary Stars}",
         year = 2001,
    publisher = {Wydawnictwo Naukowe Akademii Pedagogicznej},
      address = {Krak{\'o}w},
       adsurl = {https://ui.adsabs.harvard.edu/abs/2001aocd.book.....K}
}

@ARTICLE{Udalski1993,
       author = {{Udalski}, A. and {Szymanski}, M. and {Kaluzny}, J. and {Kubiak}, M. and {Krzeminski}, W. and {Mateo}, M. and {Preston}, G.~W. and {Paczynski}, B.},
        title = "{The Optical Gravitational Lensing Experiment. Discovery of the First Candidate Microlensing Event in the Direction of the Galactic Bulge}",
      journal = {\actaa},
         year = 1993,
        month = jul,
       volume = {43},
        pages = {289-294},
       adsurl = {https://ui.adsabs.harvard.edu/abs/1993AcA....43..289U}
}

@ARTICLE{Pojmanski2002,
       author = {{Pojmanski}, G.},
        title = "{The All Sky Automated Survey. Catalog of Variable Stars.  I. 0 h - 6 hQuarter of the Southern Hemisphere}",
      journal = {\actaa},
         year = 2002,
        month = dec,
       volume = {52},
        pages = {397-427},
          doi = {10.48550/arXiv.astro-ph/0210283},
archivePrefix = {arXiv},
       eprint = {astro-ph/0210283},
 primaryClass = {astro-ph},
       adsurl = {https://ui.adsabs.harvard.edu/abs/2002AcA....52..397P}
}

@ARTICLE{Pribulla2006,
       author = {{Pribulla}, Theodor and {Rucinski}, Slavek M.},
        title = "{Contact Binaries with Additional Components. I. The Extant Data}",
      journal = {\aj},
         year = 2006,
        month = jun,
       volume = {131},
       number = {6},
        pages = {2986-3007},
          doi = {10.1086/503871},
archivePrefix = {arXiv},
       eprint = {astro-ph/0601610},
 primaryClass = {astro-ph},
       adsurl = {https://ui.adsabs.harvard.edu/abs/2006AJ....131.2986P}
}

@ARTICLE{Rucinski2006,
       author = {{Rucinski}, Slavek M.},
        title = "{Luminosity function of contact binaries based on the All Sky Automated Survey (ASAS)}",
      journal = {\mnras},
         year = 2006,
        month = may,
       volume = {368},
       number = {3},
        pages = {1319-1322},
          doi = {10.1111/j.1365-2966.2006.10207.x},
archivePrefix = {arXiv},
       eprint = {astro-ph/0602045},
 primaryClass = {astro-ph},
       adsurl = {https://ui.adsabs.harvard.edu/abs/2006MNRAS.368.1319R}
}

@ARTICLE{Rucinski1997,
       author = {{Rucinski}, S.~M. and {Duerbeck}, H.~W.},
        title = "{Absolute Magnitude Calibration for the W UMa-Type Systems Based on HIPPARCOS Data}",
      journal = {\pasp},
         year = 1997,
        month = dec,
       volume = {109},
        pages = {1340-1350},
          doi = {10.1086/134014},
archivePrefix = {arXiv},
       eprint = {astro-ph/9710214},
 primaryClass = {astro-ph},
       adsurl = {https://ui.adsabs.harvard.edu/abs/1997PASP..109.1340R}
}

@ARTICLE{Chen2018,
       author = {{Chen}, Xiaodian and {Deng}, Licai and {de Grijs}, Richard and {Wang}, Shu and {Feng}, Yuting},
        title = "{Optical-Mid-infrared Period-Luminosity Relations for W UMa-type Contact Binaries Based on Gaia DR 1: 8\% Distance Accuracy}",
      journal = {\apj},
         year = 2018,
        month = jun,
       volume = {859},
       number = {2},
          eid = {140},
        pages = {140},
          doi = {10.3847/1538-4357/aabe83},
archivePrefix = {arXiv},
       eprint = {1804.04801},
 primaryClass = {astro-ph.GA},
       adsurl = {https://ui.adsabs.harvard.edu/abs/2018ApJ...859..140C}
}

@ARTICLE{Eggleton2006,
       author = {{Eggleton}, Peter P. and {Kisseleva-Eggleton}, Ludmila},
        title = "{A Mechanism for Producing Short-Period Binaries}",
      journal = {\apss},
         year = 2006,
        month = aug,
       volume = {304},
       number = {1-4},
        pages = {75-79},
          doi = {10.1007/s10509-006-9078-z},
       adsurl = {https://ui.adsabs.harvard.edu/abs/2006Ap&SS.304...75E}
}

@ARTICLE{Stepien2006,
       author = {{Stepien}, K.},
        title = "{The Low-Mass Limit for Total Mass of W UMa-type Binaries}",
      journal = {\actaa},
         year = 2006,
        month = dec,
       volume = {56},
        pages = {347-364},
          doi = {10.48550/arXiv.astro-ph/0701529},
archivePrefix = {arXiv},
       eprint = {astro-ph/0701529},
 primaryClass = {astro-ph},
       adsurl = {https://ui.adsabs.harvard.edu/abs/2006AcA....56..347S}
}

@ARTICLE{Fabrycky2007,
       author = {{Fabrycky}, Daniel and {Tremaine}, Scott},
        title = "{Shrinking Binary and Planetary Orbits by Kozai Cycles with Tidal Friction}",
      journal = {\apj},
         year = 2007,
        month = nov,
       volume = {669},
       number = {2},
        pages = {1298-1315},
          doi = {10.1086/521702},
archivePrefix = {arXiv},
       eprint = {0705.4285},
 primaryClass = {astro-ph},
       adsurl = {https://ui.adsabs.harvard.edu/abs/2007ApJ...669.1298F}
}

@ARTICLE{Tylenda2011,
       author = {{Tylenda}, R. and {Hajduk}, M. and {Kami{\'n}ski}, T. and {Udalski}, A. and {Soszy{\'n}ski}, I. and {Szyma{\'n}ski}, M.~K. and {Kubiak}, M. and {Pietrzy{\'n}ski}, G. and {Poleski}, R. and {Wyrzykowski}, {\L}. and {Ulaczyk}, K.},
        title = "{V1309 Scorpii: merger of a contact binary}",
      journal = {\aap},
         year = 2011,
        month = apr,
       volume = {528},
          eid = {A114},
        pages = {A114},
          doi = {10.1051/0004-6361/201016221},
archivePrefix = {arXiv},
       eprint = {1012.0163},
 primaryClass = {astro-ph.SR},
       adsurl = {https://ui.adsabs.harvard.edu/abs/2011A&A...528A.114T}
}

@ARTICLE{Lucy1976,
       author = {{Lucy}, L.~B.},
        title = "{W Ursae Majoris systems with marginal contact.}",
      journal = {\apj},
         year = 1976,
        month = apr,
       volume = {205},
        pages = {208-216},
          doi = {10.1086/154265},
       adsurl = {https://ui.adsabs.harvard.edu/abs/1976ApJ...205..208L}
}

@ARTICLE{Flannery1976,
       author = {{Flannery}, Brian P.},
        title = "{A Cyclic Thermal Instability in Contact Binary Stars}",
      journal = {\apj},
         year = 1976,
        month = apr,
       volume = {205},
        pages = {217-225},
          doi = {10.1086/154266},
       adsurl = {https://ui.adsabs.harvard.edu/abs/1976ApJ...205..217F}
}

@ARTICLE{Liu2018,
       author = {{Liu}, L. and {Qian}, S.-B. and {Xiong}, X.},
        title = "{A new mechanism of long-term period variations for W UMa-type contact binaries}",
      journal = {\mnras},
         year = 2018,
        month = mar,
       volume = {474},
       number = {4},
        pages = {5199-5205},
          doi = {10.1093/mnras/stx3138},
archivePrefix = {arXiv},
       eprint = {1712.04358},
 primaryClass = {astro-ph.SR},
       adsurl = {https://ui.adsabs.harvard.edu/abs/2018MNRAS.474.5199L}
}

@ARTICLE{Socia2018,
       author = {{Socia}, Quentin J. and {Welsh}, William F. and {Short}, Donald R. and {Orosz}, Jerome A. and {Angione}, Ronald J. and {Windmiller}, Gur and {Caldwell}, Douglas A. and {Batalha}, Natalie M.},
        title = "{KIC 9832227: Using Vulcan Data to Negate the 2022 Red Nova Merger Prediction}",
      journal = {\apjl},
         year = 2018,
        month = sep,
       volume = {864},
       number = {2},
          eid = {L32},
        pages = {L32},
          doi = {10.3847/2041-8213/aadc0d},
archivePrefix = {arXiv},
       eprint = {1809.02771},
 primaryClass = {astro-ph.SR},
       adsurl = {https://ui.adsabs.harvard.edu/abs/2018ApJ...864L..32S}
}

@ARTICLE{Paschke2006,
       author = {{Paschke}, A. and {Brat}, L.},
        title = "{O-C Gateway, a Collection of Minima Timings}",
      journal = {Open European Journal on Variable Stars},
         year = 2006,
        month = feb,
       volume = {23},
        pages = {13},
       adsurl = {https://ui.adsabs.harvard.edu/abs/2006OEJV...23...13P}
}

@ARTICLE{Kreiner2004,
       author = {{Kreiner}, J.~M.},
        title = "{Up-to-Date Linear Elements of Eclipsing Binaries}",
      journal = {\actaa},
         year = 2004,
        month = jun,
       volume = {54},
        pages = {207-210},
       adsurl = {https://ui.adsabs.harvard.edu/abs/2004AcA....54..207K}
}

@ARTICLE{Prsa2011,
       author = {{Pr{\v{s}}a}, Andrej and {Batalha}, Natalie and {Slawson}, Robert W. and {Doyle}, Laurance R. and {Welsh}, William F. and {Orosz}, Jerome A. and {Seager}, Sara and {Rucker}, Michael and {Mjaseth}, Kimberly and {Engle}, Scott G. and {Conroy}, Kyle and {Jenkins}, Jon and {Caldwell}, Douglas and {Koch}, David and {Borucki}, William},
        title = "{Kepler Eclipsing Binary Stars. I. Catalog and Principal Characterization of 1879 Eclipsing Binaries in the First Data Release}",
      journal = {\aj},
         year = 2011,
        month = mar,
       volume = {141},
       number = {3},
          eid = {83},
        pages = {83},
          doi = {10.1088/0004-6256/141/3/83},
archivePrefix = {arXiv},
       eprint = {1006.2815},
 primaryClass = {astro-ph.SR},
       adsurl = {https://ui.adsabs.harvard.edu/abs/2011AJ....141...83P}
}

@ARTICLE{Kirk2016,
       author = {{Kirk}, Brian and {Conroy}, Kyle and {Pr{\v{s}}a}, Andrej and {Abdul-Masih}, Michael and {Kochoska}, Angela and {Matijevi{\v{c}}}, Gal and {Hambleton}, Kelly and {Barclay}, Thomas and {Bloemen}, Steven and {Boyajian}, Tabetha and {Doyle}, Laurance R. and {Fulton}, B.~J. and {Hoekstra}, Abe Johannes and {Jek}, Kian and {Kane}, Stephen R. and {Kostov}, Veselin and {Latham}, David and {Mazeh}, Tsevi and {Orosz}, Jerome A. and {Pepper}, Joshua and {Quarles}, Billy and {Ragozzine}, Darin and {Shporer}, Avi and {Southworth}, John and {Stassun}, Keivan and {Thompson}, Susan E. and {Welsh}, William F. and {Agol}, Eric and {Derekas}, Aliz and {Devor}, Jonathan and {Fischer}, Debra and {Green}, Gregory and {Gropp}, Jeff and {Jacobs}, Tom and {Johnston}, Cole and {LaCourse}, Daryll Matthew and {Saetre}, Kristian and {Schwengeler}, Hans and {Toczyski}, Jacek and {Werner}, Griffin and {Garrett}, Matthew and {Gore}, Joanna and {Martinez}, Arturo O. and {Spitzer}, Isaac and {Stevick}, Justin and {Thomadis}, Pantelis C. and {Vrijmoet}, Eliot Halley and {Yenawine}, Mitchell and {Batalha}, Natalie and {Borucki}, William},
        title = "{Kepler Eclipsing Binary Stars. VII. The Catalog of Eclipsing Binaries Found in the Entire Kepler Data Set}",
      journal = {\aj},
         year = 2016,
        month = mar,
       volume = {151},
       number = {3},
          eid = {68},
        pages = {68},
          doi = {10.3847/0004-6256/151/3/68},
archivePrefix = {arXiv},
       eprint = {1512.08830},
 primaryClass = {astro-ph.SR},
       adsurl = {https://ui.adsabs.harvard.edu/abs/2016AJ....151...68K}
}

@ARTICLE{Borkovits2016,
       author = {{Borkovits}, T. and {Hajdu}, T. and {Sztakovics}, J. and {Rappaport}, S. and {Levine}, A. and {B{\'\i}r{\'o}}, I.~B. and {Klagyivik}, P.},
        title = "{A comprehensive study of the Kepler triples via eclipse timing}",
      journal = {\mnras},
         year = 2016,
        month = feb,
       volume = {455},
       number = {4},
        pages = {4136-4165},
          doi = {10.1093/mnras/stv2530},
archivePrefix = {arXiv},
       eprint = {1510.08272},
 primaryClass = {astro-ph.SR},
       adsurl = {https://ui.adsabs.harvard.edu/abs/2016MNRAS.455.4136B}
}

@ARTICLE{Conroy2014,
       author = {{Conroy}, Kyle E. and {Pr{\v{s}}a}, Andrej and {Stassun}, Keivan G. and {Orosz}, Jerome A. and {Fabrycky}, Daniel C. and {Welsh}, William F.},
        title = "{Kepler Eclipsing Binary Stars. IV. Precise Eclipse Times for Close Binaries and Identification of Candidate Three-body Systems}",
      journal = {\aj},
         year = 2014,
        month = feb,
       volume = {147},
       number = {2},
          eid = {45},
        pages = {45},
          doi = {10.1088/0004-6256/147/2/45},
archivePrefix = {arXiv},
       eprint = {1306.0512},
 primaryClass = {astro-ph.SR},
       adsurl = {https://ui.adsabs.harvard.edu/abs/2014AJ....147...45C}
}

@ARTICLE{Akaike1974,
       author = {{Akaike}, H.},
        title = "{A New Look at the Statistical Model Identification}",
      journal = {IEEE Transactions on Automatic Control},
         year = 1974,
        month = jan,
       volume = {19},
        pages = {716-723},
          doi = {10.1109/TAC.1974.1100705},
       adsurl = {https://ui.adsabs.harvard.edu/abs/1974ITAC...19..716A}
}

@article{Hurvich1989,
    author = {Hurvich, CLIFFORD M. and Tsai, CHIH-LING},
    title = {Regression and time series model selection in small samples},
    journal = {Biometrika},
    volume = {76},
    number = {2},
    pages = {297-307},
    year = {1989},
    month = {06},
    issn = {0006-3444},
    doi = {10.1093/biomet/76.2.297},
    url = {https://doi.org/10.1093/biomet/76.2.297},
}

@article{Schwarz1978,
 ISSN = {00905364, 21688966},
 URL = {http://www.jstor.org/stable/2958889},
 author = {Gideon Schwarz},
 journal = {The Annals of Statistics},
 number = {2},
 pages = {461--464},
 publisher = {Institute of Mathematical Statistics},
 title = {Estimating the Dimension of a Model},
 urldate = {2026-10-17},
 volume = {6},
 doi = {10.1214/aos/1176344136},
 year = {1978}
}

@BOOK{Espenak2006,
       author = {{Espenak}, Fred and {Meeus}, Jean},
        title = "{Five millennium canon of solar eclipses : -1999 to +3000 (2000 BCE to 3000 CE)}",
         year = 2006,
    publisher = {NASA Goddard Space Flight Center},
      address = {Greenbelt, MD},
       series = {NASA Technical Publication},
       number = {TP-2006-214141},
       adsurl = {https://ui.adsabs.harvard.edu/abs/2006fmcs.book.....E}
}

@ARTICLE{Kass1995,
       author = {{Kass}, Robert E. and {Raftery}, Adrian E.},
        title = "{Bayes Factors}",
      journal = {Journal of the American Statistical Association},
         year = 1995,
       volume = {90},
       number = {430},
        pages = {773-795},
          doi = {10.1080/01621459.1995.10476572}
}

\appendix
\crefalias{section}{appendix}
\section{Sensitivity of the secular classification}
\label{sec:apptab}

\Cref{tab:sens} gives the sensitivity of the secular classification to the bin width and the two thresholds (\Cref{sec:reliability}).

\begin{table}
\centering
\caption{Sensitivity of the secular classification to the bin width of the normal points, the threshold on the Akaike weight $w_\mathrm{quad}$ and the significance threshold $|c_2|/\sigma_{c_2}$. The adopted combination is in bold. The last column gives the percentage of systems whose class differs from the adopted one.}
\label{tab:sens}
\begin{tabular}{@{}rrrrrrr@{}}
\toprule
Bin (d) & $w_\mathrm{quad}$ & $|c_2|/\sigma_{c_2}$ & Inc. & Dec. & None & Changed (\%) \\
\midrule
10 & 0.50 & 2 & 150 & 120 & 36 & 16 \\
10 & 0.50 & 3 & 136 & 105 & 65 & 7 \\
10 & 0.50 & 4 & 124 & 98 & 84 & 5 \\
10 & 0.90 & 2 & 141 & 109 & 56 & 9 \\
10 & 0.90 & 3 & 136 & 105 & 65 & 7 \\
10 & 0.90 & 4 & 124 & 98 & 84 & 5 \\
10 & 0.95 & 2 & 137 & 109 & 60 & 8 \\
10 & 0.95 & 3 & 136 & 105 & 65 & 7 \\
10 & 0.95 & 4 & 124 & 98 & 84 & 5 \\
30 & 0.50 & 2 & 146 & 113 & 47 & 11 \\
30 & 0.50 & 3 & 125 & 99 & 82 & 0 \\
30 & 0.50 & 4 & 113 & 84 & 109 & 9 \\
30 & 0.90 & 2 & 130 & 107 & 69 & 4 \\
\textbf{30} & \textbf{0.90} & \textbf{3} & \textbf{125} & \textbf{99} & \textbf{82} & \textbf{0} \\
30 & 0.90 & 4 & 113 & 84 & 109 & 9 \\
30 & 0.95 & 2 & 128 & 101 & 77 & 2 \\
30 & 0.95 & 3 & 125 & 99 & 82 & 0 \\
30 & 0.95 & 4 & 113 & 84 & 109 & 9 \\
60 & 0.50 & 2 & 138 & 113 & 55 & 9 \\
60 & 0.50 & 3 & 121 & 91 & 94 & 7 \\
60 & 0.50 & 4 & 108 & 80 & 118 & 12 \\
60 & 0.90 & 2 & 128 & 103 & 75 & 6 \\
60 & 0.90 & 3 & 121 & 91 & 94 & 7 \\
60 & 0.90 & 4 & 108 & 80 & 118 & 12 \\
60 & 0.95 & 2 & 123 & 95 & 88 & 5 \\
60 & 0.95 & 3 & 121 & 91 & 94 & 7 \\
60 & 0.95 & 4 & 108 & 80 & 118 & 12 \\
\bottomrule
\end{tabular}
\end{table}

\section{Physical parameters}
\label{sec:appparams}

\Cref{tab:params} summarises the physical parameters of the sample used in \Cref{sec:stats}.

\begin{table}
\centering
\caption{Physical parameters of the systems of the \OC\ catalogue, grouped by the property they describe. $N$ is the number of systems with a value.}
\label{tab:params}
\begin{tabular}{@{}llrrrr@{}}
\toprule
Parameter & Unit & $N$ & Min & Median & Max \\
\midrule
\multicolumn{6}{@{}l}{\textit{Orbit}}\\
\quad $P$ & d & 306 & $0.22$ & $0.38$ & $1.09$ \\
\quad $i$ & deg & 306 & $19.58$ & $79.24$ & $90.00$ \\
\multicolumn{6}{@{}l}{\textit{Contact configuration}}\\
\quad $q$ &  & 306 & $0.044$ & $0.37$ & $0.98$ \\
\quad $f$ &  & 306 & $0.00$ & $0.22$ & $1.00$ \\
\multicolumn{6}{@{}l}{\textit{Temperatures}}\\
\quad $T_1$ & K & 306 & $3908$ & $5978$ & $9070$ \\
\quad $T_2$ & K & 306 & $4011$ & $5991$ & $8703$ \\
\quad $|T_1-T_2|$ & K & 306 & $0.00$ & $205$ & $3083$ \\
\quad $T_2/T_1$ &  & 306 & $0.65$ & $1.01$ & $1.13$ \\
\multicolumn{6}{@{}l}{\textit{Masses}}\\
\quad $M_1$ & M$_\odot$ & 217 & $0.65$ & $1.25$ & $2.92$ \\
\quad $M_2$ & M$_\odot$ & 216 & $0.098$ & $0.43$ & $1.89$ \\
\quad $M_1+M_2$ & M$_\odot$ & 216 & $0.87$ & $1.70$ & $4.24$ \\
\multicolumn{6}{@{}l}{\textit{Radii}}\\
\quad $R_1$ & R$_\odot$ & 196 & $0.68$ & $1.33$ & $2.69$ \\
\quad $R_2$ & R$_\odot$ & 196 & $0.41$ & $0.81$ & $2.20$ \\
\multicolumn{6}{@{}l}{\textit{Luminosities}}\\
\quad $L_1$ & L$_\odot$ & 197 & $0.14$ & $2.11$ & $40.00$ \\
\quad $L_2$ & L$_\odot$ & 197 & $0.085$ & $0.75$ & $11.27$ \\
\multicolumn{6}{@{}l}{\textit{Distance and metallicity}}\\
\quad distance & kpc & 271 & $0.013$ & $0.24$ & $8.11$ \\
\quad {[Fe/H]} & dex & 63 & $-1.29$ & $-0.065$ & $0.45$ \\
\bottomrule
\end{tabular}
\par\smallskip
\parbox{\columnwidth}{\footnotesize Categorical parameters:
A/W subtype: W 162, A 144; spots in the solution: yes 156, no 150; mass ratio: photometric 169, spectroscopic 137; eclipse type: partial 169, total 137
}
\end{table}

\section{Predictive models}
\label{sec:appml}

This appendix describes the models summarised in \Cref{sec:robust}. We trained decision trees and random forests with \texttt{scikit-learn} \citep{Pedregosa2011} on the parameters available for all systems for five targets. Two of them are yes-or-no questions, the direction of the change and the presence of a cyclic signal, and were treated as classifications. The other three are continuous quantities, $\log|\dPdt|$, $P_\mathrm{cyc}$ and $\log A_\mathrm{cyc}$, and were treated as regressions. The two kinds of models need different scores. A classification is scored by the balanced accuracy, the mean of the fractions of correctly classified systems in the two classes, which is 0.5 for guessing and 1 for a perfect model. A regression is scored by the coefficient of determination $R^2$, the fraction of the variance of the target that the model explains, which is 0 for a model that always predicts the mean and 1 for a perfect model. Missing values were replaced by the median, and the classes were weighted inversely to their frequency. The depth, the minimum leaf size, the split criterion and the pruning parameter were tuned by a grid search with five-fold cross-validation. Because tuning on a small sample can itself overfit, the performance was estimated with nested cross-validation \citep{Varma2006}, in which the whole tuning is repeated inside each of five outer folds and the score is measured on the outer fold that the tuning never saw. We compare the score with a dummy model that ignores the parameters, with a logistic regression for the classifications, and with the same tree trained only on the coverage, here the baseline and the numbers of ground- and space-based timings. The significance was assessed with a permutation test with 5000 random permutations of the target \citep{Ojala2010}.

The results are given in \Cref{tab:ml}. For the direction, the tuned tree reaches a balanced accuracy of $0.53\pm0.04$ against 0.49 for the dummy model, the random forest 0.53 and the logistic regression 0.55. The permutation test of the tuned tree, which uses a single cross-validation with the tuned settings and gives a score of 0.54, yields $p=0.118$. Neither model comes close to a useful accuracy, so the direction cannot be predicted for an individual system, although $f$ differs between the two groups. For the presence of a cyclic signal, the tree reaches 0.52, whereas the tree trained on the coverage alone reaches 0.77. The permutation test of the tree gives $p=0.005$ for its non-nested score of 0.58, but the nested score shows that this advantage does not survive an independent test. The amount of data thus predicts the detection of a cycle far better than the physical parameters do. Among the regressions, the size of the period change has a cross-validated $R^2$ of 0.14 with the forest, so the correlations of \Cref{sec:res_size} explain only a small part of the variance of the individual rates, and a tree trained on the coverage alone reaches a similar value, 0.11. The cyclic period is predicted with $R^2=0.74$ from the coverage alone but only 0.08 from the physical parameters, and the semi-amplitude is not predictable at all ($R^2=-0.04$).

\begin{figure*}
\centering
\includegraphics[width=\textwidth]{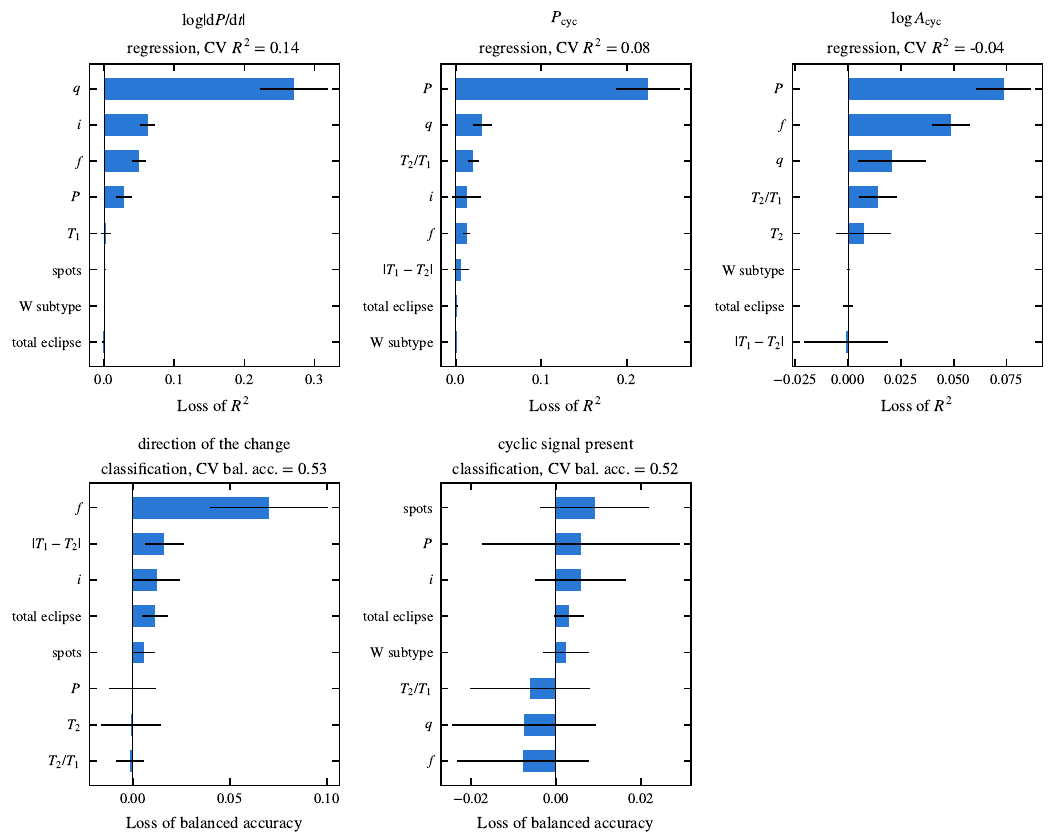}
\caption{Permutation importance of the parameters in random forests, computed on the held-out folds of a five-fold cross-validation, for the three regressions (top) and the two classifications (bottom). The importance is the loss of $R^2$ for the regressions and the loss of balanced accuracy for the classifications when the values of one parameter are shuffled. The bars show the mean and standard error over the folds, the cross-validated score of each forest is given above its panel, and the eight most important parameters are shown.}
\label{fig:importance}
\end{figure*}

\Cref{fig:importance} shows which parameters the forests use. We computed the permutation importance, the loss of score when the values of one parameter are shuffled. To measure predictive value rather than memorisation, the importance was computed on a held-out fold. The forest was trained on four fifths of the systems and the importance measured on the remaining fifth, which the forest had not seen, and the result was averaged over the five possible choices of the held-out fifth. For the size of the change, $q$ is by far the most important parameter, with an importance of 0.271, in agreement with the correlations. For the direction, $f$ is the most important parameter, with $0.070\pm0.030$, followed by $|T_1-T_2|$. For the cyclic period, the orbital period dominates with 0.225, but the forest explains only $R^2=0.08$ of the variance. For the presence of a cycle, all importances are consistent with zero, and for the amplitude, whose forest has $R^2\approx0$, the orbital period and the fill-out factor rank highest.

\begin{table*}
\centering
\caption{Cross-validated performance of the models. Classifications are scored with the balanced accuracy, regressions with $R^2$. Tree: tuned decision tree, mean and standard deviation over the outer folds of the nested cross-validation. Coverage only: the same tree trained on the baseline and the numbers of timings. $p_\mathrm{perm}$: $p$-value of a permutation test of the tuned tree with a single, non-nested cross-validation.}
\label{tab:ml}
\begin{tabular}{@{}llrrrrrrr@{}}
\toprule
Target & Score & $N$ & Tree & Random forest & Logistic & Dummy & Coverage only & $p_\mathrm{perm}$ \\
\midrule
Direction (inc.\ vs dec.) & bal.\ acc. & 224 & $0.53\pm0.04$ & $0.53$ & 0.55 & $0.49$ & $0.52$ & 0.118 \\
Cyclic signal vs none & bal.\ acc. & 306 & $0.52\pm0.03$ & $0.52$ & 0.58 & $0.49$ & $0.77$ & 0.005 \\
$\log|\dPdt|$ & $R^2$ & 224 & $0.05\pm0.18$ & $0.14$ & -- & $-0.01$ & $0.11$ & $2\times10^{-4}$ \\
$P_\mathrm{cyc}$ & $R^2$ & 138 & $-0.05\pm0.23$ & $0.08$ & -- & $-0.02$ & $0.74$ & 0.015 \\
$\log A_\mathrm{cyc}$ & $R^2$ & 138 & $-0.02\pm0.03$ & $-0.04$ & -- & $-0.02$ & $0.02$ & 0.161 \\
\bottomrule
\end{tabular}
\end{table*}

\section{Catalogues}
\label{sec:supp}

The full data behind this paper are provided as three machine-readable tables in the online supplementary material, and example rows of each are shown here. \Cref{tab:timings} describes the timing table, which contains every ground- and space-based time of minimum used in the \OC\ diagrams, 227\,231 rows in total. For each timing it gives the system, the time of minimum in BJD$_\mathrm{TDB}$, its uncertainty, which is the published or default uncertainty of \Cref{sec:litminima} for ground-based timings and the formal template-fit uncertainty of \Cref{sec:tfit} for space-based minima, in both cases before the rescaling of \Cref{sec:errors}, the period and reference epoch of the adopted linear ephemeris, the epoch, the minimum type, the \OC\ value and the source. The source is the mission, \tess\ or \ktwo, for space-based minima and the observing technique for ground-based timings, coded as vis (visual), pg (photographic), pe (photoelectric), ccd (CCD) and unk (unspecified). The example rows are the first three timings of AB~And, three of its 711 \tess\ minima and its last two timings, which happen to be ground-based CCD timings obtained after the last \tess\ sector. The \OC\ values of a system follow directly from the time of minimum, the period, the reference epoch and the epoch.

\begin{table*}
\centering
\caption{Example rows of the table of times of minimum. The full table with all 227\,231 timings of the 306 systems is available online. Times are BJD$_\mathrm{TDB}-2400000$, and $\sigma$, $P$ and \OC\ are in days.}
\label{tab:timings}
\begin{tabular}{@{}lrrrrrlrl@{}}
\toprule
System & $T_\mathrm{min}$ & $\sigma$ & $P$ & $T_0$ & $E$ & Type & \OC & Source \\
\midrule
AB~And & 24760.36027 & 0.00752 & 0.3318911 & 60665.56314 & $-108184.0$ & primary & $+0.10247$ & pg \\
AB~And & 25276.44476 & 0.00752 & 0.3318911 & 60665.56314 & $-106629.0$ & primary & $+0.09632$ & pg \\
AB~And & 25497.48087 & 0.00752 & 0.3318911 & 60665.56314 & $-105963.0$ & primary & $+0.09297$ & pg \\
\multicolumn{9}{c}{$\cdots$}\\
AB~And & 58738.76801 & 0.00008 & 0.3318911 & 60665.56314 & $-5805.5$ & secondary & $-0.00143$ & TESS \\
AB~And & 58738.93359 & 0.00012 & 0.3318911 & 60665.56314 & $-5805.0$ & primary & $-0.00179$ & TESS \\
AB~And & 58739.09919 & 0.00013 & 0.3318911 & 60665.56314 & $-5804.5$ & secondary & $-0.00214$ & TESS \\
\multicolumn{9}{c}{$\cdots$}\\
AB~And & 60661.75037 & 0.00040 & 0.3318911 & 60665.56314 & $-11.5$ & secondary & $+0.00397$ & ccd \\
AB~And & 60665.55827 & 0.00010 & 0.3318911 & 60665.56314 & $0.0$ & primary & $-0.00487$ & ccd \\
\multicolumn{9}{c}{$\cdots$}\\
\bottomrule
\end{tabular}
\end{table*}

The second table, illustrated in \Cref{tab:systems}, lists for every system the orbital period of the final ephemeris, the mass ratio, the fill-out factor and the temperature of the primary from WUMaCat, the baseline of its \OC\ diagram, the secular rate with its uncertainty and classification, the number of accepted cyclic signals, and the period and semi-amplitude of the dominant signal, which is the signal found first. Systems with more than one signal, 15 with two and 5 with three, have one row per signal in the third table (\Cref{tab:cyclic}), which lists every accepted cyclic signal with its rank, period, semi-amplitude and its uncertainty, FAP, $\Delta$BIC, amplitude significance and number of cycles within the baseline. The three online tables have the same columns as \Cref{tab:timings,tab:systems,tab:cyclic}.

\begin{table*}
\centering
\caption{Example rows of the table of systems. The full table with all 306 systems is available online. $T_1$ is in K, the baseline in yr, \dPdt\ and $\sigma$ in \dyr, $P_\mathrm{cyc}$ in yr and $A_\mathrm{cyc}$ in d. $N_\mathrm{cyc}$ is the number of accepted cyclic signals, and $P_\mathrm{cyc}$ and $A_\mathrm{cyc}$ belong to the dominant one; all signals are listed in the table of cyclic signals (\Cref{tab:cyclic}).}
\label{tab:systems}
\begin{tabular}{@{}lrrrrrrrlrrr@{}}
\toprule
System & $P$ (d) & $q$ & $f$ & $T_1$ & Baseline & \dPdt & $\sigma$ & Class & $N_\mathrm{cyc}$ & $P_\mathrm{cyc}$ & $A_\mathrm{cyc}$ \\
\midrule
44~Boo & 0.267817 & 0.559 & 0.00 & 5300 & 108 & $1.9\times10^{-7}$ & $4.3\times10^{-9}$ & increasing & 2 & 67.3 & 0.0365 \\
AA~UMa & 0.468128 & 0.551 & 0.14 & 5920 & 71 & $9.6\times10^{-8}$ & $4.7\times10^{-9}$ & increasing & 0 & -- & -- \\
AB~And & 0.331891 & 0.560 & 0.25 & 5020 & 98 & $1.6\times10^{-8}$ & $2.0\times10^{-9}$ & increasing & 2 & 70.2 & 0.0184 \\
AC~Boo & 0.352443 & 0.299 & 0.05 & 6241 & 73 & $4.9\times10^{-7}$ & $6.0\times10^{-9}$ & increasing & 1 & 50.2 & 0.0129 \\
AD~Cnc & 0.282737 & 0.770 & 0.09 & 4794 & 25 & $-2.7\times10^{-8}$ & $1.4\times10^{-8}$ & none & 0 & -- & -- \\
\multicolumn{12}{c}{$\cdots$}\\
\bottomrule
\end{tabular}
\end{table*}

\begin{table*}
\centering
\caption{Example rows of the table of cyclic signals, with one row per accepted signal. The full table with all 163 signals of the 138 systems is available online. Rank 1 is the dominant signal. $P_\mathrm{cyc}$ is in yr, and $A_\mathrm{cyc}$ and its uncertainty $\sigma_A$ are in d.}
\label{tab:cyclic}
\begin{tabular}{@{}lrrrrrrrr@{}}
\toprule
System & Rank & $P_\mathrm{cyc}$ & $A_\mathrm{cyc}$ & $\sigma_A$ & FAP & $\Delta$BIC & $A/\sigma_A$ & Cycles \\
\midrule
44~Boo & 1 & 67.3 & 0.0365 & 0.0029 & $7.6\times10^{-61}$ & 155.1 & 12.8 & 1.60 \\
44~Boo & 2 & 35.9 & 0.0178 & 0.0028 & $5.7\times10^{-43}$ & 28.9 & 6.3 & 3.00 \\
AB~And & 1 & 70.2 & 0.0184 & 0.0011 & $5.5\times10^{-101}$ & 280.4 & 17.1 & 1.40 \\
AB~And & 2 & 41.0 & 0.0073 & 0.0010 & $1.3\times10^{-37}$ & 39.5 & 7.2 & 2.40 \\
AC~Boo & 1 & 50.2 & 0.0129 & 0.0014 & $4.7\times10^{-24}$ & 74.9 & 9.2 & 1.45 \\
AK~Her & 1 & 69.7 & 0.0067 & 0.0007 & $2.4\times10^{-24}$ & 88.5 & 10.0 & 1.80 \\
AK~Her & 2 & 45.7 & 0.0043 & 0.0007 & $1.5\times10^{-12}$ & 28.9 & 6.4 & 2.75 \\
AK~Her & 3 & 96.6 & 0.0030 & 0.0007 & $1.8\times10^{-7}$ & 10.1 & 4.6 & 1.30 \\
\multicolumn{9}{c}{$\cdots$}\\
\bottomrule
\end{tabular}
\end{table*}

\bsp
\label{lastpage}
\end{document}